\documentclass[12pt]{article}

\usepackage{newtxtext,newtxmath}

\usepackage{graphicx}

\usepackage[letterpaper,margin=1in]{geometry}

\renewenvironment{abstract}
	{\quotation}
	{\endquotation}

\date{}

\makeatletter
\renewcommand{\fnum@figure}{\textbf{Figure \thefigure}}
\renewcommand{\fnum@table}{\textbf{Table \thetable}}
\makeatother

\usepackage{scicite}

\usepackage{url}

\newtheorem{lemma}{Lemma}
\newenvironment{proof}{\par\noindent\textit{Proof.}\ }{\hfill$\square$\par}

\def\scititle{
	The disruption index measures reference counts,\\ not breakthroughs
}
\title{\bfseries \boldmath \scititle}

\author{
	Vincent~Holst$^{1\ast}$,
	Andres~Algaba$^{1}$,
	Floriano~Tori$^{1}$,\and
	Sylvia~Wenmackers$^{2}$,
	Vincent~Ginis$^{1,3\ast}$\and
	\small$^{1}$Data Analytics Laboratory, Vrije Universiteit Brussel, Brussels, Belgium.\and
	\small$^{2}$Centre for Logic and Philosophy of Science (CLPS), KU Leuven, Leuven, Belgium.\and
	\small$^{3}$School of Engineering and Applied Sciences, Harvard University, Boston, MA, USA.\and
	\small$^\ast$Corresponding authors. Email: vincent.thorge.holst@vub.be, vincent.ginis@vub.be
}

\begin{document}

\maketitle

\begin{abstract} \bfseries \boldmath
The CD index uses citations between scientific papers in an attempt to distinguish the consolidation of existing knowledge from disruptive breakthroughs that render prior studies obsolete. However, across 29~million journal papers, we find the CD index does not measure whether a paper eclipses the references it builds upon. Instead, on aggregate, the reference count constitutes a systematic bias, and individually, the targeted addition or removal of a single reference can alter the measure by more than half of its magnitude in 51.3\% of papers tested. When controlling for the reference count, the CD index does not distinguish Nobel prize-winning work from review papers. Yet acclaimed disruption studies report intriguing patterns for team size, collaboration distance, and time, which we show largely reflect differences in reference counts. Hence, the CD index merely captures the reference count in disguise, and we advise against its adoption on any scale of research evaluation.
\end{abstract}

\noindent
Using information from the network of citations between scientific papers, the CD index \cite{funk2017dynamic}, also referred to as the disruption index \cite{wu2019large}, aims to detect scientific breakthroughs by distinguishing between their consolidating and disruptive attributes. Based on this bibliometric measure, there have been three major recent publications claiming, respectively, that large teams are producing more consolidating science \cite{wu2019large}, that remote collaboration inhibits disruptive breakthroughs \cite{lin2023remote} and most notably, that science has become less disruptive over time \cite{park2023papers}. However, we have recently shown that the magnitude of the decline reported in\cite{park2023papers} was inflated by dataset artefacts, that is, zero-reference papers that were wrongly counted as maximally disruptive \cite{holst2026dataset}.

One might wonder whether this is merely a pre-processing problem or if it points towards more fundamental issues, even when excluding papers with zero references. In general, dataset artefacts are unavoidable when working with bibliometrics, on technical grounds due to incompleteness of databases (see, e.g. \cite{visser2021large, culbert2025reference}), but also on conceptual grounds: citation practices are not fully representative of the scientific inspiration research articles build upon (see, e.g. \cite{bornmann2008citation, tahamtan2019citation}). Accordingly, for the CD index to capture what it is intended to, it ought to show some resilience to these inherent shortcomings. However, it is known that the CD index highly depends on the reference count (the number of cited prior works)\cite{wu2019confusing, ruan2021rethinking, petersen2024disruption, PETERSEN2025101605, yang2025beyond}, although the exact nature of the influence is not yet fully understood \cite{leibel2024we}.

Here, we build on these observations and systematically investigate the relation between the reference count and the CD index. On an aggregate level, we separate positive from negative CD index values, which uncovers a narrowing cone that encompasses the majority of these CD index values. On an individual level, we simulate the targeted addition or removal of a single reference, exposing a chaotic behavior of the measure within the aforementioned cone. Moreover, we show that the CD index fails to distinguish Nobel prize-winning works from review papers upon controlling for the reference count, although the former are typically seen as scientific breakthroughs and the latter consolidate existing knowledge. Finally, we re-examine the aforementioned disruption studies \cite{wu2019large, lin2023remote, park2023papers} and show that relative frequency shifts in the reference distributions of the studied constructs (team size, collaboration distance, and publication time) largely explain the reported effects. Importantly, we do not only focus on the measure itself, but also consider the rank of the CD index (the disruption percentile among all published papers) and the probability of disruption (the fraction of papers with a positive CD index), which are used in\cite{park2023papers}, \cite{wu2019large}, and \cite{lin2023remote}, respectively. Consequently, we discuss our findings in light of the different levels of measurement \cite{stevens1946theory}, and elaborate on effect sizes in current disruption studies. Taken together, our analyses reveal that although the CD index has hitherto been presented as an \textit{ex post} measure of how subsequent work receives a paper, it behaves largely as an \textit{ex ante} function of the reference count at the moment of publication.

\subsection*{Background on the CD index}
In 2017, Funk and Owen-Smith \cite{funk2017dynamic} introduced the CD index, which aims to distinguish between consolidating and disruptive work by calculating to which extent the successors of a paper rely on the predecessors (i.e., references) of the respective paper. The main idea of the CD index, which ranges between $-1$ (maximally consolidating) and $+1$ (maximally disruptive), is that subsequent work citing a focal paper (the individual paper the measure is calculated for) without its predecessors signals disruption. Specifically, the CD index is given by $(N_F-N_B)/(N_F+N_B+N_R)$, where $N_F$ counts subsequent papers that cite only the focal paper, $N_B$ those that cite both the focal paper and its references, and $N_R$ those that cite only its references (Fig.~\ref{fig1: mechanistic_explanation}\textbf{A}); see supplementary methods \cite{methods} for further details and related variants. The validity of the CD index, assessed through its ability to identify Nobel prize-winning work as highly disruptive and review papers as more consolidating than the work they review, has initially been shown for scientific articles in \cite{wu2019large}, although sample-based approaches yield conflicting results\cite{wei2020nobel, wang2023quantifying, wei2023quantifying}, as reviewed in \cite{leibel2024we}.

As a promising alternative to purely forward-citation based metrics, the CD index was used in many recent \textit{Science of Science} publications\cite{wu2019large, chu2021slowed, lin2022new, lin2023remote, park2023papers, cui2026aging}. However, the widespread adoption and prominent media reports (see, e.g. \cite{broad2023happened}) prompted research groups to scrutinize the measure more closely. One commonly identified issue is the influence of the reference count on the CD index \cite{wu2019confusing, ruan2021rethinking, petersen2024disruption, PETERSEN2025101605}---the observation that more references squish the measure more closely toward zero.
A systematic analysis of this relationship is therefore essential, as both the incomplete coverage of databases revealed by comparative studies\cite{visser2021large, culbert2025reference} and the partially contingent character of many cited references are well-documented phenomena. Regarding the second point, a large proportion of references has been identified as incidental \cite{valenzuela2015identifying, zhu2015measuring} (resp.\ perfunctory\cite{moravcsik1975some}), citations are often copied \cite{simkin2005stochastic, ioannidis2018massive} and typically reflect only a fraction of all citable articles\cite{macroberts2010problems} and these citing practices may distort science \cite{horbach2021meta}. While there is a long tradition in science of extracting meaningful signal from noisy data (see for instance \cite{abbott2016observation}), it has yet to be determined whether the CD index is able to capture genuine patterns within imperfect bibliometric databases or if the measure merely amplifies the noise (through e.g.\ cascading effects created by missing or misplaced references and citations that potentially alter the citation network surrounding each focal paper in various ways).

\subsection*{The influence of the reference count}
\subsubsection*{\textit{Mechanistic explanation of the CD index}}
In Fig.~\ref{fig1: mechanistic_explanation}\textbf{B}, we examine the relation between the reference count and the CD index for journal publications in the \textit{SciSciNet} \cite{lin2023sciscinet} database, where we consider $29,375,404$ papers published between $1945$ and $2017$ with a forward citation window of five years (i.e., $N_F$, $N_B$ and $N_R$ only count papers published within five years after the focal paper). Separating positive from negative CD indices on a symmetric log-scale (which is linear around zero and logarithmic elsewhere) shows that an increasing reference count squishes the measure towards zero, in line with the observation from \cite{wu2019confusing} that increasing $N_R$ (the number of squares in Fig.~\ref{fig1: mechanistic_explanation}\textbf{A}; see also supplementary methods \cite{methods}) decreases disruption for positive values ($\mathrm{CD}>0$) and increases disruption for negative values ($\mathrm{CD}<0$). Accordingly, we refer to $N_R$ as the \textit{squishing term} hereafter. In other words, the mean CD indices of the positive and negative values (resp.\ the $97.5$ and $2.5$ percentiles) resemble a narrowing cone, an observation that replicates for each field of study (fig.~\ref{supplementary_fig: field_of_study}). In fig.~\ref{supplementary_fig: network_effects_govern_cd}\textbf{C}, we show that this cone can be approximated by two power laws. The inset plot of Fig.~\ref{fig1: mechanistic_explanation}\textbf{B} shows that the reference count also influences the rank of the CD index  and the probability of disruption, that is the fraction of papers with $\mathrm{CD}>0$. Therefore, the reference count constitutes a systematic bias of the CD index on an aggregate level across multiple levels of measurement \cite{stevens1946theory}. In fig.~\ref{supplementary_fig: network_effects_govern_cd}, we use the decomposition of the CD index mentioned in \cite{petersen2024disruption} (Eq.~\ref{eq: decomposition_cd_index}) to investigate the origins of the systematic bias more closely. Here, we find that the relation between the reference count and the mean value of (various components of) the CD index is well approximated by simple power-law functions, consistent with the interpretation that intrinsic network properties could explain the relationship between the reference count and the CD index on an aggregate level \cite{newman2003structure}; see Supplementary Text for a more elaborate discussion. Additionally, in figs.~\ref{supplementary_fig: different_indicators_envelope}--\ref{supplementary_fig: different_indicators_envelope_2} we find that the systematic bias of the reference count on the CD index extends to multiple variants of the disruption indicator.

To understand the impact of the cited references on an individual paper level, we simulate the targeted addition or removal of a single reference for $24,878,688$ journal publications in \textit{SciSciNet} \cite{lin2023sciscinet} published between $1945$ and $2017$; see Fig.~\ref{fig1: mechanistic_explanation}\textbf{C} and supplementary methods \cite{methods} for more details on the setup (which we refer to as the pruning experiment).
The scatter plot in Fig.~\ref{fig1: mechanistic_explanation}\textbf{D} reveals that the targeted addition or removal of a single reference can drastically alter the value of the measure, resembling a butterfly pattern.
Note that both axes are shown on a symmetric log-scale, which is linear around zero and logarithmic elsewhere, accounting for the fact that most CD values are close to zero.
We observe that the second (resp.\ fourth) quadrant of the scatter plot consists of $2.8 \%$ (resp.\ $5.1 \%$) of papers of the whole sample, revealing that for $7.9 \%$ of the papers the sign of the CD index switches. Moreover, $3.7 \%$ (resp.\ $3.7 \%$) of papers have a CD index that changes from zero to non-zero (resp.\ from non-zero to zero).
The histogram in Fig.~\ref{fig1: mechanistic_explanation}\textbf{D} confirms the observation from Fig.~\ref{fig1: mechanistic_explanation}\textbf{B} that a higher reference count increases the likelihood of a small CD index. Regardless of the reference count, the letter-value plots reveal that for many papers ($51.3 \%$ over the full sample), the CD index changes by more than $50\%$ relative to its absolute magnitude. In fig.~\ref{supplementary_fig: pruning_component_change_cd}, we identify which components of the CD index definition (see Fig.~\ref{fig1: mechanistic_explanation}\textbf{A}) are responsible for the biggest change in magnitude, and observe that the squishing term $N_R$ (the number of subsequent papers that cite only the references of the focal paper) exhibits the largest changes.
Moreover, considering all references instead of the one causing the largest change (fig.~\ref{supplementary_fig: mean_pruning}) reveals that most references have a limited influence on the CD index. Taken together, this suggests that while all references determine the CD index exactly, only a few (highly cited ones) dominate its range. Interestingly, in fig.~\ref{supplementary_fig: influential_citation_count}, for a sample of $445$ papers (selected from a random sample of $10,000$ papers based on the availability of citation classifications), we find that both groups of references are largely incidental \cite{valenzuela2015identifying}.
Moreover, we replicate our observations for the targeted addition or removal of a single reference for various variants of the disruption indicator, see fig.~\ref{supplementary_fig: pruning_different_indicators}.

Overall, on aggregate, the systematic bias caused by the reference count governs the CD index, as visualized by the reference cone that squishes the values to zero from both sides (Fig.~\ref{fig1: mechanistic_explanation}\textbf{B}). Individually, within that cone, the measure has a chaotic nature since the targeted addition or removal of a single reference can alter the CD index drastically, a phenomenon that persists even when the reference count increases (Fig.~\ref{fig1: mechanistic_explanation}\textbf{D}).

\subsubsection*{\textit{Nobel prize-winning work versus review papers}}
In light of the outlined relation between the reference count and the CD index, we re-evaluate the ability of the measure to distinguish between two distinct groups of papers. Nobel prize-winning work is typically seen as a scientific breakthrough, whereas review papers consolidate existing knowledge. In \cite{wu2019large}, the CD index was reported to reflect this distinction. Details on the data processing can be found in \cite{methods}.

In Table~\ref{tab1}, we first identify two conceptual issues with the methodology employed in \cite{wu2019large}, which relies on the $\mathrm{CD}_{\mathrm{max}}$ index (with a maximum forward citation window) of Nobel prize-winning papers. First, including post-award citations could lead to a circular conclusion about the ability of the measure to identify Nobel prize-winning papers. Second, the rank of the mean used in \cite{wu2019large} is not clearly specified, as it typically does not correspond to the mean rank, unlike the median, which is generally used for ordinal data. When we address these two issues by considering the rank of the median together with citation windows that precede the award, the results from Table \ref{tab1} show that for a forward citation window of five (resp.\ ten) years, the median CD indices of Nobel prize-winning papers only score within the top $52\%$ (resp.\ top $24\%$) within a sample of control papers published in the same journals as the Nobel prize-winning work and are close to zero.

In Fig.~\ref{fig2: nobel_vs_review}, we take a closer look at how the systematic bias of the CD index caused by the reference count (Fig.~\ref{fig1: mechanistic_explanation}\textbf{B}) carries over to Nobel prize-winning papers and how it affects the ability of the measure to distinguish them from review papers, that is, to separate scientific breakthroughs from the consolidation of existing knowledge. We consider a forward citation window of ten years and correct for the shortcomings observed in Table \ref{tab1} by only including papers that received the Nobel prize more than ten years after publication. In Fig.~\ref{fig2: nobel_vs_review}\textbf{A}, we first find that review papers cite significantly more references than their Nobel prize-winning counterparts. In light of the relation between the reference count and the CD index outlined in Fig.~\ref{fig1: mechanistic_explanation}\textbf{B}, it is not surprising that Nobel prize-winning work seems to be more disruptive according to the CD measure itself, as well as the rank of the CD index (in line with \cite{wu2019large}) and the probability of $\mathrm{CD}>0$. However, to control for this unaccounted dependence, we create a sample of reference-matched review papers; see \cite{methods} for more details. Fig.~\ref{fig2: nobel_vs_review}\textbf{B} reveals that the $\mathrm{CD}_{10}$ index is biased by the reference count for both Nobel prize-winning papers and review papers. Furthermore, within each reference bin, Nobel prize-winning papers are barely distinguishable from the sample of reference-matched review papers, with the trend reversing for low-reference papers (which most likely do not have all references recorded in the database). Moreover, we also largely replicate the above observations for multiple variants of the disruption indicator (fig.~\ref{supplementary_fig: nobel_review_different_indicators}), and table~\ref{tab2} extends Table~\ref{tab1} to these variants.

We also revisit the two comparisons underlying this distinction in \cite{wu2019large} separately. Whereas \cite{wu2019large} reports that review papers are more consolidating than the papers they review, we find them to be generally at least as disruptive, both overall and after reference matching (figs.~\ref{supplementary_fig: review_vs_cited_by_review}--\ref{supplementary_fig: review_vs_cited_by_review_different_indicators}). Nobel prize-winning papers, in turn, remain slightly more disruptive than reference-matched papers published in the same journals, with differences varying across reference bins and indicators (figs.~\ref{supplementary_fig: nobel_vs_journal_control}--\ref{supplementary_fig: nobel_vs_journal_control_different_indicators}).

Overall, we conclude that the CD indices of Nobel prize-winning papers are biased by the reference count and that when controlling for this dependence, they become indistinguishable from review papers with similar characteristics. In other words, for these two special groups of papers, the CD index does not reflect the distinction between scientific breakthroughs and the consolidation of existing knowledge.

\subsubsection*{\textit{Reassessing disruption trends}}

Given the systematic bias caused by the reference count on an aggregate level (Fig.~\ref{fig1: mechanistic_explanation}\textbf{B}), given the chaotic behavior on an individual level (Fig.~\ref{fig1: mechanistic_explanation}\textbf{D}), and given the measure's inability to distinguish between Nobel prize-winning work and review papers (Fig.~\ref{fig2: nobel_vs_review}\textbf{B}), we now address the paradox of how one can still retrieve so many interesting patterns from the CD index: from small teams disrupt \cite{wu2019large}, over remote teams consolidate \cite{lin2023remote}, to science is becoming less disruptive over time \cite{park2023papers}, there has been a plethora of widely acclaimed reports.

First, Fig.~\ref{fig3: disruption_studies}\textbf{A--C} reveals that the disruption studies rely on very small effect sizes (of magnitudes ranging from $10^{-3}$ to $10^{-2}$) compared to the full range of the CD index from $-1$ to $1$ (see also fig.~\ref{supplementary_fig: disruption_studies_range_cd_index}). In \cite{wu2019large, lin2023remote}, this is not immediately apparent since the main results are based on the rank of the CD index or the fraction of papers with $\mathrm{CD}>0$. Moreover, in \cite{park2023papers}, the inclusion of dataset artefacts \cite{holst2026dataset} boosts effect sizes: the inset in Fig.~\ref{fig3: disruption_studies}\textbf{C} shows an effect size of magnitude $10^{-1}$ which stems from wrongly including papers with zero references and a maximum CD index of one; after correction, the remaining effect size is of magnitude $10^{-2}$ \cite{holst2026dataset}. Even if one wishes to interpret these small effect sizes for a non-validated measure (Fig.~\ref{fig2: nobel_vs_review}), we now show that they almost entirely disappear when controlling for the reference count.

In Fig.~\ref{fig3: disruption_studies}\textbf{A}, the CD index is reshuffled within all papers with a fixed reference count, and the mean is plotted against team size. We observe nearly identical curves for reshuffled (with fixed reference count) and non-reshuffled (observed) CD indices. As expected by the law of large numbers, reshuffling without fixing the reference count produces flat curves, along the sample mean. Below the curves of the mean CD indices, we show the relative frequency of reference counts across team sizes. A clear shift from top left to bottom right indicates that larger teams more often cite more references. This provides strong evidence that the relation between the reference count and the CD index displayed in Fig.~\ref{fig1: mechanistic_explanation}\textbf{B} explains the similarity between observed and reshuffled curves (with fixed reference count). In Fig.~\ref{fig3: disruption_studies}\textbf{B}--\textbf{C}, we show  analogous observations for remoteness \cite{lin2023remote} and time \cite{park2023papers}. Moreover, to complement the random reshuffling, we perform multivariate regression analyses which include both the constructs studied in the disruption studies (team size, collaboration distance, and time) and the reference count as dummy variables; see Eqs.~\ref{regression_wu_data}--\ref{regression_park_data} and \cite{methods} for more details. The marginal effects shown in fig.~\ref{supplementary_fig: disruption_studies_regression_margins} then show that solo authors, large teams, and collaborations within $200$ km ($0<d\leq200$ km) are most disruptive, and show essentially flat curves in disruption over time from $1970$ onward, contrasting the reported results \cite{wu2019large, lin2023remote, park2023papers} with justifiable regression analyses (tables~\ref{tab:regression_wu_data}--\ref{tab:regression_park_data_2}). Indeed, in fig.~\ref{supplementary_fig: disruption_studies_more_regression_margins}, we see that adjusting the control for the reference count \cite{ruan2021rethinking, leibel2024we} can yield qualitatively different results.
As another robustness check, in fig.~\ref{supplementary_fig: causal_one_way} we show that the systematic bias of the CD index caused by the reference count is qualitatively similar across different team sizes, collaboration distances, or years. The small right shift for solo authors and a medium reference count is consistent with the remaining effect from the regression analyses (figs.~\ref{supplementary_fig: disruption_studies_regression_margins}--\ref{supplementary_fig: disruption_studies_more_regression_margins}). Similarly, the higher CD indices of papers published in $1945$--$1960$ at low reference counts may contribute to the remaining marginal effect of time before $1970$ (fig.~\ref{supplementary_fig: disruption_studies_regression_margins}).

In summary, the systematic bias of the CD index caused by the reference count (Fig.~\ref{fig1: mechanistic_explanation}\textbf{B}) influences recent disruption studies \cite{wu2019large, lin2023remote, park2023papers} and the reported effects (resp.\ the remaining effects from the findings reported in \cite{park2023papers} after removing dataset artefacts \cite{holst2026dataset}) reflect relative frequency shifts in the reference distributions rather than genuine patterns. It is interesting to note that studies \cite{wu2019large, lin2023remote} are not controlling for the systematic bias caused by the reference count and study \cite{park2023papers} fails to properly control for the dependence due to the inclusion of dataset artefacts \cite{holst2026dataset}.

\subsection*{Measurement and policy implications}
\subsubsection*{\textit{Failure at every level of measurement}}
One source of confusion in current disruption studies \cite{wu2019large, lin2023remote, park2023papers} is the lack of consistency in evaluation methods, which range from the rank of the CD index \cite{wu2019large}, over the probability of disruption \cite{lin2023remote}, to the direct use of the measure itself \cite{park2023papers}. In \cite{park2023papers}, the correct effect size after excluding dataset artefacts is small \cite{holst2026dataset}, but the reply \cite{park2026reply} to \cite{holst2026dataset} then judges its size by percentile ranks. This selective reporting obscures the fact that effect sizes are small relative to the range of the CD index from $-1$ to $1$ (Fig.~\ref{fig3: disruption_studies} and fig.~\ref{supplementary_fig: disruption_studies_range_cd_index}). Additionally, it highlights a missing consensus on the scale of measurement \cite{stevens1946theory}. More specifically, it remains unclear which of the four measurement levels---nominal, ordinal, interval, or ratio---is most suitable to evaluate the CD index.

The CD index is measured on a continuous interval $[-1, \:+1]$. Reporting relative percentage changes in disruption, as is done, for example, in \cite{park2023papers}, assumes a ratio scale. In that case, $\mathrm{CD}=0$ would have a conceptual meaning beyond being the numerical middle value between $-1$ and $1$. However, Fig.~\ref{fig1: mechanistic_explanation}\textbf{D} reveals that the CD index of a given paper can jump almost arbitrarily compared to its magnitude upon the targeted addition or removal of a single reference (switching its sign for $7.9\%$ of papers), an observation that persists even when the reference count increases.

In the case of an interval scale, the overall size of the effect is much more meaningful than relative changes. However, the effect sizes in recent disruption studies \cite{wu2019large, lin2023remote} (resp.\ the remaining effects in \cite{park2023papers} after removing dataset artefacts \cite{holst2026dataset}) range from $10^{-3}$ to $10^{-2}$ (Fig.~\ref{fig3: disruption_studies}), and are thus negligible compared to the range of the measure from $-1$ to $1$ (fig.~\ref{supplementary_fig: disruption_studies_range_cd_index}).
In light of large sample sizes (of magnitude $10^6$ and beyond), researchers should not mistake statistical significance with meaningful effects \cite{schneider2013caveats} and should avoid false precision \cite{hicks2015bibliometrics}.

Alternatively, if the CD index functions only to indicate order, then it should be interpreted as an ordinal scale, where only the ranking carries meaning. However, the systematic bias of the reference count also affects the rank of the CD index (Fig.~\ref{fig1: mechanistic_explanation}\textbf{B}), and when accounting for this bias, Nobel prize-winning papers are not distinguishable from review papers (Fig.~\ref{fig2: nobel_vs_review}\textbf{B}).

Finally, in \cite{lin2023remote}, the CD index is viewed as a categorical variable that distinguishes between consolidating ($\mathrm{CD} \leq 0$) and disruptive ($\mathrm{CD}>0$) work, and the main results are reported based on the probability of categorical disruption, that is the fraction of papers with $\mathrm{CD}>0$. However, conceptually, $\mathrm{CD}=0$ again gains a specific meaning with this choice. Even when accepting this specific choice, Fig.~\ref{fig1: mechanistic_explanation}\textbf{B} reveals that an increasing reference count decreases the probability of disruption. Moreover, when we account for this effect, also on this level of measurement Nobel prize-winning work is not distinguishable from review papers, see Fig.~\ref{fig2: nobel_vs_review}\textbf{B}.

We conclude that across three levels of measurement (the ratio measure itself, the ordinal rank, and the probability of categorical disruption), the CD index suffers from a systematic bias caused by the reference count, and, once this bias is accounted for, does not distinguish Nobel prize-winning work from review papers. Moreover, the interval measure does not provide a robust signal as effect sizes are negligible compared to the full range from $-1$ to $1$.  In other words, on every level of measurement in actual use, the CD index fails to serve as a reliable indicator of scientific breakthroughs.

\subsubsection*{\textit{Implications for science policy and bibliometrics}}

Within the narrowing cone that describes the relationship between the CD index and the reference count (Fig.~\ref{fig1: mechanistic_explanation}\textbf{B}), the targeted addition or removal of a single reference shows that the measure can jump almost arbitrarily (Fig.~\ref{fig1: mechanistic_explanation}\textbf{D}). This sensitive dependence on contingent choices reveals the chaotic nature of the measure.
Moreover, a more detailed look into the pruning experiment reveals that only few (fig.~\ref{supplementary_fig: mean_pruning}), mostly highly cited references are responsible for these changes. This is because the changes mostly arise in the squishing term $N_R$ (fig.~\ref{supplementary_fig: pruning_component_change_cd}\textbf{C}), which counts subsequent papers that cite only the references of the focal paper and can thus only change substantially when a highly cited reference is added or removed. Our findings are consistent with other works that identify highly cited references as problematic, extending the random edge removal conducted in \cite{deng2023enhancing} and the case studies investigated in\cite{liu2023conceptual, kim2026uncovering}.
Analytically, the influence of the most highly cited reference on the disruption index has been studied in \cite{lin2025disruption}, which the authors interpret as a ``relative dominance factor''. However, in light of conflicting evidence regarding the partially contingent character of highly cited references \cite{simkin2005stochastic, ioannidis2018massive, teplitskiy2022status}, it remains questionable to assign conceptual meaning to this relationship. Indeed, in fig.~\ref{supplementary_fig: influential_citation_count}, we show for a sample of $445$ papers that the references which are removed during the pruning experiment are largely incidental (around $83 \%$) \cite{valenzuela2015identifying}, as are all cited references (around $87\%$). Therefore, the dominant influence of few, mostly highly cited references suggests that the CD index amplifies the common downsides of forward-citation based metrics caused by cumulative advantage \cite{price1976general}, albeit inverted, since the effect is mostly captured by $N_R$ in the denominator, as mentioned above. After all, if even the retraction of an article is not enough to stop citing a paper \cite{woo2024shoulders}, why should one expect the publication of an (intuitively) disruptive focal paper to stop subsequent citations of its references? We conclude that the CD index falls short of meaningfully relating future to past knowledge, rendering the measure unreliable on an \textit{individual paper level}.

Since the CD index is a bibliometric indicator, the outlined sensitivity to the targeted addition or removal of single references should not come as surprise. In principle, it is possible for the non-robustness on an \textit{individual level} to cancel out across different papers. However, the \textit{aggregate level} remains affected by the systematic bias introduced by the reference count (Fig.~\ref{fig1: mechanistic_explanation}\textbf{B}). This bias extends across a wide range of reference counts (as indicated by the symmetric log-scale), thereby undermining the distinction between Nobel prize-winning work and review papers (Fig.~\ref{fig2: nobel_vs_review}) and carrying over to recent disruption studies (Fig.~\ref{fig3: disruption_studies}).

Our findings on the convergent validity of the CD index are further complicated by review papers appearing at least as disruptive as the papers they review (figs.~\ref{supplementary_fig: review_vs_cited_by_review}--\ref{supplementary_fig: review_vs_cited_by_review_different_indicators}), contradicting \cite{wu2019large}, and by a slight remaining advantage of Nobel prize-winning papers over reference-matched papers from the same journals (figs.~\ref{supplementary_fig: nobel_vs_journal_control}--\ref{supplementary_fig: nobel_vs_journal_control_different_indicators}), in line with \cite{wei2023quantifying}. One possible explanation for the similar CD indices of Nobel prize-winning work and review papers is that both often serve as stand-ins, that is, convenient canonical references that are cited without the work they build on or review. However, citing a review paper in place of the literature it covers often reflects convenience or the absorption of that literature into established knowledge rather than its eclipse. The CD index would nonetheless register such citing behavior as rendering prior knowledge obsolete, which again highlights the limits of citations as a proxy for epistemic contributions (see also\cite{larregue2026disruption}).

Beyond convergent validity, the systematic bias also affects recent disruption studies (Fig.~\ref{fig3: disruption_studies}), where justifiable regression analyses with varying controls for the reference count (figs.~\ref{supplementary_fig: disruption_studies_regression_margins}--\ref{supplementary_fig: disruption_studies_more_regression_margins}, tables~\ref{tab:regression_wu_data}--\ref{tab:regression_park_data_more_regressions_2}) yield quantitatively and sometimes even qualitatively different results, challenging the trends reported in \cite{wu2019large, lin2023remote, park2023papers}. This is in line with\cite{petersen2024disruption, PETERSEN2025101605}, which find that team size is positively correlated with disruption for equally valid multivariate regression analyses (see\cite{leibel2025introducing, lin2025team} for a discussion of the divergent findings in \cite{wu2019large} and \cite{PETERSEN2025101605}). Likewise, \cite{huang2026large} find that the negative association reported in \cite{wu2019large} reverses once the reference count distributions are matched across team sizes (but see\cite{lin2026large} for a response). Similarly, \cite{bentley2023disruption} find a slight increase in disruption since $2000$ when multiplying the CD index by citation impact.

As with other ratios used in regression analyses \cite{kronmal1993spurious}, inferences drawn from the CD index can be misleading, since both of its factors depend on the reference count (fig.~\ref{supplementary_fig: network_effects_govern_cd}), which in turn shifts with team size, collaboration distance, and publication year (Fig.~\ref{fig3: disruption_studies}). Taken together, these observations therefore suggest that the underlying dependence on the reference count and the lack of preregistration allow researchers to operate within reasonable degrees of freedom to produce arbitrary, yet significant results that align with desired outcomes (since statistical significance is almost surely guaranteed for the sample sizes in large-scale citation network analyses). Consequently, the small effect sizes reported in \cite{wu2019large, lin2023remote} (Fig.~\ref{fig3: disruption_studies}\textbf{A}--\textbf{B}) (resp.\ the remaining effects in \cite{park2023papers} after removing dataset artefacts, see Fig.~\ref{fig3: disruption_studies}\textbf{C}) are inherently unstable (fig.~\ref{supplementary_fig: disruption_studies_more_regression_margins}). Moreover, if the CD measure is widely adopted, the systematic bias caused by the reference count could create unwanted incentives, such as encouraging researchers to omit crucial references or focus on articles that are not indexed in the database used for evaluation.

\subsection*{Call to abandon the disruption index}
\begin{figure}
	\centering
	\includegraphics[width=1\textwidth]{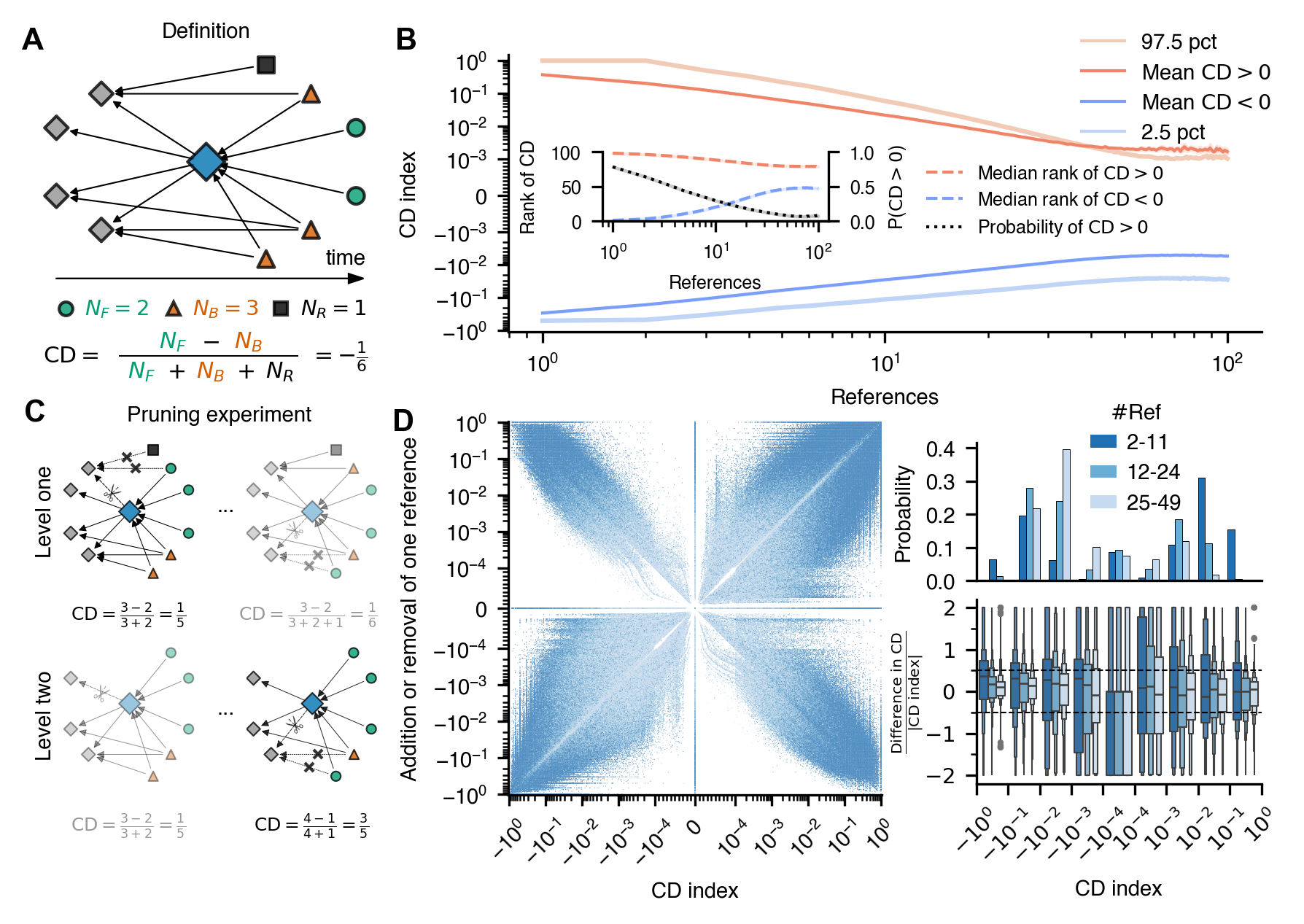}

	\vspace{-0.6 cm}
	\caption{\textbf{The reference count mechanistically explains the CD index on both an aggregate and individual level.}
    This figure illustrates how the CD index depends on the reference count on an aggregate and individual level. Results are based on \textit{SciSciNet} \cite{lin2023sciscinet} journal publications ($n=29,375,404$, 1945–2017) with at least one reference and forward citation, using a five-year forward citation window. Reference bins split the data evenly. Shaded bands show $95\%$ confidence intervals. (\textbf{A}) After publication, within a set forward citation window, the CD index distinguishes between successors citing only the paper ($N_F$), citing both the paper and its references ($N_B$), or citing only its references ($N_R$). The numbers are combined into a fraction, ranging from $-1$ to $1$. (\textbf{B})~Separating positive from negative CD indices on a symmetric log-scale shows that an increasing reference count squishes the measure towards zero \cite{wu2019confusing}, resembling a narrowing cone. This bias extends to the rank and the probability of $\mathrm{CD}>0$. (\textbf{C})~For papers with $3$ to $50$ references ($n=24,878,688$), we subsequently remove each reference and record the edge causing the largest absolute change in CD value. This process is repeated a second time. (\textbf{D}) The pruning experiment in (C) assigns each paper three CD values (observed, level one, level two). Focusing on the middle value allows us to simulate the targeted addition or removal of a single reference. The scatter plot, resembling a butterfly pattern, reveals the chaotic nature of the measure upon these minimal changes. The histogram shows that a higher reference count increases the likelihood of a CD index near zero, consistent with (B). Across all reference bins, letter-value plots highlight that for roughly $50 \%$ of papers the CD index changes by more than $50\%$ of its absolute baseline value, as indicated by the dashed lines. Changes are winsorized at $\pm 200 \%$.
    }
	\label{fig1: mechanistic_explanation}
\end{figure}

\begin{figure}
	\centering
	\includegraphics[width=1\textwidth]{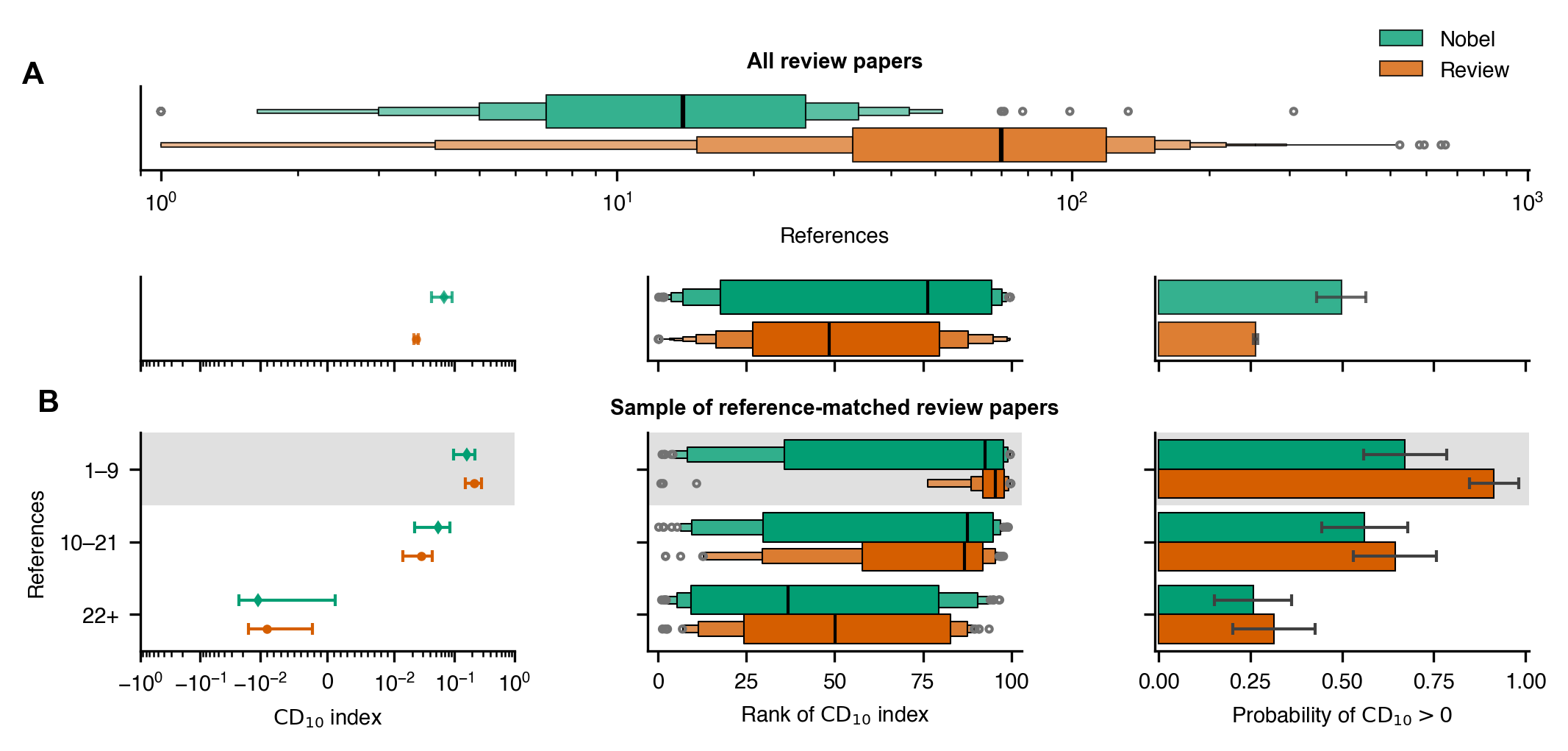}
	\vspace{-1 cm}
	\caption{\textbf{When controlling for the reference count, Nobel prize-winning papers are indistinguishable from review papers.}
    This figure shows that the $\mathrm{CD}_{10}$ indices of Nobel prize-winning works are affected by the systematic bias caused by the reference count (Fig.~\ref{fig1: mechanistic_explanation}\textbf{B}). When controlling for the reference count, they become indistinguishable from comparable review papers across multiple scales of measurement. Consistent with Table \ref{tab1}, we avoid the potential circularity from post-award citations by including only papers that received the Nobel prize more than ten years after publication, resulting in a sample of $213$ Nobel prize-winning papers from \textit{SciSciNet} \cite{lin2023sciscinet}, identified via \cite{li2019dataset}, published between $1945$ and $2012$, with at least one reference and one forward citation. In accordance with \cite{wu2019large}, we create a control group of papers ($n=2,186,465$) that have been published in the same journals ($82$ in total) as the prize-winning work and within the same time span. Review papers ($n=17,840$) are identified as described in \cite{wu2019large}. Error bars show $95 \%$ confidence intervals. (\textbf{A})~Letter-value plots display the reference distributions of Nobel prize-winning work and review papers, highlighting that review papers cite significantly more. Nobel prize-winning papers are seemingly more disruptive across multiple scales of measurement. However, as shown in Fig.~\ref{fig1: mechanistic_explanation}\textbf{B}, all scales are biased by the reference count. The mean CD index values are shown on a symmetric log-scale, which is linear around $0$ and logarithmic elsewhere. (\textbf{B}) To account for the systematic bias caused by the reference count, we split the Nobel prize-winning papers into three reference bins. For each paper, we select one review paper from the same field of study without replacement, prioritizing an identical reference count (allowing a deviation of at most one) and then minimizing differences in publication years. Across multiple scales of measurement, the $\mathrm{CD}_{10}$ index is biased by the reference count for both Nobel prize-winning work and review papers. Furthermore, across bins, Nobel prize-winning papers are barely distinguishable from the sample of reference-matched review papers, with the trend reversing for low-reference papers. The grey shading of papers with 1--9 recorded references points to potentially incomplete reference coverage in the database, an issue that may particularly affect review papers.}
	\label{fig2: nobel_vs_review}
\end{figure}

\begin{figure}
	\centering
	\includegraphics[width=1\textwidth]{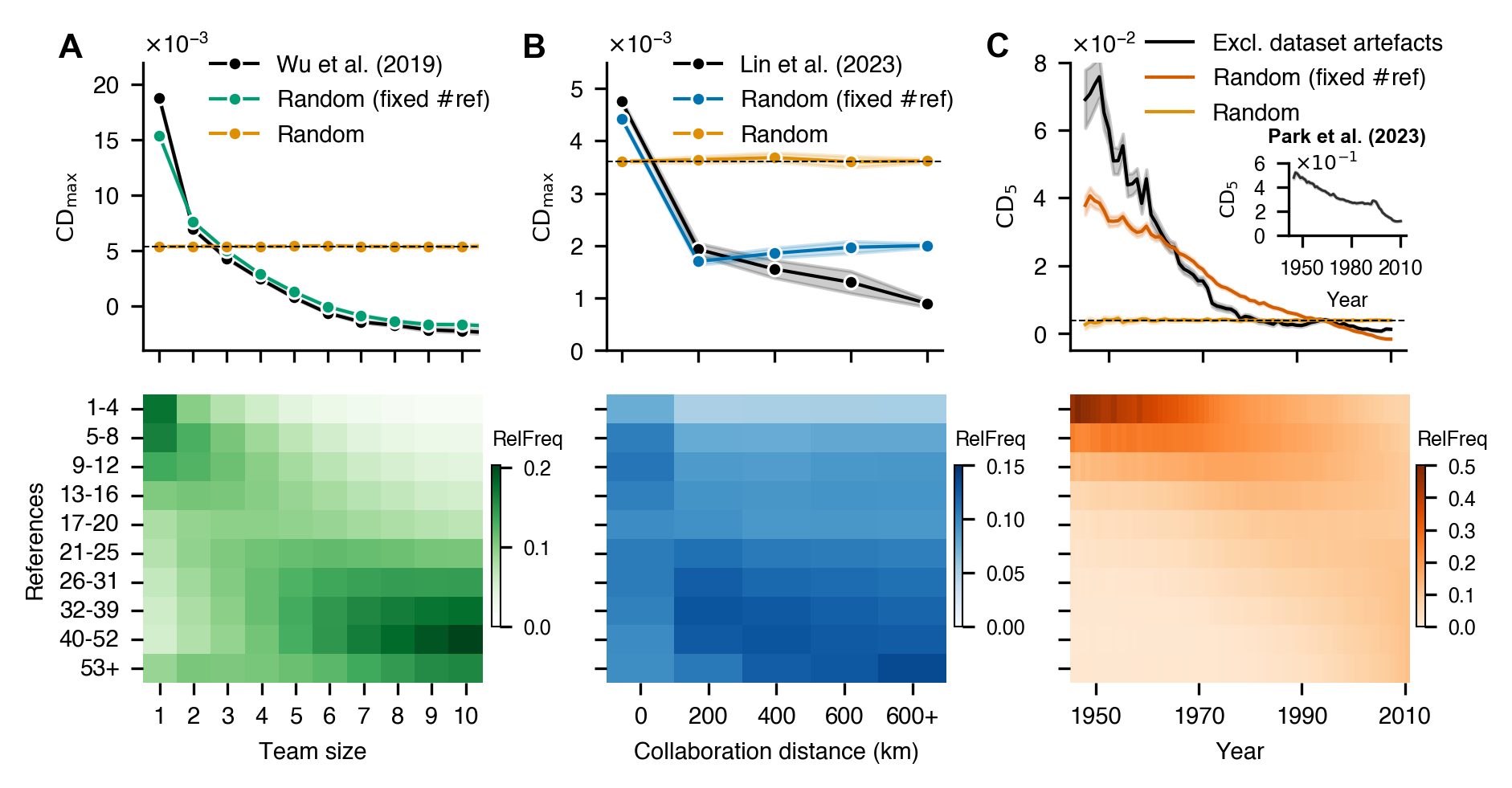}

	\vspace{-0.5 cm}
	\caption{\textbf{Relative frequency shifts in the reference distributions largely explain the effects observed in recent disruption studies.}
    This figure shows relative frequency shifts in the reference distributions of team size, remoteness, and time, as studied in \cite{wu2019large, lin2023remote, park2023papers}. The reported effects in \cite{wu2019large, lin2023remote} (and the remaining effects in \cite{park2023papers} after the removal of dataset artefacts \cite{holst2026dataset}) are largely explained by these shifts. Across all disruption studies, effect sizes are negligible relative to the full CD index scale from $-1$ to $1$. Results cover the intersection between journal publications in \textit{SciSciNet} \cite{lin2023sciscinet} ($n=29,375,404$, 1945–2017, with at least one reference and forward citation) and the replication data from \cite{wu2019large, lin2023remote} (resp.\ up to $2010$ as considered in \cite{park2023papers}). This includes $15,655,667$ papers for panel (A), $12,020,227$ papers for panel (B), and $18,480,761$ papers for panel (C). The reference bins split the \textit{SciSciNet} data evenly. Shaded bands show $95\%$ confidence intervals. (\textbf{A})~The CD index with a maximum forward citation window (as in \cite{wu2019large}) is reshuffled within reference bins (we reshuffle five times and take the average to reduce the dependence on random seeds), and the mean is plotted against team size. The nearly identical curves for reshuffled (with fixed bins) and non-reshuffled CD indices suggest that the effects in \cite{wu2019large} are largely driven by the reference count. As expected, reshuffling without fixing the bins produces flat curves, aligning with the sample mean as indicated by the dashed line. Notably, effect sizes are minimal, of magnitude $10^{-3}$ to $10^{-2}$, compared to the full CD index range from $-1$ to $1$. Below, we show the relative frequency of reference bins for each team size. A clear shift from top left to bottom right indicates that larger teams cite more references. Since the CD index is biased by the reference count (Fig.~\ref{fig1: mechanistic_explanation}\textbf{B}), this shift explains the similarity between observed and reshuffled curves where we fix the reference bins. (\textbf{B}) The analogous observation for remoteness, with a maximum forward citation window as used in \cite{lin2023remote}, and effect size of magnitude $10^{-3}$. (\textbf{C}) The analogous observation for publication time, with a forward citation window of five years as used in \cite{park2023papers}, and effect size of magnitude $10^{-2}$. The main panel shows the remaining effect after removing dataset artefacts \cite{holst2026dataset}, as wrongly including papers with zero references boosted the effect sizes reported in \cite{park2023papers} (inset).}
	\label{fig3: disruption_studies}
\end{figure}

Based on our analyses, we have shown that the CD index (and variants thereof) are neither robust nor validated. In Fig.~\ref{fig1: mechanistic_explanation}\textbf{B}, we demonstrate that the reference count constitutes a systematic bias on the measure itself, its rank, and the fraction of papers with a positive disruption index, resulting in a narrowing cone that encompasses the majority of values \textit{on an aggregate level}. While classical bibliometric analyses may have developed legitimate strategies to mitigate the well-known limitations of citation networks---both caused by incomplete database coverage and the complex nature of citation behaviour---it is deeply problematic that the targeted addition or removal of a \textit{single} reference can alter the CD index drastically within the aforementioned cone, as shown in Fig.~\ref{fig1: mechanistic_explanation}\textbf{D}. This extreme sensitivity renders the measure non-robust on an \textit{individual level}. Importantly, even if this non-robustness averaged out across papers, the systematic bias caused by the reference count would persist on an \textit{aggregate level}. When accounting for this bias, both the distinction between Nobel prize-winning work and review papers vanishes, see Fig.~\ref{fig2: nobel_vs_review}\textbf{B}, and reported effects of recent disruption studies\cite{wu2019large, lin2023remote, park2023papers} largely disappear, see Fig.~\ref{fig3: disruption_studies}. As further evidence that recent studies do not report genuine patterns, we find that justifiable choices in multivariate regression analyses yield quantitatively and sometimes even qualitatively different trends (figs.~\ref{supplementary_fig: disruption_studies_regression_margins}--\ref{supplementary_fig: disruption_studies_more_regression_margins}).

The CD index aims to relate future knowledge (measured after publication through citations) to past knowledge (measured at publication through references). In other words, it lies on a scale between pure \textit{ex ante} measures (such as atypical combinations of journal pairs) and pure \textit{ex post} measures (such as impact). Intended as a step beyond first-order citation metrics, the CD index is a second-order metric built on citations. However, as evidenced by the dominant influence of highly cited references, it suffers from issues similar to forward-citation-based metrics, albeit inverted. Moreover, it is not designed to handle the inherent shortcomings of bibliometric databases and, as our analyses show, acts as an amplifier of noise. On aggregate, the reference count determines expected CD index values, placing the measure largely on the \textit{ex ante} side of the scale. Once the reference count is fixed, the measure does not distinguish between papers that are typically seen as scientific breakthroughs (Nobel prize-winning work) and papers that consolidate existing knowledge (review papers). Individually, the remaining \textit{ex post} variation hinges on single references. The CD index thus merely captures the reference count in disguise and carries no meaningful \textit{ex post} signal beyond it. By construction of the measure, a low reference count increases the chance of a high CD index. Shifts in the reference distributions of team size, collaboration distance, and publication time therefore masquerade as changes in scientific innovation. The patterns reported in recent disruption studies are largely an illusion created by the measure itself.

In light of these shortcomings, we encourage scientists to abandon the disruption index for identifying meaningful patterns in science. Likewise, we advise funders and policy makers against its adoption on any scale of research evaluation, from the individual through the institutional to the (inter-)national level.

\clearpage

\clearpage

\begin{table}
\centering
\caption{\textbf{The CD indices of Nobel prize-winning papers reveal conceptual difficulties.}
        This table displays the CD indices of Nobel prize-winning papers through various forward citation windows ($5$, $10$ and maximum) and evaluates their rank for different aggregators (mean, median). We consider $300$ Nobel prize-winning papers in \textit{SciSciNet} \cite{lin2023sciscinet}, identified via \cite{li2019dataset}, published between $1945$ and $2012$, with at least one reference and one forward citation recorded in the database. In accordance with \cite{wu2019large}, we create a control group of papers ($n=2,186,465$) that have been published in the same journals ($82$ in total) as the prize-winning work and within the same time span. Results are presented for the $\mathrm{CD}_5$, $\mathrm{CD}_{10}$ and $\mathrm{CD}_{\mathrm{max}}$ index, where the subscript indicates the choice of forward citation window, see Fig.~\ref{fig1: mechanistic_explanation}\textbf{A} for the definition. For the dependence on the citation window, see also \cite{liang2022revisiting}. For indices with a forward citation window of $5$ (resp.\ $10$) years, we can ensure that the citation window precedes the award, that is we can consider the subset of papers which received the prize more than $5$ (resp.\ $10$) years after publication. This reduces the sample size from $300$ to $260$ (resp.\ $213$). First, we note that the evaluation method used in \cite{wu2019large}, considering the rank of the mean in the sample, seemingly confirms that the CD indices for various forward citation windows are able to detect Nobel prize-winning papers. However, the rank of the mean used in \cite{wu2019large} is not clearly specified, as it typically does not correspond to the mean rank, unlike the median, which is commonly used for ordinal data. Moreover, including post-award citations could lead to a circular conclusion about the ability of the measure to identify Nobel prize-winning papers. This suggests caution in using the $\mathrm{CD}_{\mathrm{max}}$ index (with a maximum forward citation window) to assess the validity of the measure. Therefore, using the rank of the median together with citation windows that precede the award is methodologically justified. Here, the $\mathrm{CD}_{5}$ (resp.\ $\mathrm{CD}_{10}$) index only scores in the top $52 \%$  (resp.\ top $24 \%$) and the median CD indices are barely distinguishable from zero.
}
	\label{tab1}
\vspace{0.5 cm}
\begin{tabular}{llll}
& $\mathrm{CD}_5$ & $\mathrm{CD}_{10}$ & $\mathrm{CD}_{\mathrm{max}}$ \\
\hline
\textbf{Mean} & $0.0488$ & $0.0968$ & $0.2107$  \\
\textit{with control for award} & $0.0386$ & $0.0674$ & NA  \\
\hline
\textbf{Rank of mean in sample} & Top $7\%$ & Top $5\%$ & Top $3\%$ \\
\textit{with control for award} & Top $8\%$ & Top $6\%$ & NA  \\
\hline
\textbf{Mean rank in sample} & Top $46\%$ & Top $35\%$ & Top $17\%$  \\
\textit{with control for award} & Top $49\%$ & Top $41\%$ & NA  \\
\hline
\textbf{Median} & $-0.0033$ & $0.0158$ & $0.1011$  \\
\textit{with control for award} & $-0.0050$ & $0.0000$ & NA  \\
\hline
\textbf{Rank of median in sample} & Top $46\%$ & Top $12\%$ & Top $5\%$  \\
\textit{with control for award} & Top $52\%$ & Top $24\%$ & NA  \\
\hline
\end{tabular}
\end{table}

\section*{Acknowledgments}

\paragraph*{Funding:} {\sloppy A.A. acknowledges support from the Vrije Universiteit Brussel Research Council (VUB-OZR), the Francqui Foundation (Belgium) through a Francqui Start-Up Grant, and a fellowship from the Research Foundation Flanders (FWO) under Grant No.\ 1286924N. V.G. acknowledges support from Research Foundation Flanders under Grant No.\ G032822N and G0K9322N. The computational resources and services used in this work were provided by the VSC (Flemish Supercomputer Center), funded by the Research Foundation Flanders (FWO) and the Flemish Government - department WEWIS.\par}

\paragraph*{Author contributions:} V.H. and V.G. were responsible for the main idea of the study. V.H. implemented the fast computation of the CD index and conducted the three main analyses: the mechanistic analysis of the systematic bias caused by the reference count (including the pruning experiment), the comparison of Nobel prize-winning work and review papers, and the re-analysis of recent disruption studies. A.A. provided insights on the regression analyses and S.W. on the conceptual framing. A.A. and S.W. independently reviewed the results. F.T. enabled and supported the large-scale computations on the HPC cluster. All authors discussed the results and collaboratively drafted and revised the manuscript.

\paragraph*{Competing interests:} There are no competing interests to declare.

\paragraph*{Data, code, and materials availability:} Code and data for our manuscript are publicly available at \url{https://github.com/VincentHolst/cd_index_reference_count}. No physical materials were generated in this work.

\subsection*{Supplementary materials}
Materials and Methods\\
Supplementary Text\\
Figs.\ S1 to S17\\
Tables S1 to S9\\
References \textit{(54--\arabic{enumiv})}

\clearpage

\renewcommand{\thefigure}{S\arabic{figure}}
\renewcommand{\thetable}{S\arabic{table}}
\renewcommand{\theequation}{S\arabic{equation}}
\renewcommand{\thepage}{S\arabic{page}}
\setcounter{figure}{0}
\setcounter{table}{0}
\setcounter{equation}{0}
\setcounter{page}{1}

\begin{center}
\section*{Supplementary Materials for\\ \scititle}

Vincent~Holst$^{\ast}$, Andres~Algaba, Floriano~Tori, Sylvia~Wenmackers, Vincent~Ginis$^{\ast}$\\
\small$^\ast$Corresponding authors. Email: vincent.thorge.holst@vub.be, vincent.ginis@vub.be
\end{center}

\subsubsection*{This PDF file includes:}
Materials and Methods\\
Supplementary Text\\
Figures S1 to S17\\
Tables S1 to S9

\newpage

\subsection*{Materials and Methods}

\subsubsection*{Data pre-processing}
We conduct our analyses on the \textit{SciSciNet}~\cite{lin2023sciscinet} database, which is one successor of the discontinued \textit{Microsoft Academic Graph}. Here, we first process the raw citation data to restrict our sample to papers published in scientific journals, and exclude papers from Humanities (Art, History, and Philosophy) or without a defined field of study. This resulted in $59,499,074$ papers published between $1800$ and $2022$ with $1,168,477,766$ citations between them. We then computed the CD index for papers published between $1945$ and $2017$ (to ensure a forward citation window of at least five years). Moreover, following the convention in the \textit{Science of Science} literature \cite{wu2019large, lin2022new, lin2023sciscinet, lin2023remote}, we restricted our main analytical sample to papers with at least one reference and forward citation, resulting in $29,375,404$ scientific articles.

Nobel prize-winning works in \textit{SciSciNet} are identified via \cite{li2019dataset}, and encompass $300$ prize-winning papers with at least one reference and forward citation, published between $1945$ and $2012$ (to ensure a forward citation window of at least ten years). In accordance with \cite{wu2019large}, we compare them with all $2,186,465$ papers of our main analytical sample that were published between $1945$ and $2012$ in the same $82$ journals as the prize-winning work (control group). To ensure that the forward citation window precedes the award, we additionally consider the papers that received the prize more than five (resp.\ ten) years after publication in \textit{SciSciNet}, which reduces the sample to $260$ (resp.\ $213$) papers; the latter subset is used in Figs.~\ref{fig2: nobel_vs_review}, \ref{supplementary_fig: nobel_review_different_indicators}, \ref{supplementary_fig: nobel_vs_journal_control}, and~\ref{supplementary_fig: nobel_vs_journal_control_different_indicators}. We identify review papers in \textit{SciSciNet} as described in \cite{wu2019large}, focusing on journals that contain both \textit{“annual”} and \textit{“review”} in the title. This results in $17,840$ review articles published in $62$ journals. To control for the reference count, we split the Nobel prize-winning papers into three reference bins. For each paper, we select one review paper from the same field of study without replacement, prioritizing an identical reference count (allowing a deviation of at most one) and then minimizing differences in publication years, resulting in the sample of reference-matched review papers analyzed in Fig.~\ref{fig2: nobel_vs_review}.

The main data for \cite{lin2023remote} are publicly available \cite{lin2023remote_data}. Replication data for \cite{wu2019large} are publicly available as well \cite{wu2021large}. Both data sources are based on the \textit{Microsoft Academic Graph}, allowing to merge them with \textit{SciSciNet}. More specifically, we consider the intersection between journal publications in \textit{SciSciNet} \cite{lin2023sciscinet} ($n=29,375,404$, 1945–2017) and the replication data provided by \cite{wu2019large, lin2023remote} (resp.\ the time frame considered in \cite{park2023papers}). This includes $15,655,667$ papers for the study on team size, $12,020,227$ papers for the study on collaboration distance, and $18,480,761$ papers for the study on disruption over time. We assess coverage among replication records from 1945--2017 with defined original CD indices. For the two replication datasets \cite{wu2019large, lin2023remote}, $98.8\%$ and $98.6\%$, respectively, match the full \textit{SciSciNet} paper metadata. After applying our main analysis filter as described above, $89.5\%$ and $90.8\%$ remain.

\subsubsection*{The CD index}
Let $\mathcal{G}=(V, E)$ be a directed citation network with corresponding adjacency matrix $A=(a_{ij})$. We have $a_{ij}=1$ if and only if paper $i$ cites paper $j$. For a given paper $i$, the $i^{th}$ row of $A$ therefore corresponds to the references of $i$ and the $i^{th}$ column of $A$ corresponds to the forward citations. Moreover, every paper $i \in V$ is assigned a publication date $d_i$, usually given as year of publication or in datetime format. We also assume that $\mathcal{G}$ is a DAG (\textit{Directed Acyclic Graph}), i.e. we have $d_i > d_j$ if paper $i$ cites paper $j$.

Consider a focal paper $i \in V$ with publication date $d_i$ and $t \in \mathbb{N}_{>0}$ a forward citation window. Denote by $U \subset V$ the papers published between $(d_i, d_i+ t \text{ years}]$. We consider the following sets and counts
\begin{align}
    & F := \{ j \in U \vert \: j \text{ cites } i \text{ but none of its references} \} \text{ with } N_F= \vert F \vert, \label{eq: N_F} \\
    & B := \{ j \in U \vert \: j \text{ cites } i \text{ and at least one of its references} \} \text{ with } N_B= \vert B \vert, \label{eq: N_B} \\
     & R := \{ j \in U \vert \: j \text{ does not cite } i \text{ but at least one of its references}\} \text{ with } N_R= \vert R \vert, \label{eq: N_R}\\
     & B_5 := \{ j \in U \vert \: j \text{ cites } i \text{ and at least five of its references} \} \text{ with } N_B^{(5)} = \vert B_5 \vert. \label{eq: N_B_5}
\end{align}

Compared to Fig.~\ref{fig1: mechanistic_explanation}\textbf{A}, $N_F$ corresponds to the number of circles, $N_B$ corresponds to the number of triangles, and $N_R$ corresponds to the number of squares. We refer to $N_R$ as the \textit{squishing term}. Also, note that $(N_F, \: N_B,\: N_R)$ is sometimes denoted by $(n_i, \: n_j, \: n_k)$ in the literature. Moreover, we consider
\begin{align}
    & N_R^{(\mathrm{paper~norm})}=\mathrm{max}(N_R-\#\text{ref},\: 0) \text{ and} \label{eq:paper_norm}\\
    & N_R^{(\mathrm{field~norm})}=\mathrm{max}(N_R-\overline{\#\text{ref}}(\text{field, year}),\: 0), \label{eq:field_norm}
\end{align}
where $\#\text{ref}$ denotes the reference count of the focal paper in \textit{SciSciNet}, $\overline{\#\text{ref}}(\text{field, year})$ denotes its average per year and subfield, and $\mathrm{max}(\cdot, \cdot)$ denotes the maximum. \\
Originally introduced in \cite{funk2017dynamic, wu2019large}, the $\mathrm{CD}_t$ index of paper $i$ combines Eqs.~\ref{eq: N_F}--\ref{eq: N_R} into the fraction
\begin{equation}
    \mathrm{CD}_t=\frac{N_F-N_B}{N_F+N_B+N_R}. \label{eq: cd_t}
\end{equation}
The $\mathrm{mCD}_t$ \cite{funk2017dynamic} index of paper $i$ is given by multiplying the original disruption indicator with the impact of the focal paper
\begin{equation}
    \mathrm{mCD}_t=(N_F+N_B) \cdot \frac{N_F-N_B}{N_F+N_B+N_R}.
\end{equation}
Two normalized versions \cite{park2023papers} of the CD index, which adjust the squishing term $N_R$ according to Eqs.~\ref{eq:paper_norm}--\ref{eq:field_norm}, are given by
\begin{align}
    &\mathrm{CD}_t^{(\mathrm{paper~norm})}=\frac{N_F-N_B}{N_F+N_B+N_R^{(\mathrm{paper~norm})}} \text{ and} \\
    & \mathrm{CD}_t^{(\mathrm{field~norm})}=\frac{N_F-N_B}{N_F+N_B+N_R^{(\mathrm{field~norm})}}.
\end{align}
A stronger bibliographic coupling between the papers citing the focal paper and its references was suggested in \cite{bornmann2020disruption}, which adjusts the term $N_B$ according to Eq.~\ref{eq: N_B_5}
\begin{equation}
    \mathrm{CD}_t^{(5)}=\frac{N_F-N_B^{(5)}}{N_F+N_B^{(5)}+N_R}.
\end{equation}
Both the CD and the $\mathrm{CD}^{(5)}$ index have also been proposed without the squishing term $N_R$ \cite{wu2019solo, bornmann2020disruption} (note that the abbreviation \textit{no k} stems from the alternative notation of the squishing term as $n_k$ in the literature)
\begin{align}
    &\mathrm{CD}_t^{(\mathrm{no~k})}=\frac{N_F-N_B}{N_F+N_B} \text{ and} \label{eq: cd_no_k_definition}\\
    & \mathrm{CD}_t^{(5,~\mathrm{no~k})}=\frac{N_F-N_B^{(5)}}{N_F+N_B^{(5)}}.
\end{align}
Note that for the $\mathrm{CD}_{5}^{(5)}$ and $\mathrm{CD}_{5}^{(5,\mathrm{no\,k})}$ index, negative contributions in the numerator of the disruption indicator correspond to papers that cite at least five references of the focal paper. Therefore, for papers with less than five references, the measure, where defined, is either greater than or equal to zero ($\mathrm{CD}_{5}^{(5)}$ index) or exactly equal to one ($\mathrm{CD}_{5}^{(5,\mathrm{~no\,k})}$ index).

\subsubsection*{Computation of the CD index}
Let $\mathcal{G}=(V, E)$ be a directed citation network with adjacency matrix $A=(a_{ij}) \in \mathbb{R}^{\vert V \vert \times \vert V \vert}$. For a subset $U \subset V$ we denote by $A^{(U, :)}\in \mathbb{R}^{\vert U \vert \times \vert V \vert}$ the matrix with rows corresponding to the elements of $U$ and analogously for $A^{(:, U)} \in \mathbb{R}^{\vert V \vert \times \vert U \vert}$; more generally, for subsets $U, W \subset V$, we denote by $A^{(U, W)} \in \mathbb{R}^{\vert U \vert \times \vert W \vert}$ the matrix with rows and columns restricted to the elements of $U$ and $W$, respectively. Below, we show how to simultaneously calculate $N_F + N_B$ (Eqs.~\ref{eq: N_F}--\ref{eq: N_B}), $N_B+N_R$ (Eqs.~\ref{eq: N_B}--\ref{eq: N_R}) and $N_B$ (Eq.~\ref{eq: N_B}) for all papers published on a given date $d$. This forms the basis of our implementation to compute the CD index (\url{https://github.com/VincentHolst/cd_index_reference_count}). For most analyses in the present manuscript, we consider the exact publication date in YYYY-MM-DD format. However, for the pruning experiment and the computation of $\mathrm{CD}_{\mathrm{max}}$ (maximum forward citation window), we use the YYYY-MM format to lower the computational cost. Reference counts used in our analyses include only cited papers published strictly before the focal paper, as determined using the respective publication date format (except in Eqs.~\ref{eq:paper_norm}--\ref{eq:field_norm}).

\begin{lemma} \label{calculation}
Let $D \subset V$ be the set of papers published on a given date $d$ and let $t \in \mathbb{N}_{>0}$ be a forward citation window. Denote by $U \subset V$ the papers published between $(d, \: d+ t \text{ years}]$ and by $W \subset V$ the papers published between $[T_0, \: d)$, where $T_0$ denotes the earliest publication date in the respective database. Let $N_F, \: N_B, \: N_R \in \mathbb{R}^{\vert D \vert}$ be as described in the previous subsection, e.g., $(N_F)_i$ denotes the number of papers $j \in U$ that cite paper $i \in D$ but none of its references. Consider the function
\begin{equation*}
    bool: \mathbb{N} \rightarrow \{0,1 \}, \: n \mapsto \begin{cases} 1 \: \text{if } n \geq 1, \\
    0 \: \text{otherwise.}\end{cases}
\end{equation*}

Then for all $i \in D$ we have
\begin{align}
     (N_F+N_B)_i & =\sum_{j} A_{ji}^{(U, D)}, \\
     (N_B+N_R)_{i}& = \sum_{j} bool\left( A^{(D, W)} \cdot (A^{(U, W)})^T \right)_{ij}, \\
     (N_B)_{i}& = \sum_{j} \left(bool\left( A^{(D, W)} \cdot (A^{(U, W)})^T \right) \odot (A^{(U, D)})^{T} \right)_{ij}. \label{N_B_5}
\end{align}
Here, $\odot$ denotes element-wise matrix multiplication.
\end{lemma}

\begin{proof}
Let $i \in D$ be a paper published on a given date $d$.
\begin{itemize}
    \item[(1)] It is evident from the definitions of $N_F$ and $N_B$ (Eqs.~\ref{eq: N_F}--\ref{eq: N_B}) that $(N_F + N_B)_i$ denotes the number of papers published between $(d, \: d+ t \text{ years}]$ that cite paper $i$. For $j \in U$ we have $a_{ji}=1$ if and only if paper $j$ cites paper $i$. It therefore suffices to sum over the $i^{th}$ column of $A^{(U, D)}$ to obtain the number of forward citations of paper $i$.
    \item[(2)] It is evident from the definitions of $N_B$ and $N_R$ (Eqs.~\ref{eq: N_B}--\ref{eq: N_R}) that $(N_B + N_R)_i$ denotes the number of papers published between $(d, \: d+ t \text{ years}]$ that cite at least one of the references of paper $i$. First, we fix a paper $j \in U$ and calculate how many of the references of paper $i$ it cites.
    \begin{align*}
        \sum_{k} \underbrace{A_{ik}^{(D, W)}}_{\text{checks if }i \text{ cites }k} \overbrace{A_{jk}^{(U, W)}}^{\text{checks if }j \text{ cites }k}&=\sum_{k} A_{ik}^{(D, W)} (A^{(U, W)})^T_{kj} \\
        &=\left( A^{(D, W)} \cdot (A^{(U, W)})^T \right)_{ij}.
    \end{align*}
    Since we are not interested in how many of paper $i$'s references paper $j$ cites, we apply the $bool$-function to this expression and sum over all $j$ to obtain the equation for $(N_B+N_R)_i$.
    \item[(3)] By definition, $(N_B)_i$ (Eq.~\ref{eq: N_B}) denotes the number of papers published between $(d, \: d+ t \text{ years}]$ that cite paper $i$ and at least one of its references. Using the result from the previous step, for a fixed paper $j \in U$ we therefore have to consider the following expression
    \begin{align*}
        &\overbrace{bool\left( A^{(D, W)} \cdot (A^{(U, W)})^T \right)_{ij}}^{\text{checks if }j \text{ cites any of the references of }i} \cdot \underbrace{A^{(U,D)}_{ji}}_{\text{checks if }j \text{ cites }i}= \\
        &\left(bool\left( A^{(D, W)} \cdot (A^{(U, W)})^T \right) \odot (A^{(U, D)})^{T} \right)_{ij}.
    \end{align*}
    If we sum over all $j$, we obtain the equation for $(N_B)_i$.
\end{itemize}

\end{proof}

According to the definition from the previous subsection, the original $\mathrm{CD}_t$ index \cite{funk2017dynamic, wu2019confusing} can be calculated from $N_F + N_B$, $N_B+N_R$ and $N_B$. With the notations of Lemma \ref{calculation}, we can moreover calculate $N_F + N_B$, $N_B+N_R$ and $N_B$ simultaneously for all $i \in D$ by
\begin{itemize}
    \item[(i)] $N_F + N_B$: summing over all columns of $A^{(U, D)}$.
    \item[(ii)] $N_B+N_R$: summing over all rows of $bool\left( A^{(D, W)} \cdot (A^{(U, W)})^T \right)$.
    \item[(iii)] $N_B$: summing over all rows of $bool\left( A^{(D, W)} \cdot (A^{(U, W)})^T \right) \odot (A^{(U, D)})^{T}$.
\end{itemize}
Note that all these operations can be efficiently implemented in Python using sparse matrices, see \url{https://github.com/VincentHolst/cd_index_reference_count}. Moreover, the above computation can easily be adapted to compute the other variants of the disruption index mentioned in the previous subsection, e.g., to compute $N_B^{(5)}$ replace $bool$ in Supplementary Eq. \ref{N_B_5} with
\begin{equation*}
    bool^{(5)}: \mathbb{N} \rightarrow \{0,1 \}, \: n \mapsto \begin{cases} 1 \: \text{if } n \geq 5, \\
    0 \: \text{otherwise.}\end{cases}
\end{equation*}

\subsubsection*{The pruning experiment}
To understand the impact of the references on an individual paper level, we conduct a pruning experiment. Here, we scale up the approach of targeted edge removal and consider $24,878,688$ journal publications in the \textit{SciSciNet} \cite{lin2023sciscinet} database published between $1945$ and $2017$, with $3$ to $50$ references (the lower threshold avoids that we create papers with zero references during the experiment, which would be wrongly counted as maximally disruptive; the upper threshold lowers the computational cost of removing each reference subsequently in light of the long-tail reference distribution). The underlying citation network is restricted to papers published from $1900$ onwards. As illustrated in Fig.~\ref{fig1: mechanistic_explanation}\textbf{C}, for each paper, we subsequently remove the edge to each of its references, store the edge which causes the biggest absolute change in the CD index and repeat the procedure a second time. The pruning experiment therefore assigns each paper three CD values (observed, level one, level two). Focusing on the middle value, we can then simulate the targeted addition or removal of a single reference by randomly comparing it either to the observed CD index or the CD index in level two. Note that this version of the experiment uses the maximum as aggregator to determine the CD indices in level one and two. In an additional robustness check (Fig.~\ref{supplementary_fig: mean_pruning}), we also analyze the mean as aggregator, that is we compute the average CD upon subsequently removing each reference. For each paper, we moreover compute the root mean square (RMS) change across these single-reference removals, defined as the square root of the mean squared change from the baseline CD index. This avoids cancellation of positive and negative changes in the mean, while giving greater weight to larger changes.

\subsubsection*{Multivariate regression analyses}
As a complementary method to the random reshuffling described in Fig.~\ref{fig3: disruption_studies}, we perform multivariate regression analyses for all three disruption studies, and include dummy variables for the reference count to control for the highly non-linear relation with the CD index (Fig.~\ref{fig1: mechanistic_explanation}\textbf{B} and Supplementary Fig.~\ref{supplementary_fig: network_effects_govern_cd}). Moreover, through alternative specifications drawn from the literature, we test the sensitivity of the reported effects to justifiable analytical choices. Apart from the reference fixed effects, the global field and year level controls are inspired by \cite{park2023papers}. Similarly, for each disruption study, we measure the effect of the studied variable (team size, collaboration distance, and time) as fixed effects through the inclusion of dummy variables.

For \cite{wu2019large}, we denote by $i$ the paper, by $\tau$ the team size, by $r$ the reference count, by $k$ the field of study, and by $t$ the publication year. Moreover, $\tau(i)$, $r(i)$, $k(i)$, $t(i)$ indicate that the team size $\tau$, the reference count $r$, field of study $k$, and the publication year $t$ depend on the paper $i$, respectively; $\#$ denotes ``the number of,'' and $\overline{x}$ is the mean of a variable $x$. The fixed effects are estimated by including dummy variables, which are equal to one if the current paper has the respective value  and zero else, with the exclusion of a baseline category to avoid perfect multi-collinearity (for team size, $\tau=1$ serves as a baseline category, and teams bigger or equal to $11$ are grouped in one dummy variable; for the field of study, $K$ indicates the baseline category; for references, papers with a reference count higher than $r(i)>50$ form the baseline category). The regression looks as follows

\begin{align} \label{regression_wu_data}
& \mathrm{CD}_{\mathrm{max}_{i,\tau(i),r(i),k(i), t(i)}} = \; \alpha + \underbrace{\sum_{\tau=2}^{11} \theta_{\tau} \; \text{team size}_{\tau(i)}}_{\substack{\text{team size fixed effects}}} + \underbrace{\sum_{k=1}^{K-1} \delta_k \; \text{field}_{k(i)}}_{\substack{\text{field fixed effects}}} + \underbrace{\sum_{r=1}^{50} \beta_r \; \text{references}_{r(i)}}_{\substack{\text{reference fixed effects}}} \nonumber \\
& + \; \underbrace{\gamma_1 \; \text{\#papers}_{t(i), k(i)} + \gamma_2 \; \overline{\text{\#references}}_{t(i), k(i)} + \gamma_3 \; \overline{\text{\#authors}}_{t(i), k(i)}}_{\substack{\text{field and year} \\ \text{level controls}}} \nonumber \\
& + \; \varepsilon_{i}.
\end{align}

The marginal effect of team size and the exact coefficients of the regression corresponding to Eq.~\ref{regression_wu_data} can be found in Fig.~\ref{supplementary_fig: disruption_studies_regression_margins}\textbf{A} and Table \ref{tab:regression_wu_data}. Moreover, in additional regression analyses, we test the effect of different controls for the reference count. More specifically, we replace the reference fixed effects in Eq.~\ref{regression_wu_data} with no control, the log-transformed reference count \cite{ruan2021rethinking}, the log-transformed reference count with an interaction term to distinguish between papers with a low reference count (up to $12$ references) and a high reference count (more than $12$ references), analogous to the separate low and high reference count regressions in\cite{ruan2021rethinking}, and the log-transformed reference count \cite{ruan2021rethinking} where we first subset the data to papers with at least ten references and forward citations as recommended in \cite{leibel2024we}. The marginal effects of team size and the exact coefficients for those specifications are shown in Fig.~\ref{supplementary_fig: disruption_studies_more_regression_margins} and Table~\ref{tab:regression_wu_data_more_regressions}.

For \cite{lin2023remote}, the regression model looks similar, but we replace the team size fixed effects with (collaboration) distance fixed effects, denoted by $d$. Here, a collaboration distance of $d=0$ km serves as baseline category.

\begin{align} \label{regression_remote_team_data}
& \mathrm{CD}_{\mathrm{max}_{i,d(i),r(i),k(i), t(i)}} = \; \alpha + \underbrace{\sum_{d=200}^{600+} \theta_{d} \; \text{distance}_{d(i)}}_{\substack{\text{collab. distance fixed effects}}} + \underbrace{\sum_{k=1}^{K-1} \delta_k \; \text{field}_{k(i)}}_{\substack{\text{field fixed effects}}} + \underbrace{\sum_{r=1}^{50} \beta_r \; \text{references}_{r(i)}}_{\substack{\text{reference fixed effects}}} \nonumber \\
& + \; \underbrace{\gamma_1 \; \text{\#papers}_{t(i), k(i)} + \gamma_2 \; \overline{\text{\#references}}_{t(i), k(i)} + \gamma_3 \; \overline{\text{\#authors}}_{t(i), k(i)}}_{\substack{\text{field and year} \\ \text{level controls}}} \nonumber \\
& + \; \varepsilon_{i}.
\end{align}

The marginal effect of the collaboration distance and the exact coefficients of the regression corresponding to Eq.~\ref{regression_remote_team_data} can be found in Fig.~\ref{supplementary_fig: disruption_studies_regression_margins}\textbf{B} and Table \ref{tab:regression_remote_team_data}. Moreover, in additional regression analyses, we test the effect of different controls for the reference count. Here, we consider the same specifications as for team size. The marginal effects of the collaboration distance and the exact coefficients for those specifications are shown in Fig.~\ref{supplementary_fig: disruption_studies_more_regression_margins} and Table~\ref{tab:regression_remote_team_data_more_regressions}.

For \cite{park2023papers}, we include the time fixed effects respectively, with the year $t=1945$ serving as a baseline category.

\begin{align} \label{regression_park_data}
& \mathrm{CD}_{5_{i,t(i),r(i),k(i)}} = \; \alpha + \underbrace{\sum_{t=1}^{T-1} \theta_{t} \; \text{year}_{t(i)}}_{\substack{\text{time fixed effects}}} + \underbrace{\sum_{k=1}^{K-1} \delta_k \; \text{field}_{k(i)}}_{\substack{\text{field fixed effects}}} + \underbrace{\sum_{r=1}^{50} \beta_r \; \text{references}_{r(i)}}_{\substack{\text{reference fixed effects}}} \nonumber \\
& + \; \underbrace{\gamma_1 \; \text{\#papers}_{t(i), k(i)} + \gamma_2 \; \overline{\text{\#references}}_{t(i), k(i)} + \gamma_3 \; \overline{\text{\#authors}}_{t(i), k(i)}}_{\substack{\text{field and year} \\ \text{level controls}}} \nonumber \\
& + \; \varepsilon_{i}.
\end{align}

The marginal effect of time and the exact coefficients of the regression corresponding to Eq.~\ref{regression_park_data} can be found in Fig.~\ref{supplementary_fig: disruption_studies_regression_margins}\textbf{C} and Tables \ref{tab:regression_park_data}--\ref{tab:regression_park_data_2}. Moreover, in additional regression analyses, we test the effect of different controls for the reference count. Here, we consider the same specifications as for team size, with the difference that the cut-off for the interaction term to distinguish between papers with a low and high reference count is set at $7$. The marginal effects of time and the exact coefficients for those specifications are shown in Fig.~\ref{supplementary_fig: disruption_studies_more_regression_margins} and Tables~\ref{tab:regression_park_data_more_regressions_1}--\ref{tab:regression_park_data_more_regressions_2}.

Note that in the regression models above (Eqs.~\ref{regression_wu_data}--\ref{regression_park_data}), we do not jointly include controls for the three constructs---team size, collaboration distance, and time. As argued in \cite{PETERSEN2025101605}, over time, both team size and collaboration distance have grown as well as the size of the citation network, which naturally leads to longer reference lists \cite{price1976general}. Accordingly, Fig.~\ref{fig3: disruption_studies}\textbf{C} suggests that the apparent effect of time on the CD index largely reflects shifts in the reference distributions. Thus, the reference fixed effects in Eqs.~\ref{regression_wu_data}--\ref{regression_remote_team_data} may absorb part of the influence of time through these shifts. By similar reasoning, we exclude team size and collaboration distance as controls in the respective models. Moreover, although time affects the CD index via reference counts, the systematic bias induced by reference count persists across time windows (Fig.~\ref{supplementary_fig: causal_one_way}\textbf{C}). Consistent with this, Extended Data Fig.~3\textbf{c} in \cite{wu2019large} shows that, without controlling for reference count, the effect of team size on the CD index remains across periods, albeit with varying magnitudes. Hence, time (which implies growing teams) is not the only confounder, but larger teams naturally cite differently than smaller teams.

Ultimately, regardless of whether the reference count is interpreted as a confounder, a mediator, or a collider \cite{leibel2025introducing}, the fact that justifiable alternative specifications yield quantitatively and sometimes even qualitatively different trends (Fig.~\ref{supplementary_fig: disruption_studies_more_regression_margins}) implies that the reported effects cannot support the substantive conclusions of the original studies.

\newpage
\subsection*{Supplementary Text}

\subsubsection*{The origins of the systematic bias caused by the reference count}
Let $\mathcal{G}=(V, E)$ be a directed citation network, $i \in V$ a focal paper and $t \in \mathbb{N}_{>0}$ a forward citation window.
In \cite{petersen2024disruption}, it has been shown that the CD index of the focal paper $i$ as defined in Eq.~\ref{eq: cd_t} (we drop the subscript for clarity throughout), can be rewritten as follows
\begin{align}
 \mathrm{CD}_t=\frac{N_F-N_B}{N_F+N_B+N_R}=\frac{\frac{N_F-N_B}{N_F+N_B}}{1+\underbrace{\frac{N_R}{N_F+N_B}}_{=:R_k}}=\underbrace{\frac{N_F-N_B}{N_F+N_B}}_{\mathrm{CD}_t^{(\mathrm{no~k})}} \cdot \underbrace{\frac{1}{1+R_k}}_{\text{squishing factor}} . \label{eq: decomposition_cd_index}
\end{align}
Since the factor $\frac{1}{1+R_k}$ captures the influence of the squishing term $N_R$ (Eq.~\ref{eq: N_R}) in this decomposition, we refer to it as the \textit{squishing factor}. In \cite{petersen2024disruption}, the authors then argue that the quantity in the denominator of the \textit{squishing factor} is in principle unbounded, causing the CD index to converge to $0$ over time due to citation inflation and increasingly long reference lists. Contrary to this line of reasoning, in \cite{lin2025disruption}, the authors approximate the term $R_k=\frac{N_R}{N_F+N_B}$ as $2.5 \cdot \frac{C_{max}}{C_p}$, where $C_p$ denotes the (forward) citation count of the focal paper and $C_{max}$ denotes the (forward) citation count of its most cited reference. They then interpret the term $\frac{C_{max}}{C_p}$ as a ``relative dominance factor'' ($b_p$), and argue that the CD index does not depend on the reference count when one controls for both the $\mathrm{CD}_t^{(\mathrm{no~k})}$ index (which the authors refer to as ``local displacement factor") and the ``relative dominance factor''. More precisely, they show that
\begin{equation}
    \mathbb{E}[\mathrm{CD} \mid \mathrm{CD}_t^{(\mathrm{no~k})}\approx 0.01, b_p=\beta, R=x] \approx \mathbb{E}[\mathrm{CD} \mid\mathrm{CD}_t^{(\mathrm{no~k})}\approx 0.01, b_p=\beta, R=y] \label{eq: lin_et_al_2025}
\end{equation}
for $\beta \in \{1, 10, 100\}$, $\mathrm{CD}_t^{(\mathrm{no~k})}$ with mean $0.01$, and reference count $R$ between $1$ and $50$ ($1 \leq x,y \leq 50$). (Note that the analysis in \cite{lin2025disruption} is additionally restricted to papers with at least $10$ forward citations; we verified that imposing this restriction does not qualitatively change our observations.)

However, as shown in Fig.~\ref{supplementary_fig: network_effects_govern_cd}\textbf{A}--\textbf{B}, both the $\mathrm{CD}_t^{(\mathrm{no~k})}$ index and the squishing factor (and thus the so-called ``relative dominance factor'' ($b_p$)), are clearly dependent on the reference count, invalidating the above argument put forward in \cite{lin2025disruption}. Interestingly, the inset in Fig.~\ref{supplementary_fig: network_effects_govern_cd}\textbf{B} shows that both factors have limited covariance when controlling for the reference count (as indicated by the flat lines), further demonstrating that Eq.~\ref{eq: lin_et_al_2025} is a trivial statement (as both terms directly factor the CD index, see Eq.~\ref{eq: decomposition_cd_index}), and motivating why understanding the relation between the reference count and the mean value of both factors can help to gain more insights into the apparent relation between the reference count and the mean CD index as presented in Fig.~\ref{fig1: mechanistic_explanation}\textbf{B}.

First, using simple algebraic manipulations, we can rewrite the CD index without the squishing term (Eq.~\ref{eq: cd_no_k_definition}) as
\begin{align}
    &\mathrm{CD}_{t}^{(\mathrm{no~k})}=\frac{N_{F}-N_B}{N_F+N_B}=-1+2\cdot \frac{N_F}{N_F+N_B}=:-1+2 p_0. \label{eq: rewrite_cd_no_k}
\end{align}
Let $\mathcal{R}$ denote the references of the focal paper $i$ and consider the set $\Omega=F\cup B\cup R$, which contains all papers within the forward citation window $t$ that cite the focal paper or at least one of its references (Eqs.~\ref{eq: N_F}--\ref{eq: N_R}). Each paper $j\in\Omega$ can cite one or several elements of the set $\mathcal{T}=\{i\}\cup\mathcal{R}$, which can be described by the mapping
\begin{align*}
    \Phi &: \Omega\longrightarrow 2^{\mathcal{T}},\\
    \Phi(j)&=\{v\in\mathcal{T}:\ j\text{ cites }v\}.
\end{align*}
Thus, each citing paper maps to a nonempty subset of the focal paper and its references. The categories $F$, $B$, and $R$ correspond to
\begin{align*}
    F&=\{j\in\Omega:\ \Phi(j)=\{i\}\},\\
    B&=\{j\in\Omega:\ i\in\Phi(j)\text{ and }\Phi(j)\cap\mathcal{R}\neq\varnothing\},\\
    R&=\{j\in\Omega:\ i\notin\Phi(j)\}.
\end{align*}

Let $j$ be a paper drawn uniformly at random from $\Omega$. Conditional on $j$ citing the focal paper $i$, the sample is restricted to $F\cup B$. Within this set, papers citing none of the focal paper's references are precisely those belonging to $F$. Consequently, provided $N_F+N_B>0$,
\begin{equation}
\begin{aligned}
    \mathbb{P}(\text{no co-citation}\mid\text{citing focal paper }i)&=\mathbb{P}\!\left(\Phi(j)\cap\mathcal{R}=\varnothing\,\middle|\,i\in\Phi(j)\right)\\
    &=\mathbb{P}(j\in F\mid j\in F\cup B)\\
    &=\frac{N_F}{N_F+N_B}=p_0.
\end{aligned}
\end{equation}

Hence, we can reinterpret the term $p_0$ as the \textit{probability of no co-citation conditional on citing the focal paper $i$}.
\par

As the reference count increases, so does the number of opportunities for co-citation, making it increasingly unlikely that a citing paper avoids citing \textit{all} of the focal paper's references. Hence, it is plausible to conclude that, on average, $p_0$ naturally decreases with an increasing reference count as a structural property of the citation network. This is confirmed empirically in Fig.~\ref{supplementary_fig: network_effects_govern_cd}\textbf{A} (inset), where the conditional expectation $\mathbb{E}[p_0\mid\#\mathrm{ref}=R]$ decreases systematically with the reference count, well approximated by a power-law function. Since Eq.~\ref{eq: rewrite_cd_no_k} is linear in $p_0$, it holds exactly that $\mathbb{E}[\mathrm{CD}^{(\mathrm{no~k})}\mid\#\mathrm{ref}=R]=-1+2\cdot\mathbb{E}[p_0\mid\#\mathrm{ref}=R]$. Hence, the mean $\mathrm{CD}^{(\mathrm{no~k})}$ index inherits the systematic decrease and the approximate power-law dependence on the reference count, as shown in Fig.~\ref{supplementary_fig: network_effects_govern_cd}\textbf{A} (note that the adjusted $\mathrm{R}^2$ values of both fits coincide, as $\mathrm{R}^2$ is invariant under linear transformations).

Second, regarding the \textit{squishing factor} $\frac{1}{1+R_k}$, it is important to note the temporal cutoff in the definition of the different factors contributing to the CD index (Eqs.~\ref{eq: N_F}--\ref{eq: N_R}): forward citations to the focal paper and/or its references are only counted after the publication of the focal paper. If even the retraction of an article is not enough to stop citing a paper \cite{woo2024shoulders}, why should one expect the publication of an (intuitively) disruptive focal paper to stop the momentum of subsequent citations of its references? Indeed, in \cite{price1976general}, it is noted that ``[...] and so one is driven to suppose that citations are generated by a pull mechanism from previous citation rather than from a push mechanism of the papers that do the citing.'' Since a paper that references more work is, by extension, reachable by more citing papers, this suggests that $N_R$ (the number of papers citing at least one reference of the focal paper without citing the focal paper itself) naturally grows with the reference count, while the number of forward citations $N_F+N_B$ has no such structural link to the reference count, so that $R_k=\frac{N_R}{N_F+N_B}$ naturally increases. As a result, the squishing factor $\frac{1}{1+R_k}$ decreases systematically with the reference count, as confirmed empirically in Fig.~\ref{supplementary_fig: network_effects_govern_cd}\textbf{B} and well approximated by a power-law function. Moreover, since $N_R$ is susceptible to highly cited references by construction, the CD index suffers from similar issues as forward-citation based metrics, albeit inverted.

Since both components of the decomposition in Eq.~\eqref{eq: decomposition_cd_index}, the $\mathrm{CD}^{(\mathrm{no~k})}$ index and the squishing factor, are systematically biased by the reference count, their product, the $\mathrm{CD}$ index, inherits this bias. As both components moreover exhibit limited covariance when controlling for the reference count (inset of Fig.~\ref{supplementary_fig: network_effects_govern_cd}\textbf{B}), the conditional expectation $\mathbb{E}[\mathrm{CD}\mid\#\mathrm{ref}=R]$ is well approximated by the product of the fits from panels (A) and (B), again a sum of two power-law terms, as shown in Fig.~\ref{supplementary_fig: network_effects_govern_cd}\textbf{C}.

Overall, both components of the $\mathrm{CD}$ index from Eq.~\eqref{eq: decomposition_cd_index} scale systematically with the reference count, and the resulting relationship between the mean $\mathrm{CD}$ index and the reference count is well captured by power-law functions. While the aggregate adjusted $\mathrm{R}^2$ values are high ($0.9718$ to $0.9948$), indicating that those fits capture the average trend well, the individual-level adjusted $\mathrm{R}^2$ is considerably lower ($0.1524$ to $0.3786$), reflecting the substantial variability of the $\mathrm{CD}$ index across papers with the same reference count. This reinforces the interpretation that the reference count shapes the aggregate $\mathrm{CD}$ index through network-structural mechanisms~\cite{newman2003structure}, but does not determine the $\mathrm{CD}$ index of any individual paper, which is consistent with the sensitivity to the targeted addition or removal of individual references demonstrated in the pruning experiment (Fig.~\ref{fig1: mechanistic_explanation}\textbf{C}--\textbf{D}).

\begin{figure}
	\centering
	\includegraphics[width=1\textwidth]{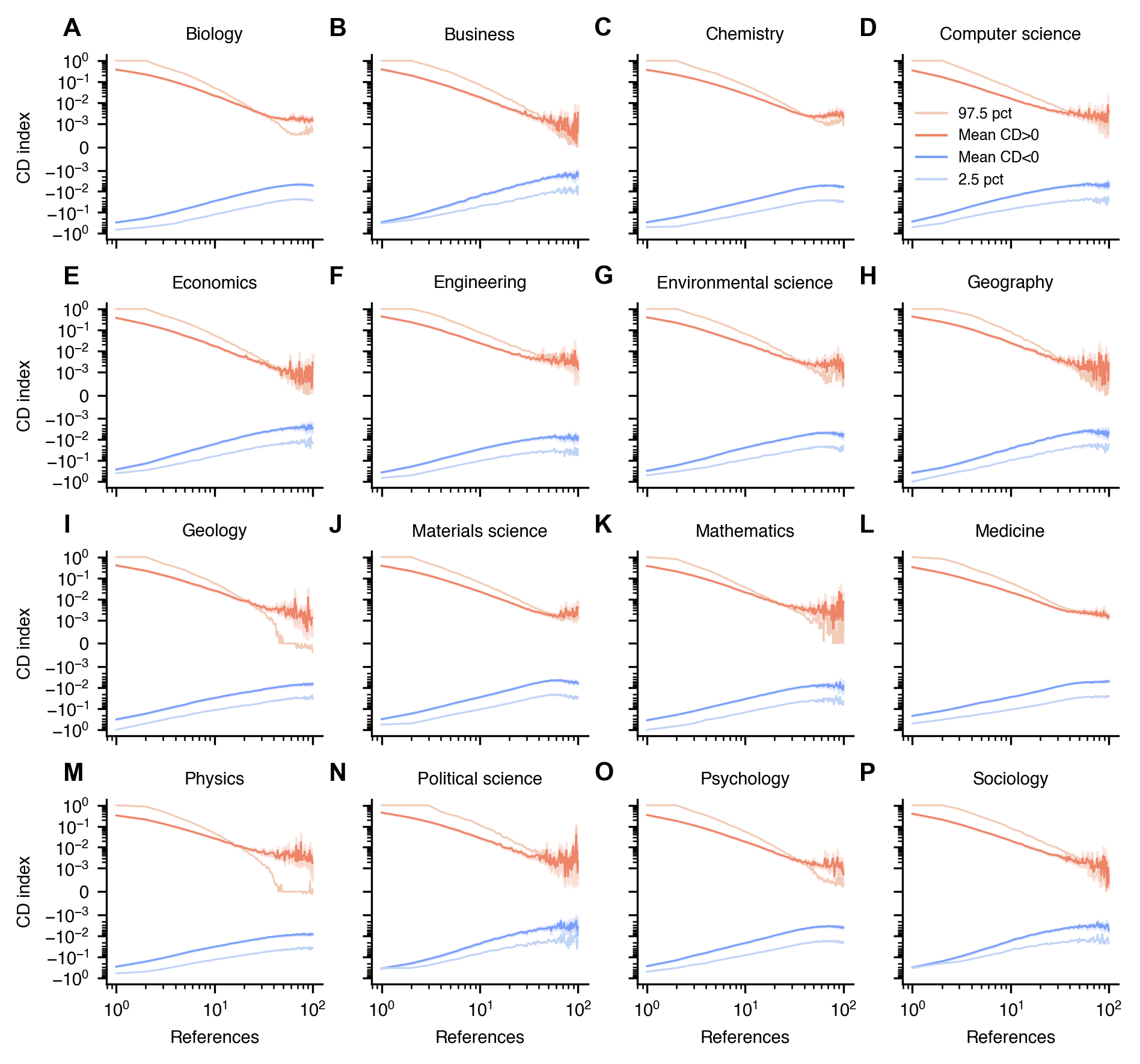}

	\vspace{-0.6 cm}
	\caption{\textbf{The reference count systematically biases the CD index on an aggregate level across scientific domains.} This figure replicates the observation that the CD index is systematically biased by the reference count on an aggregate level (Fig.~\ref{fig1: mechanistic_explanation}\textbf{B}) across different fields of study. Results are based on \textit{SciSciNet} \cite{lin2023sciscinet} journal publications (1945–2017, five-year window) with at least one reference and forward citation. The fields shown are \textit{Biology} ($n=5,596,590$), \textit{Business} ($n=308,363$), \textit{Chemistry} ($n=4,979,009$), \textit{Computer science} ($n=1,055,418$), \textit{Economics} ($n=481,985$), \textit{Engineering} ($n=711,881$), \textit{Environmental science} ($n=548,535$), \textit{Geography} ($n=264,421$), \textit{Geology} ($n=600,676$), \textit{Materials science} ($n=2,925,004$), \textit{Mathematics} ($n=1,436,048$), \textit{Medicine} ($n=6,702,476$), \textit{Physics} ($n=1,458,846$), \textit{Political science} ($n=205,041$), \textit{Psychology} ($n=1,658,231$), and \textit{Sociology} ($n=442,880$). Shaded bands correspond to $95 \%$ confidence intervals. (\textbf{A}--\textbf{P}) Across scientific domains, separating positive from negative CD indices shows that an increasing reference count squishes the measure towards zero \cite{wu2019confusing}, resembling a narrowing cone (noisier parts indicate lower coverage).
    }
	\label{supplementary_fig: field_of_study}
\end{figure}

\begin{figure}
	\centering
	\includegraphics[width=1\textwidth]{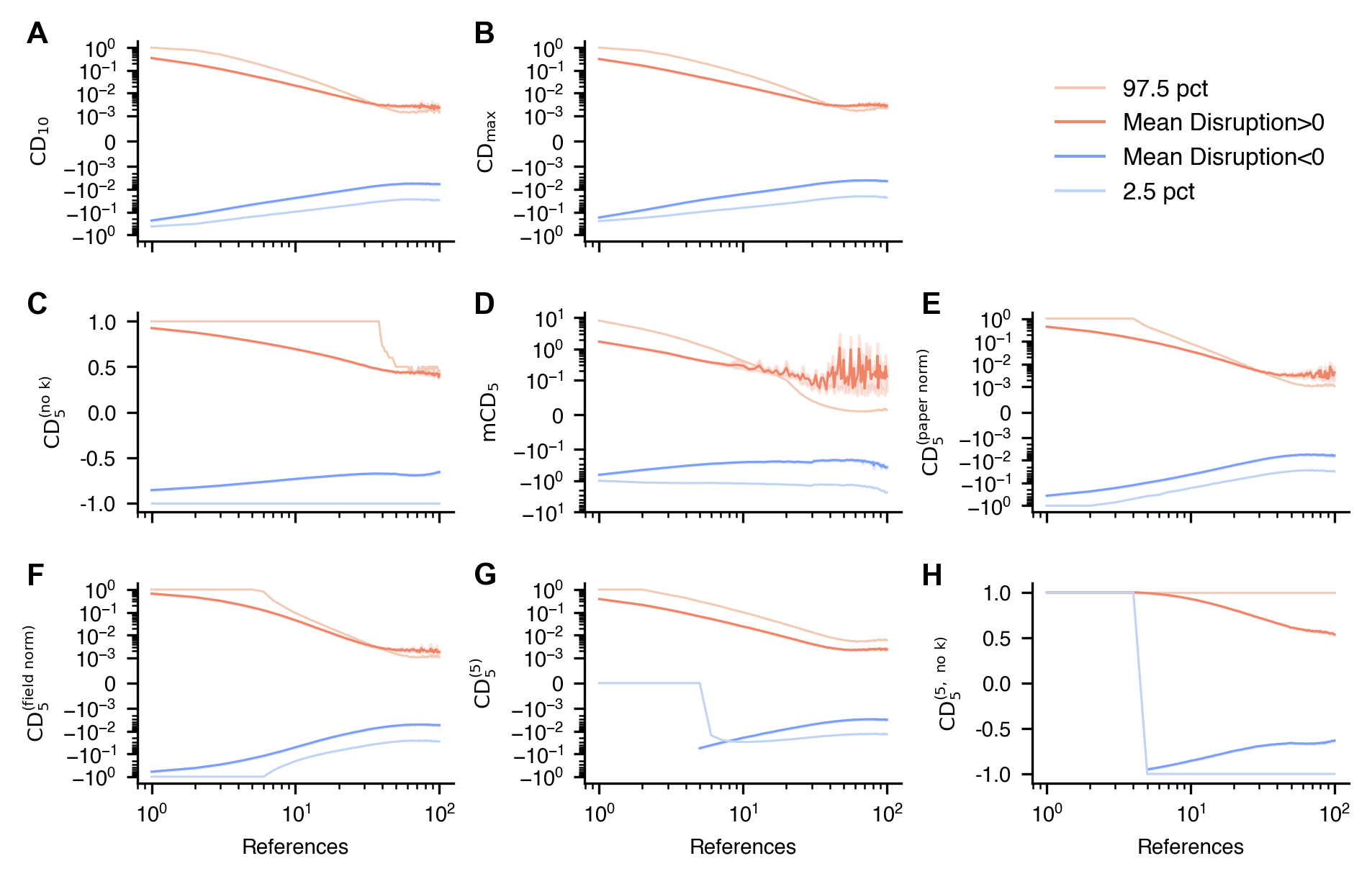}

	\vspace{-0.5 cm}
	\caption{\textbf{The reference count systematically biases various variants of the disruption indicator on an aggregate level.} This figure replicates the observation that the CD index is systematically biased by the reference count on an aggregate level (Fig.~\ref{fig1: mechanistic_explanation}\textbf{B}) for various variants of the disruption indicator. Results are based on \textit{SciSciNet} \cite{lin2023sciscinet} journal publications with at least one reference and forward citation. The disruption indicators shown are $\mathrm{CD}_{10}$ ($n=21,209,918$; 1945--2012; 10‑year forward citation window), $\mathrm{CD}_{\max}$ ($n=29,371,682$; 1945--2017; maximum forward citation window), and, for 1945--2017 using a five‑year window, $\mathrm{CD}_{5}^{(\mathrm{no\,k})}$, $\mathrm{mCD}_{5}$, $\mathrm{CD}_{5}^{(\mathrm{paper\,norm})}$ and $\mathrm{CD}_{5}^{(\mathrm{field\,norm})}$ ($n=29,375,404$), $\mathrm{CD}_{5}^{(5)}$ ($n=29,350,161$) and $\mathrm{CD}_{5}^{(5,\mathrm{no\,k})}$ ($n=25,770,784$). Counts differ between the variants since they can be undefined for different papers. A detailed definition of the disruption indicators can be found in the subsection on the CD index in \cite{methods}. Shaded bands correspond to $95\%$ confidence intervals. (\textbf{A}) Separating positive from negative $\mathrm{CD}_{10}$ indices on a symmetric log-scale (which is linear around zero, and logarithmic elsewhere) shows that an increasing reference count squishes the measure towards zero \cite{wu2019confusing}, resembling a narrowing cone. (\textbf{B}--\textbf{H}) The analogous observation for the other variants of the disruption indicator. Here, the discontinuous jumps in panels (C), (E), and (F) occur when the respective percentiles change from $\mathrm{CD}=\pm 1$ to $\mathrm{CD} \neq \pm1$. Note that for the $\mathrm{CD}_{5}^{(5)}$ and $\mathrm{CD}_{5}^{(5,\mathrm{no\,k})}$ index negative contributions in the numerator of the disruption indicator correspond to papers that cite at least five references of the focal paper. Therefore, for papers with less than five references, the measure, where defined, is either greater than or equal to zero ($\mathrm{CD}_{5}^{(5)}$~index,~panel (G)) or exactly equal to one ($\mathrm{CD}_{5}^{(5,\mathrm{no\,k})}$ index, panel (H)).
    }
	\label{supplementary_fig: different_indicators_envelope}
\end{figure}

\begin{figure}
	\centering
	\includegraphics[width=1\textwidth]{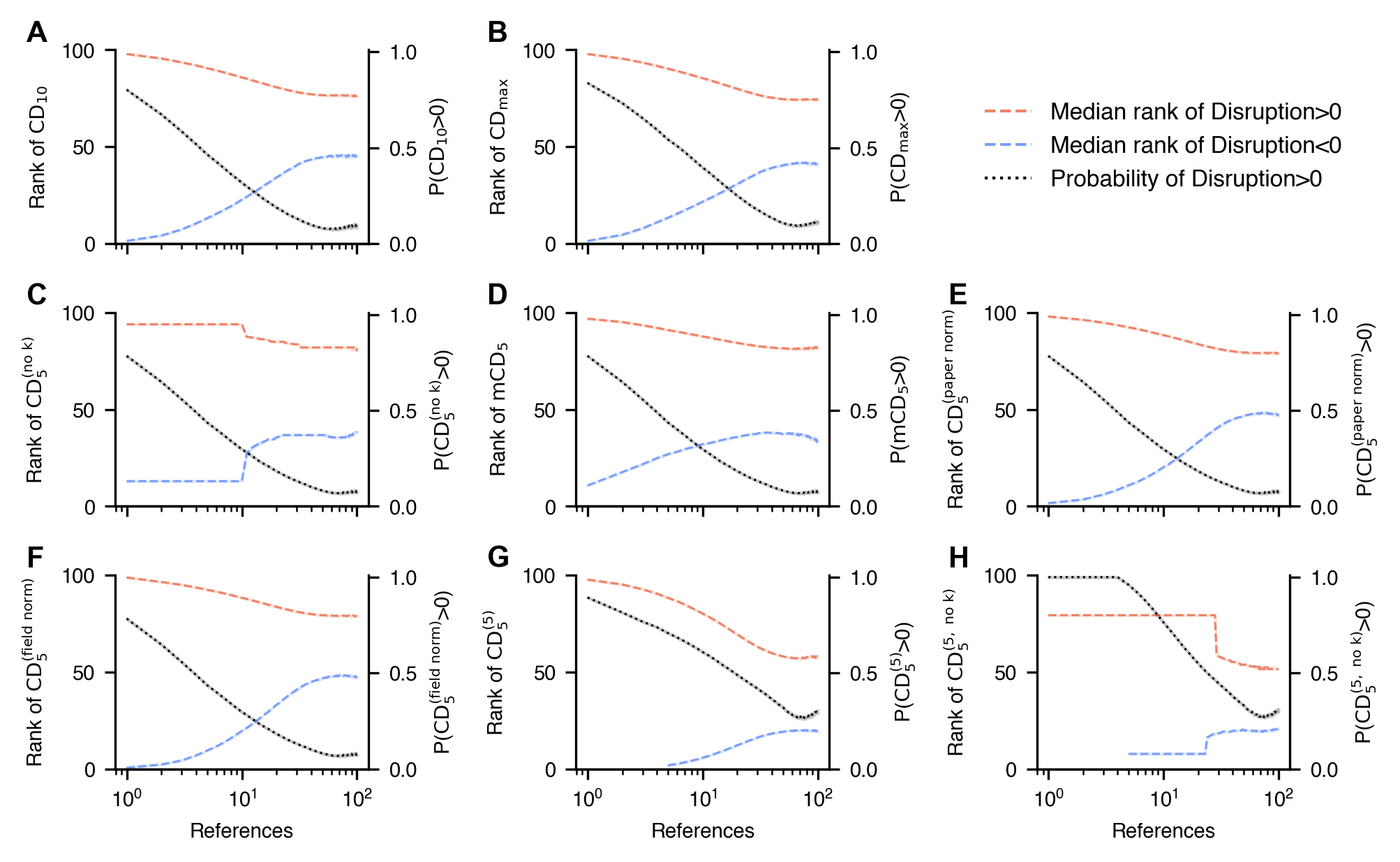}

	\vspace{-0.5 cm}
	\caption{\textbf{The reference count systematically biases the rank and the fraction of positive entries for various variants of the disruption indicator on an aggregate level.} This figure replicates the observation that the rank of CD index and the fraction of positive entries are systematically biased by the reference count on an aggregate level (inset of Fig.~\ref{fig1: mechanistic_explanation}\textbf{B}) for various variants of the disruption indicator. Results are based on \textit{SciSciNet} \cite{lin2023sciscinet} journal publications with at least one reference and forward citation. The disruption indicators shown are $\mathrm{CD}_{10}$ ($n=21,209,918$; 1945--2012; 10‑year forward citation window), $\mathrm{CD}_{\max}$ ($n=29,371,682$; 1945--2017; maximum forward citation window), and, for 1945--2017 using a five‑year window, $\mathrm{CD}_{5}^{(\mathrm{no\,k})}$, $\mathrm{mCD}_{5}$, $\mathrm{CD}_{5}^{(\mathrm{paper\,norm})}$ and $\mathrm{CD}_{5}^{(\mathrm{field\,norm})}$ ($n=29,375,404$), $\mathrm{CD}_{5}^{(5)}$ ($n=29,350,161$) and $\mathrm{CD}_{5}^{(5,\mathrm{no\,k})}$ ($n=25,770,784$). Counts differ between the variants since they can be undefined for different papers. A detailed definition of the disruption indicators can be found in the subsection on the CD index in \cite{methods}. Shaded bands correspond to $95\%$ confidence intervals. (\textbf{A}) Separating positive from negative $\mathrm{CD}_{10}$ indices shows that the rank resembles a narrowing cone with an increasing reference count. Moreover, also the fraction of papers with $\mathrm{CD}_{10}>0$ decreases with an increasing reference count. (\textbf{B}--\textbf{H}) The analogous observation for the other variants of the disruption indicator. Here, the discontinuous jumps in panels (C) and (H) occur when the median value changes from $\mathrm{CD}=\pm 1$ to $\mathrm{CD} \neq \pm1$. Note that for the $\mathrm{CD}_{5}^{(5)}$ and $\mathrm{CD}_{5}^{(5,\mathrm{no\,k})}$ indices negative contributions in the numerator of the disruption indicator correspond to papers that cite at least five references of the focal paper. Therefore, for papers with less than five references, the measure, where defined, is either greater than or equal to zero ($\mathrm{CD}_{5}^{(5)}$, panel (G)) or exactly equal to one ($\mathrm{CD}_{5}^{(5,\mathrm{no\,k})}$, panel (H)).}
	\label{supplementary_fig: different_indicators_envelope_2}
\end{figure}

\begin{figure}
	\centering
	\includegraphics[width=1\textwidth]{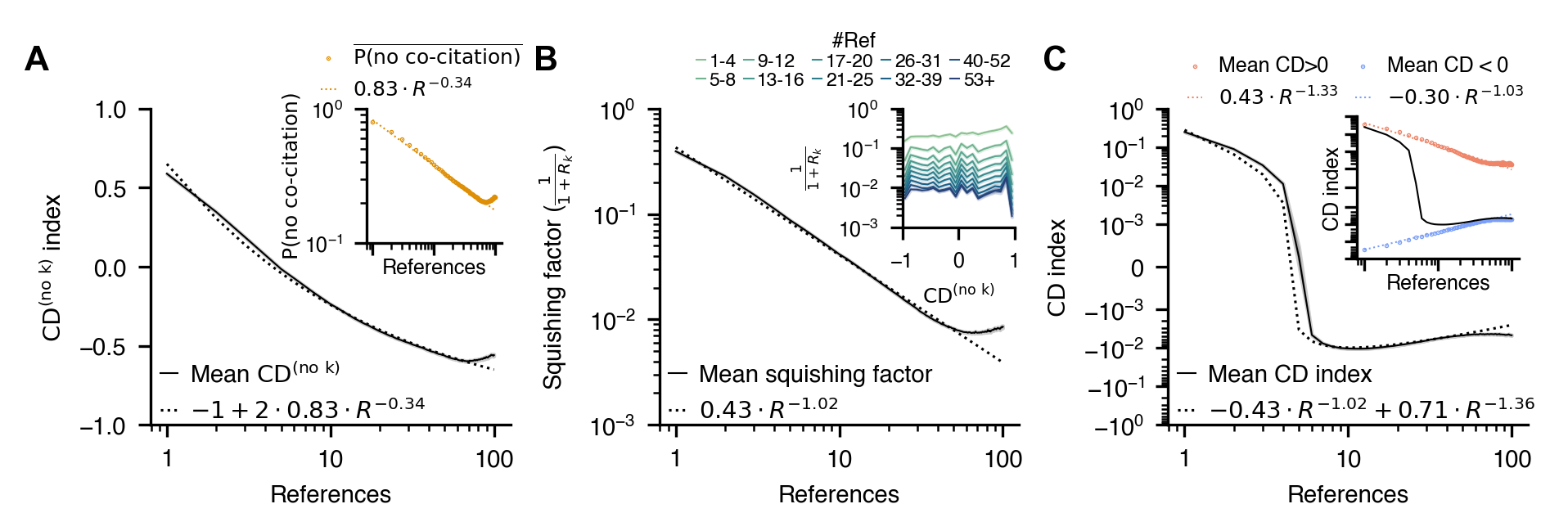}

    \vspace{-0.5 cm}
	\caption{\textbf{Both components of the CD index are systematically biased by the reference count.} The decomposition in Eq.~\ref{eq: decomposition_cd_index} factors the CD index into the $\mathrm{CD}^{(\mathrm{no~k})}$ index and the squishing factor. This figure shows that both components are systematically biased by the reference count, and that the CD index inherits this bias. Power-law functions are used to approximate the conditional means (see per-panel adjusted $\mathrm{R}^2$ values below). Results are based on \textit{SciSciNet}~\cite{lin2023sciscinet} journal publications ($n=29{,}375{,}404$, 1945--2017) with at least one reference and forward citation, using a five-year forward citation window. Fits are computed on papers with $1$--$100$ references. Shaded bands correspond to $95\%$ confidence intervals. (\textbf{A})~Rewriting the $\mathrm{CD}^{(\mathrm{no~k})}$ index as $-1+2p_0$ (Eq.~\ref{eq: rewrite_cd_no_k}), the probability of no co-citation $p_0$ decreases systematically with the reference count (inset), implying that $\mathbb{E}[\mathrm{CD}^{(\mathrm{no~k})}\mid\#\mathrm{ref}=R]$ also decreases with $R$ (exactly, as Eq.~\ref{eq: rewrite_cd_no_k} is linear in $p_0$) (adjusted $\mathrm{R}^2=0.9722$ on mean values, $0.1524$ on individual values). (\textbf{B})~The mean squishing factor $\frac{1}{1+R_k}$ (Eq.~\ref{eq: decomposition_cd_index}) likewise decreases with the reference count (adjusted $\mathrm{R}^2=0.9902$ on mean values, $0.3786$ on individual values). The inset shows that the $\mathrm{CD}^{(\mathrm{no~k})}$ index and the squishing factor have limited covariance when controlling for the reference count (reference bins split the data evenly). (\textbf{C})~Since the CD index is the product of these two components, and both are systematically biased by the reference count while exhibiting limited covariance (inset of panel (B)), the mean CD index also inherits this bias. The product of the fits from panels (A) and (B) (a sum of two power-law terms) approximates the conditional mean CD index (adjusted $\mathrm{R}^2=0.9718$ on mean values, $0.1613$ on individual values). The inset shows that the positive and negative conditional means both decrease in magnitude with $R$ ($\mathrm{CD}>0$: adjusted $\mathrm{R}^2=0.9718$ on mean values, $0.3625$ on individual values; $\mathrm{CD}<0$: adjusted $\mathrm{R}^2=0.9948$ on mean values, $0.2844$ on individual values), describing the narrowing cone observed in Fig.~\ref{fig1: mechanistic_explanation}\textbf{B}.}
	\label{supplementary_fig: network_effects_govern_cd}
\end{figure}

\begin{figure}
	\centering
	\includegraphics[width=1\textwidth]{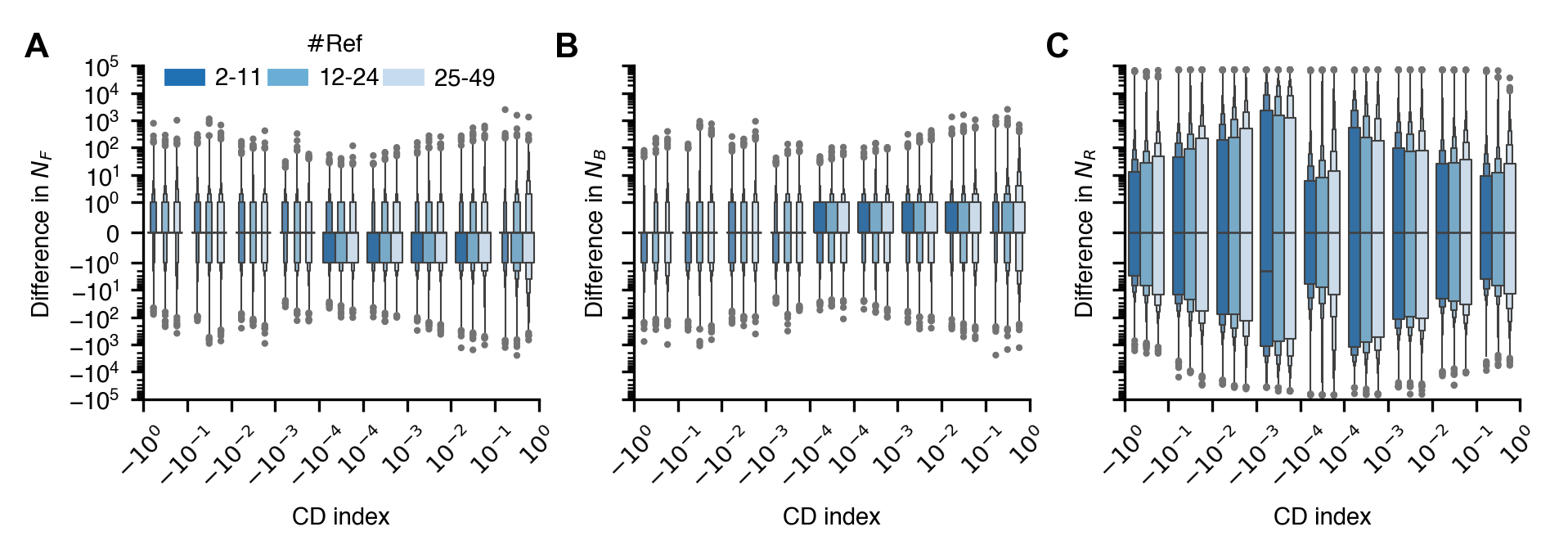}

	\vspace{-0.5 cm}
	\caption{\textbf{A closer look at the pruning experiment reveals that the squishing term exhibits the largest changes upon the targeted addition or removal of a single reference.} This figure displays how the individual components of the CD index change upon the targeted addition or removal of a single reference, see Fig.~\ref{fig1: mechanistic_explanation}\textbf{A} and the respective subsection in \cite{methods} for a detailed definition of the CD index (Eqs.~\ref{eq: N_F}--\ref{eq: N_R}, \ref{eq: cd_t}). Results are based on \textit{SciSciNet} \cite{lin2023sciscinet} journal publications ($n=24,878,688$, 1945–2017) with $3$--$50$ references and at least one forward citation, using a five-year forward citation window. For details on the pruning experiment that simulates the targeted addition or removal of a single reference, see Fig.~\ref{fig1: mechanistic_explanation}\textbf{C} and the respective subsection in \cite{methods}. Reference bins split the data evenly. Differences in the individual components of the CD index are shown on a symmetric log-scale, which is linear around zero and logarithmic elsewhere. (\textbf{A})~Across reference bins, letter-value plots reveal that the number of papers that only cite the focal paper ($N_F$; Eq.~\ref{eq: N_F}) experiences slight changes upon the targeted addition or removal of a single reference, with notable exceptions as indicated by the outliers. (\textbf{B}) The analogous observation to panel (A) for papers that cite both the focal paper and at least one of its references ($N_B$; Eq.~\ref{eq: N_B}). (\textbf{C})~Across reference bins, letter-value plots reveal that the squishing term ($N_R$, corresponding to papers that do not cite the focal paper but at least one of its references, Eq.~\ref{eq: N_R}) exhibits the largest changes in the pruning experiment.
    }
	\label{supplementary_fig: pruning_component_change_cd}
\end{figure}

\begin{figure}
	\centering
	\includegraphics[width=1\textwidth]{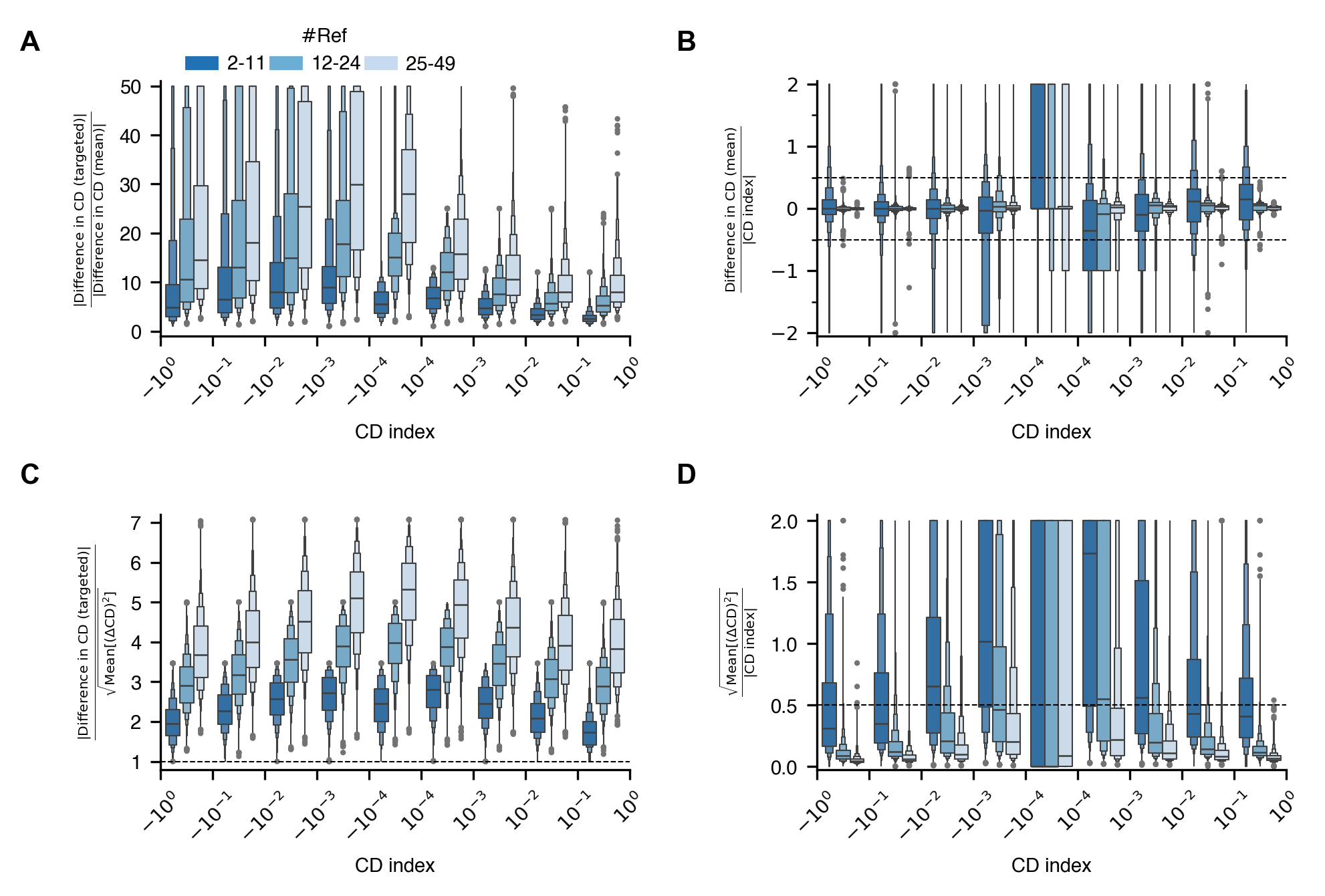}

	\vspace{-0.5 cm}
	\caption{\textbf{Most references have a limited influence on the CD index in the pruning experiment.} Considering all references instead of the one causing the largest change (targeted pruning as in Fig.~\ref{fig1: mechanistic_explanation}\textbf{C}--\textbf{D}) reveals that most references have a limited influence on the CD index. Results are based on \textit{SciSciNet} \cite{lin2023sciscinet} journal publications ($n=24,878,688$, 1945--2017) with $3$--$50$ references and at least one forward citation, using a five-year forward citation window. For details on the pruning experiment, see Fig.~\ref{fig1: mechanistic_explanation}\textbf{C} and the respective subsection in \cite{methods}. We compare the maximum absolute change in the CD index (targeted pruning) with the mean change and root mean square (RMS) change across all single-reference removals. Reference bins split the data evenly. (\textbf{A}) Letter-value plots show the targeted absolute change divided by the absolute mean change (values above $50$ are set to $50$), revealing that the maximum change is substantially larger than the absolute mean change across reference bins. (\textbf{B}) Replacing the maximum with the mean as aggregator shows that the mean CD index change relative to the absolute baseline CD is generally small compared with targeted pruning (Fig.~\ref{fig1: mechanistic_explanation}\textbf{D}). (\textbf{C}) The analogous comparison to A using RMS, which avoids cancellation of positive and negative changes in the mean. The targeted change remains substantially larger than the RMS change, especially for papers with more references, supporting the interpretation that most references have a limited influence on the CD index. (\textbf{D}) RMS change relative to the absolute baseline CD. Relative RMS changes generally decrease with the reference count but can be substantial for papers with few references or a CD index close to zero. Values in B and D are capped at $\pm 200\%$ and $200\%$, respectively.}
	\label{supplementary_fig: mean_pruning}
\end{figure}

\begin{figure}
	\centering
	\includegraphics[width=1\textwidth]{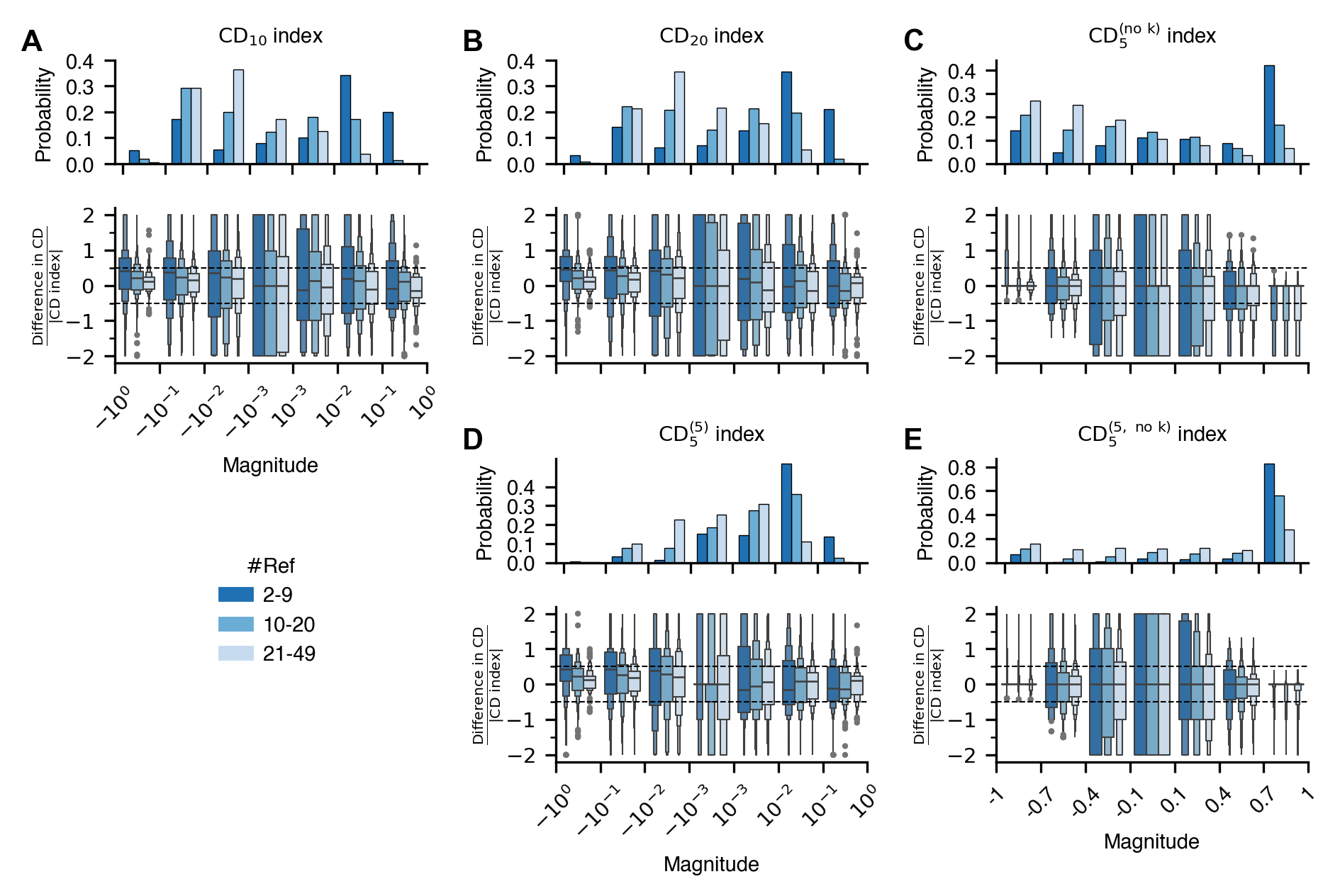}

	\vspace{-0.5 cm}
	\caption{\textbf{For various variants of the disruption indicator, the pruning experiment reveals that the respective indicator is not robust on an individual level.} This figure displays the effect of the targeted addition or removal of a single reference for various disruption indicators. Results are based on a sample of \textit{SciSciNet} \cite{lin2023sciscinet} journal publications from the years 1984 and 2000 with $3$--$50$ references ($7$--$50$ references for $\mathrm{CD}_{5}^{(5)}$ and $\mathrm{CD}_{5}^{(5,\mathrm{~no\,k})}$) and at least one forward citation. For details on the pruning experiment, see Fig.~\ref{fig1: mechanistic_explanation}\textbf{C} and the respective subsection in \cite{methods}. The disruption indicators shown are $\mathrm{CD}_{10}$ ($n=724,076$; 10‑year forward citation window), $\mathrm{CD}_{20}$ ($n=724,076$; 20-year forward citation window), and, using a five‑year window, $\mathrm{CD}_{5}^{(\mathrm{no\,k})}$ ($n=724,076$), $\mathrm{CD}_{5}^{(5)}$ ($n=609,009$), and $\mathrm{CD}_{5}^{(5,\mathrm{~no\,k})}$ ($n=530,563$). A detailed definition of the disruption indicators can be found in the subsection on the CD index in \cite{methods}. Reference bins split the data evenly. In panels (D) and (E), the lowest bin covers $6$--$9$ references. (\textbf{A}--\textbf{E}) For the disruption indicators including the squishing term ($\mathrm{CD}_{10}$, $\mathrm{CD}_{20}$, $\mathrm{CD}_{5}^{(5)}$; panel (A), (B) and (D)), we first observe that a higher reference count increases the likelihood of a disruption index near zero. For variants without the squishing term ($\mathrm{CD}_{5}^{(\mathrm{no\,k})}$, $\mathrm{CD}_{5}^{(5,\mathrm{~no\,k})}$; panels (C) and (E)), a higher reference count increases the likelihood of a smaller disruption index. Notably, especially for papers with a low reference count, the $\mathrm{CD}_{5}^{(5,\mathrm{no\,k})}$ index exhibits very large values. Across all reference bins, letter-value plots then reveal that for many papers the disruption index changes by more than $50\%$ of its absolute baseline value (values above $\pm 200 \%$ are set to $\pm 200 \%$) upon the targeted addition or removal of a single reference, as indicated by the dashed lines. More precisely, this applies to $58 \%$ of papers for $\mathrm{CD}_{10}$, $62 \%$ for $\mathrm{CD}_{20}$, $33 \%$ for $\mathrm{CD}_{5}^{(\mathrm{no\,k})}$, $53 \%$ for $\mathrm{CD}_{5}^{(5)}$, and $24 \%$ for $\mathrm{CD}_{5}^{(5,\mathrm{~no\,k})}$.
    }
	\label{supplementary_fig: pruning_different_indicators}
\end{figure}

\begin{figure}
	\centering
	\includegraphics[width=0.5\textwidth]{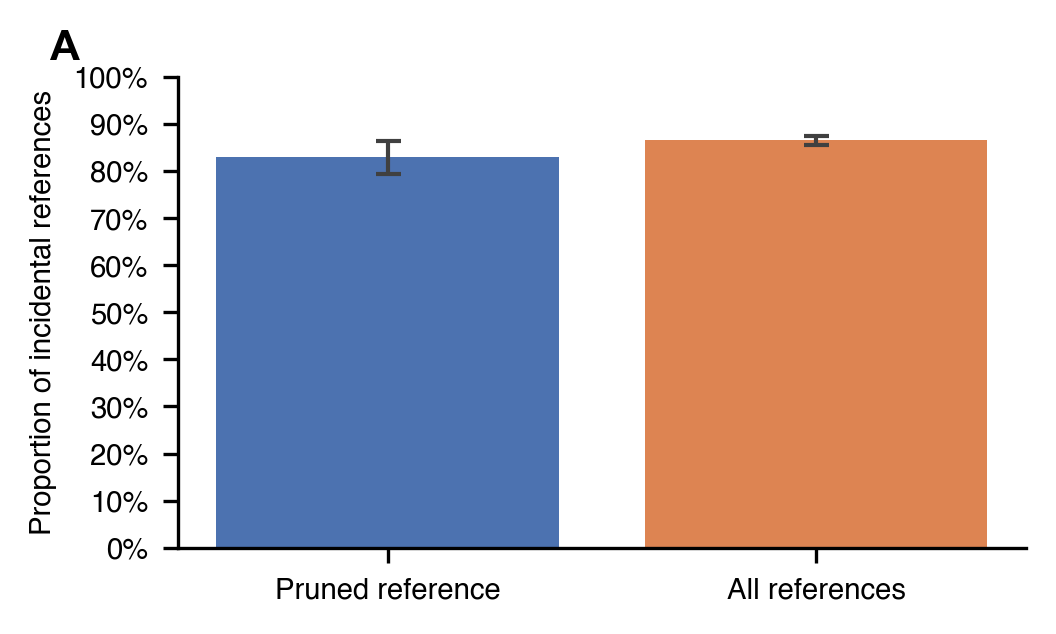}

	\vspace{-0.6 cm}
	\caption{\textbf{Most of the cut references in the pruning experiment are incidental.} When extracting contextual information on the cited references that are removed during the pruning experiment, we find that more than $80\%$ of them are classified as \textit{incidental} (related work and comparison) instead of \textit{highly influential} (using and/or extending the work), see \cite{valenzuela2015identifying} for more details on the classification algorithm. Here, we use the \textit{SemanticScholar} API for a random sample of $10,000$ papers to extract contextual information on the cited references. Since the classification algorithm relies on the full manuscript text of the citing paper, due to copyright restrictions, we can only retrieve this metadata for $1,180$ papers, of which $555$ have at least one influential reference, $975$ have an available classification for the pruned reference, and $445$ meet both conditions. For the pruned reference, we focus on the step from the observed CD index to level one, see \cite{methods} for more details. (\textbf{A}) Among these $445$ papers, both groups are predominantly incidental. The mean proportions are $82.9\%$ for the pruned references and $86.5\%$ for all references. Error bars show $95\%$ confidence intervals.}
	\label{supplementary_fig: influential_citation_count}
\end{figure}

\begin{table}[h!]
\centering
\caption{\textbf{Various disruption indices of Nobel prize-winning papers reveal conceptual difficulties.}
        This table displays various disruption indices of Nobel prize-winning papers with a ten-year forward citation window and evaluates their rank for different aggregators (mean, median). The disruption indicators shown are $\mathrm{CD}_{10}^{(\mathrm{no~k})}$, $\mathrm{mCD}_{10}$, $\mathrm{CD}_{10}^{(\mathrm{paper~norm})}$, $\mathrm{CD}_{10}^{(\mathrm{field~norm})}$, $\mathrm{CD}_{10}^{(5)}$, and $\mathrm{CD}_{10}^{(5,~\mathrm{no~k})}$. A detailed definition of the disruption indicators can be found in the subsection on the CD index in \cite{methods}.
        For most disruption indicators, we consider $300$ Nobel prize-winning papers in \textit{SciSciNet} \cite{lin2023sciscinet}, identified via \cite{li2019dataset}, published between $1945$ and $2012$, with at least one reference and one forward citation recorded in the database. For the
        $\mathrm{CD}_{10}^{(5)}$ and $\mathrm{CD}_{10}^{(5,~\mathrm{no~k})}$ index we impose a stricter threshold on the reference count of five to avoid that every value, where defined, is either non-negative ($\mathrm{CD}_{10}^{(5)}$), or exactly equal to one ($\mathrm{CD}_{10}^{(5,~\mathrm{no~k})}$), see Supplementary Fig.~\ref{supplementary_fig: different_indicators_envelope}\textbf{G-H}, reducing the sample size to $264/263$. In accordance with \cite{wu2019large}, we create a control group of papers ($n=2,186,465$) that have been published in the same journals ($82$ in total) as the prize-winning work and within the same time span. We can also ensure that the citation window precedes the award by considering a subset of papers which received the prize more than $10$ years after publication. This reduces the sample size from $300$ to $213$ (resp.\ from $264/263$ to $188/187$). First, we note that the evaluation method used in \cite{wu2019large}, considering the rank of the mean in the sample, seemingly confirms that the CD indices with squishing term ($\mathrm{mCD}_{10}$, $\mathrm{CD}_{10}^{(\mathrm{paper~norm})}$, $\mathrm{CD}_{10}^{(\mathrm{field~norm})}$, and  $\mathrm{CD}_{10}^{(5)}$) are able to detect Nobel prize-winning papers. However, the rank of the mean used in \cite{wu2019large} is not clearly specified, as it typically does not correspond to the mean rank, unlike the median, which is commonly used for ordinal data. Moreover, including post-award citations could lead to a circular conclusion about the ability of the measure to identify Nobel prize-winning papers. Therefore, using the rank of the median together with citation windows that precede the award is methodologically justified. Here, the rank of the median ranges from the top $5\%$ to the top $29\%$, with the $\mathrm{CD}_{10}^{(5)}$ index showing the best performance.}
	\label{tab2}
\vspace{0.5 cm}
\setlength{\tabcolsep}{4pt}
\begin{tabular}{lllllll}
& $\mathrm{CD}_{10}^{(\mathrm{no~k})}$ & $\mathrm{mCD}_{10}$ & $\mathrm{CD}_{10}^{\mathrm{(paper~norm)}}$ & $\mathrm{CD}_{10}^{\mathrm{(field~norm)}}$ & $\mathrm{CD}_{10}^{(5)}$ & $\mathrm{CD}_{10}^{(\mathrm{5, \:no~k})}$ \\
\hline
\textbf{Mean} & $0.1107$ & $104.5463$ & $0.0991$ & $0.0996$ & $0.1470$ & $0.7734$  \\
\textit{control for award} & $0.0332$ & $42.4048$ & $0.0685$ & $0.0688$ & $0.1167$ & $0.7358$  \\
\hline
\textbf{Rank of mean} & Top $20\%$ & Top $1\%$ & Top $6\%$ & Top $6\%$ & Top $2\%$ & Top $32\%$ \\
\textit{control for award} & Top $22\%$ & Top $1\%$ & Top $7\%$ & Top $7\%$ & Top $2\%$ & Top $33\%$  \\
\hline
\textbf{Mean rank} & Top $26\%$ & Top $38\%$ & Top $35\%$ & Top $35\%$ & Top $13\%$ & Top $30\%$  \\
\textit{control for award} & Top $29\%$ & Top $45\%$ & Top $41\%$ & Top $41\%$ & Top $15\%$ & Top $31\%$  \\
\hline
\textbf{Median} & $0.1111$ & $1.1392$ & $0.0167$ & $0.0159$ & $0.0787$ & $0.9173$  \\
\textit{control for award} & $0.0000$ & $0.0000$ & $0.0000$ & $0.0000$ & $0.0689$ & $0.8806$  \\
\hline
\textbf{Rank of median} & Top $20\%$ & Top $5\%$ & Top $12\%$ & Top $12\%$ & Top $4\%$ & Top $28\%$  \\
\textit{control for award} & Top $24\%$ & Top $24\%$ & Top $24\%$ & Top $24\%$ & Top $5\%$ & Top $29\%$  \\
\hline
\end{tabular}
\end{table}

\begin{figure}
	\centering
	\includegraphics[width=1\textwidth]{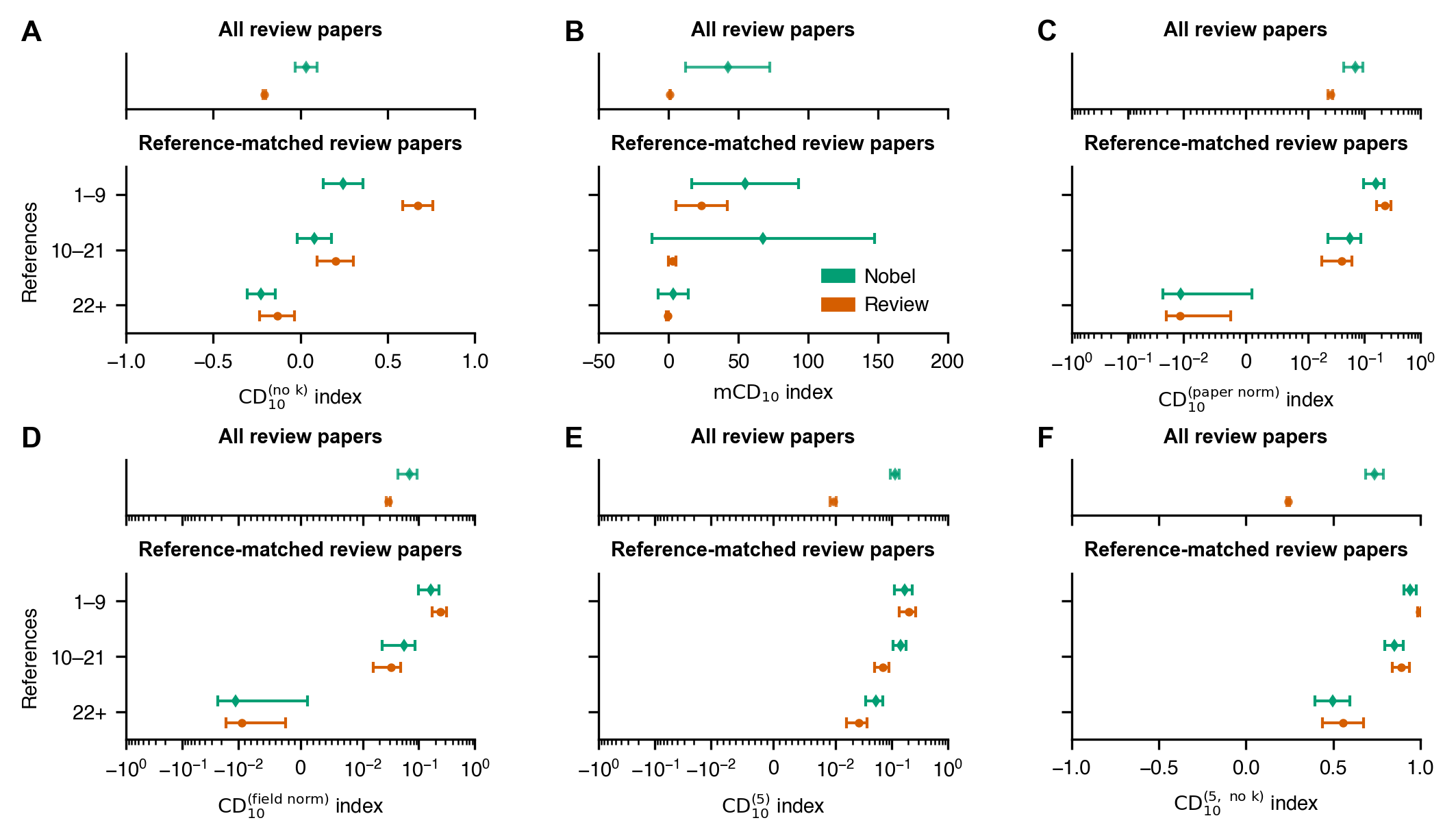}

	\vspace{-0.6 cm}
	\caption{\textbf{For various variants of the disruption indicator, Nobel prize-winning papers are indistinguishable from review papers when controlling for the reference count.} The disruption indicators shown are $\mathrm{CD}_{10}^{(\mathrm{no~k})}$, $\mathrm{mCD}_{10}$, $\mathrm{CD}_{10}^{(\mathrm{paper~norm})}$, $\mathrm{CD}_{10}^{(\mathrm{field~norm})}$, $\mathrm{CD}_{10}^{(5)}$, and $\mathrm{CD}_{10}^{(5,~\mathrm{no~k})}$. A detailed definition of the disruption indicators can be found in the subsection on the CD index in \cite{methods}. Consistent with Supplementary Table \ref{tab2}, we avoid the potential circularity from post-award citations by including only papers that received the Nobel prize more than ten years after publication, resulting in a sample of $213$ (resp.\ $188/187$) Nobel prize-winning papers from \textit{SciSciNet} \cite{lin2023sciscinet}, identified via \cite{li2019dataset}, published between $1945$ and $2012$, with at least one reference and one forward citation (resp.\ with at least five references for $\mathrm{CD}_{10}^{(5)}$ and $\mathrm{CD}_{10}^{(5,~\mathrm{no~k})}$). In accordance with \cite{wu2019large}, we create a control group of papers ($n=2,186,465$) that have been published in the same journals ($82$ in total) as the prize-winning work and within the same time span. Review papers ($n=17,840$; $n=16,616/16,488$ for $\mathrm{CD}_{10}^{(5)}$ and $\mathrm{CD}_{10}^{(5,~\mathrm{no~k})}$ with at least five references) are identified as described in \cite{wu2019large}. Matched comparisons retain only pairs with defined indices, that is $213$ in panels (A)--(D), $188$ in panel (E), and $184$ in panel (F). Error bars show $95 \%$ confidence intervals. (\textbf{A}--\textbf{F}) Compared to the full sample of review papers, Nobel prize-winning work seems to be more disruptive for various disruption indicators. However, when compared to the sample of reference-matched review papers (same matching strategy as in Fig.~\ref{fig2: nobel_vs_review}), we see that all indices are biased by the reference count for both Nobel prize-winning work and review papers. Furthermore, across bins, Nobel prize-winning papers are barely distinguishable from the sample of reference-matched review papers.
    }
	\label{supplementary_fig: nobel_review_different_indicators}
\end{figure}

\begin{figure}
    \centering
    \includegraphics[width=1\textwidth]{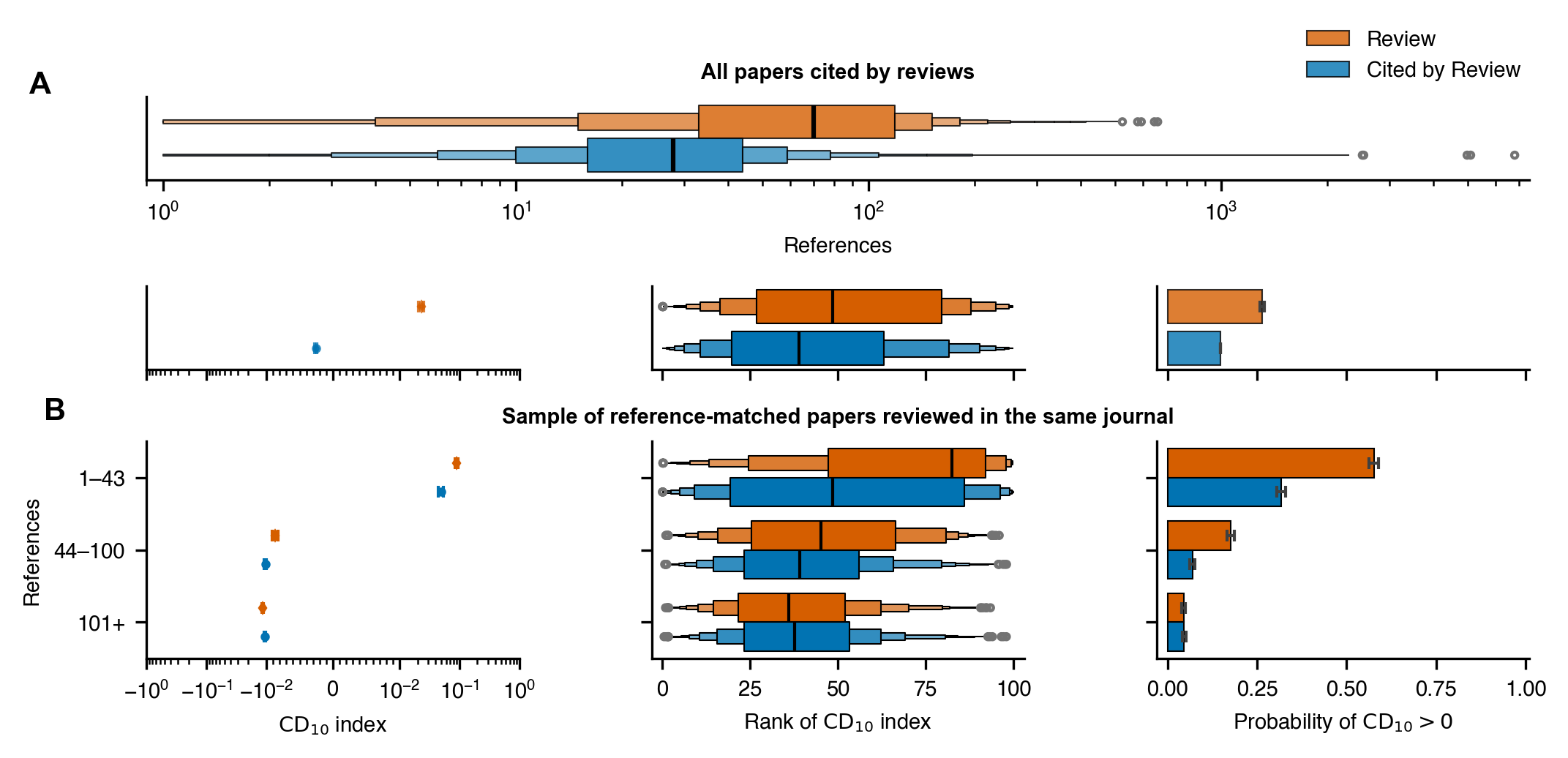}
    \caption{\textbf{Review papers appear at least as disruptive as the papers they review, even when controlling for the reference count.} We compare review papers ($n=17,840$, published between $1945$ and $2012$) with papers cited by reviews ($n=848,703$, published between $1930$ and $2012$) in \textit{SciSciNet} \cite{lin2023sciscinet}, with at least one reference and one forward citation, using a ten-year forward citation window. Review papers are identified as described in \cite{wu2019large}. Papers cited by reviews exclude review papers themselves, and each cited paper is counted once. Error bars show $95\%$ confidence intervals. (\textbf{A}) Letter-value plots display the reference distributions, highlighting that review papers cite more references. Across multiple scales of measurement, review papers appear more disruptive than the papers they review. This contrasts with the aggregate comparison in \cite{wu2019large}, where papers cited by reviews had a higher mean CD index. The mean CD index values are shown on a symmetric log-scale, which is linear around $0$ and logarithmic elsewhere. (\textbf{B}) To account for the systematic bias caused by the reference count, we split the review papers into three reference bins. For each review, we select, where possible, one paper without replacement from the pool of papers cited by reviews published in the same journal, prioritizing an identical reference count (allowing a deviation of at most one) and then minimizing differences in publication years. This results in $17,709$ matched pairs. Across reference bins, review papers still appear more disruptive or similarly disruptive to the reference-matched papers cited by reviews.}
    \label{supplementary_fig: review_vs_cited_by_review}
\end{figure}

\begin{figure}
    \centering
    \includegraphics[width=1\textwidth]{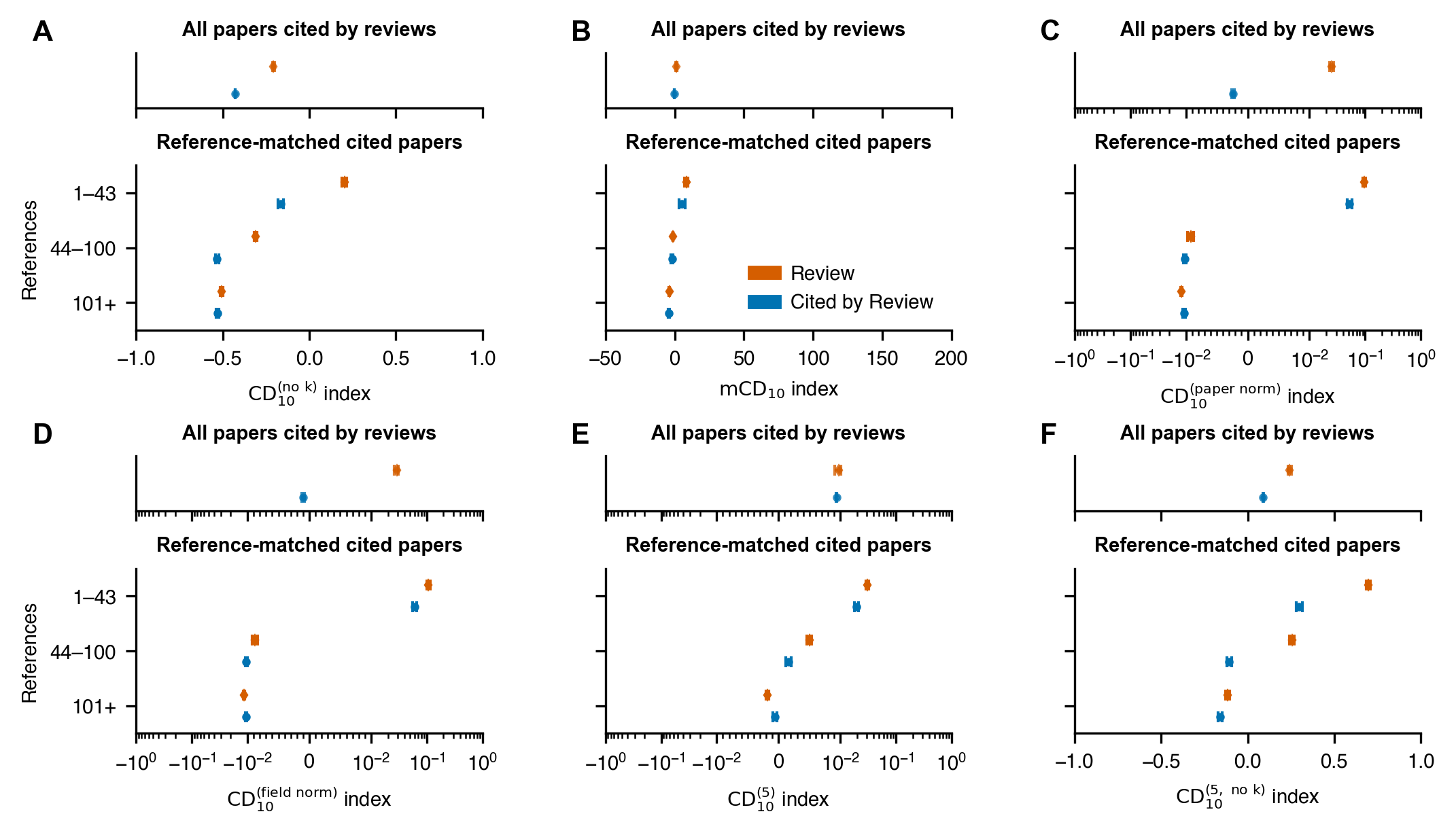}
    \caption{\textbf{For various variants of the disruption indicator, review papers appear at least as disruptive as the papers they review when controlling for the reference count.} The disruption indicators shown are $\mathrm{CD}_{10}^{(\mathrm{no~k})}$, $\mathrm{mCD}_{10}$, $\mathrm{CD}_{10}^{(\mathrm{paper~norm})}$, $\mathrm{CD}_{10}^{(\mathrm{field~norm})}$, $\mathrm{CD}_{10}^{(5)}$, and $\mathrm{CD}_{10}^{(5,\mathrm{no~k})}$. A detailed definition of the disruption indicators can be found in the subsection on the CD index in \cite{methods}. Results cover the same populations and ten-year forward citation window as in Fig.~\ref{supplementary_fig: review_vs_cited_by_review}. Each panel includes only papers with defined indices, with at least five references required for $\mathrm{CD}_{10}^{(5)}$ and $\mathrm{CD}_{10}^{(5,\mathrm{no~k})}$. Matched comparisons retain only pairs with defined indices, that is $17,709$, $17,709$, $17,709$, $17,709$, $16,485$, and $16,311$ in panels (A)--(F), respectively. Error bars show $95\%$ confidence intervals. (\textbf{A}--\textbf{F}) Compared to the full sample of papers cited by reviews, review papers appear more disruptive for various disruption indicators. When compared to the sample of reference-matched papers (same matching strategy as in Fig.~\ref{supplementary_fig: review_vs_cited_by_review}), review papers generally remain more disruptive or similarly disruptive across reference bins, with small reversals for some indicators in the highest-reference bin.}
    \label{supplementary_fig: review_vs_cited_by_review_different_indicators}
\end{figure}

\begin{figure}
    \centering
    \includegraphics[width=1\textwidth]{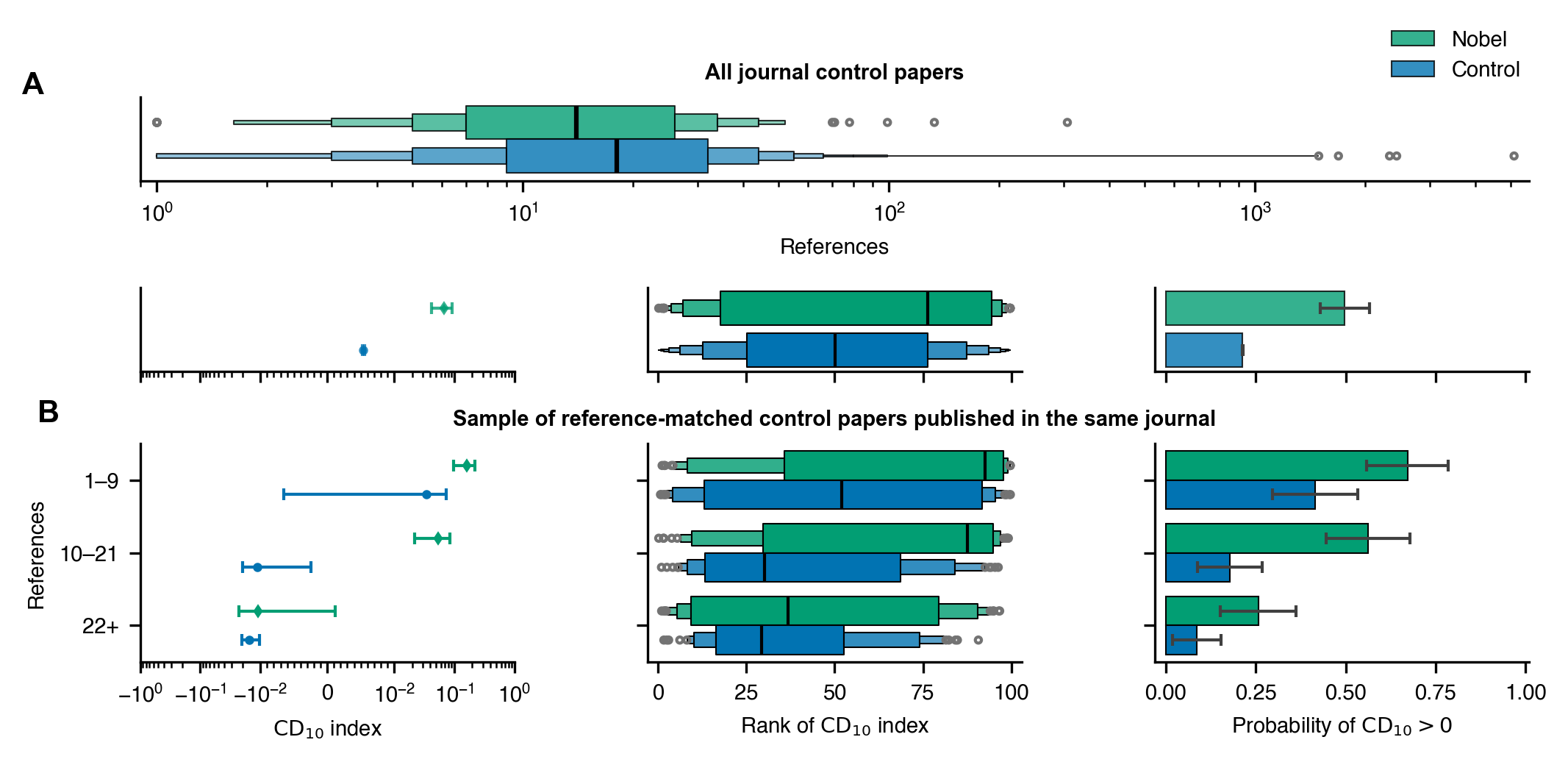}
    \caption{\textbf{Nobel prize-winning papers show slightly higher CD indices than papers published in the same journals, with differences varying across reference bins.} Consistent with Table~\ref{tab1}, we avoid the potential circularity from post-award citations by including only papers that received the Nobel prize more than ten years after publication, resulting in a sample of $213$ Nobel prize-winning papers from \textit{SciSciNet} \cite{lin2023sciscinet}, identified via \cite{li2019dataset}, published between $1945$ and $2012$, with at least one reference and one forward citation. We compare these with control papers ($n=2,165,202$) published in the same journals and within the same time span, excluding prize-winning work and other identified papers by Nobel laureates. We consider a ten-year forward citation window. Percentile ranks use the same reference population as in Fig.~\ref{fig2: nobel_vs_review}. Error bars show $95\%$ confidence intervals. (\textbf{A}) Letter-value plots display the reference distributions, showing that Nobel prize-winning papers cite fewer references. Nobel prize-winning work appears more disruptive across multiple scales of measurement. The mean CD index values are shown on a symmetric log-scale, which is linear around $0$ and logarithmic elsewhere. (\textbf{B}) To account for the systematic bias caused by the reference count, we split the Nobel prize-winning papers into three reference bins. For each paper, we select one control paper from the same journal without replacement, prioritizing an identical reference count (allowing a deviation of at most one) and then minimizing differences in publication years. This results in $213$ matched pairs. Our approach is similar to the robustness check in \cite{wei2023quantifying}, which selects controls with similar reference counts and team sizes. Examining these matched comparisons within reference bins nuances the higher CD indices reported in that check. Differences in percentile ranks and the probability of $\mathrm{CD}>0$ are less pronounced in the 1--9-reference bin and most pronounced in the 10--21-reference bin. In the bin with $22$ or more references, the differences are smallest on all three scales of measurement, with only a slight advantage for Nobel prize-winning papers in the mean CD index and median percentile rank, and a clearer one in the probability of $\mathrm{CD}>0$.}
    \label{supplementary_fig: nobel_vs_journal_control}
\end{figure}

\begin{figure}
    \centering
    \includegraphics[width=1\textwidth]{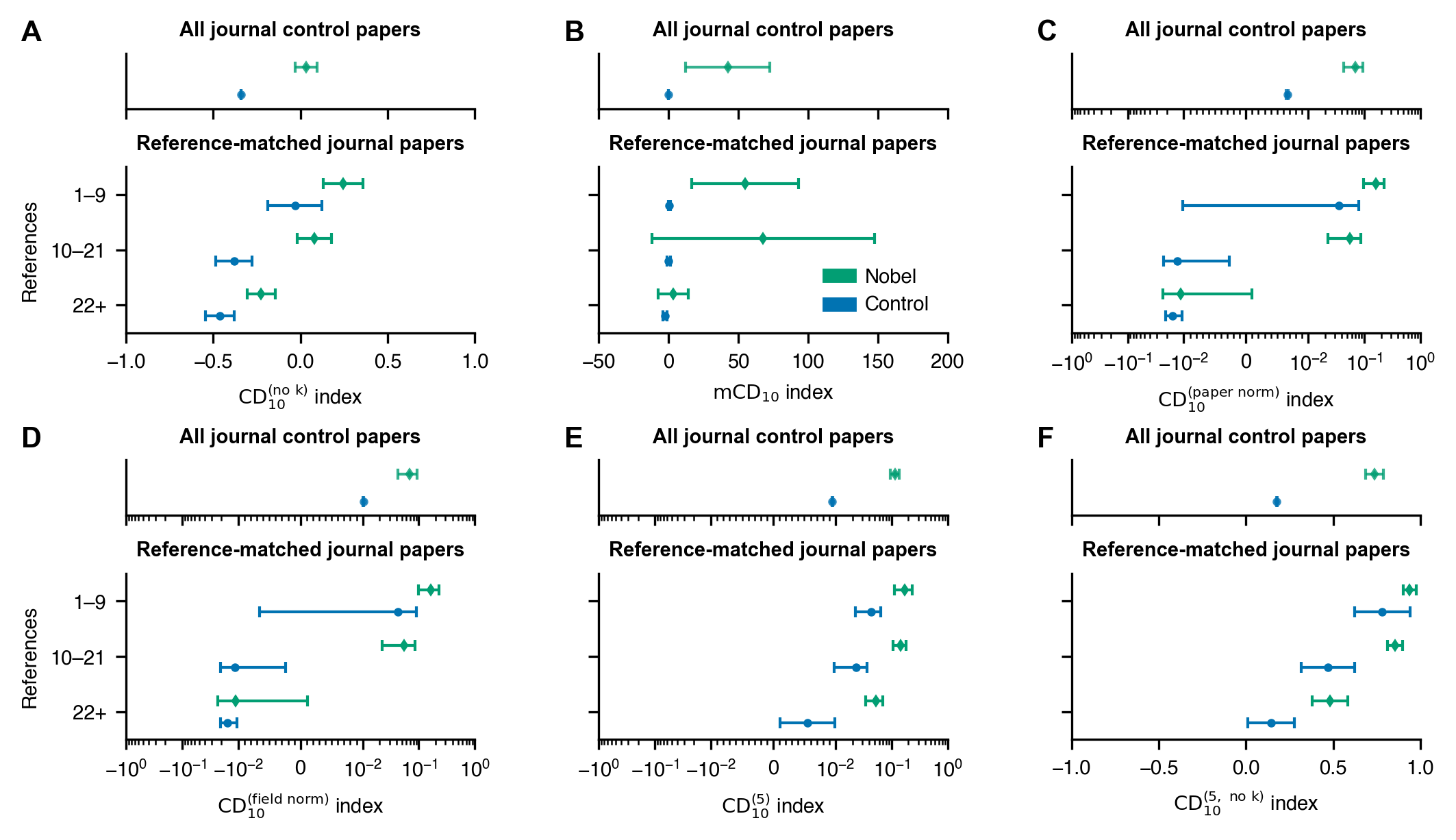}
    \caption{\textbf{Across various disruption indicators, Nobel prize-winning papers show higher mean values than papers published in the same journals, with differences varying across reference bins.} The disruption indicators shown are $\mathrm{CD}_{10}^{(\mathrm{no~k})}$, $\mathrm{mCD}_{10}$, $\mathrm{CD}_{10}^{(\mathrm{paper~norm})}$, $\mathrm{CD}_{10}^{(\mathrm{field~norm})}$, $\mathrm{CD}_{10}^{(5)}$, and $\mathrm{CD}_{10}^{(5,\mathrm{no~k})}$. A detailed definition of the disruption indicators can be found in the subsection on the CD index in \cite{methods}. Results cover the same populations and ten-year forward citation window as in Fig.~\ref{supplementary_fig: nobel_vs_journal_control}. Each panel includes only papers with defined indices, with at least five references required for $\mathrm{CD}_{10}^{(5)}$ and $\mathrm{CD}_{10}^{(5,\mathrm{no~k})}$. Matched comparisons retain only pairs with defined indices, that is $213$ in panels (A)--(D), $188$ in panel (E), and $168$ in panel (F). Error bars show $95\%$ confidence intervals. (\textbf{A}--\textbf{F}) Compared to the full sample of papers published in the same journals, Nobel prize-winning papers show higher mean values across the disruption indicators. When compared to the sample of reference-matched control papers (same matching strategy as in Fig.~\ref{supplementary_fig: nobel_vs_journal_control}), the separation mostly persists across disruption indicators, although the confidence intervals overlap in some reference bins.}
    \label{supplementary_fig: nobel_vs_journal_control_different_indicators}
\end{figure}

\begin{figure}
	\centering
	\includegraphics[width=1\textwidth]{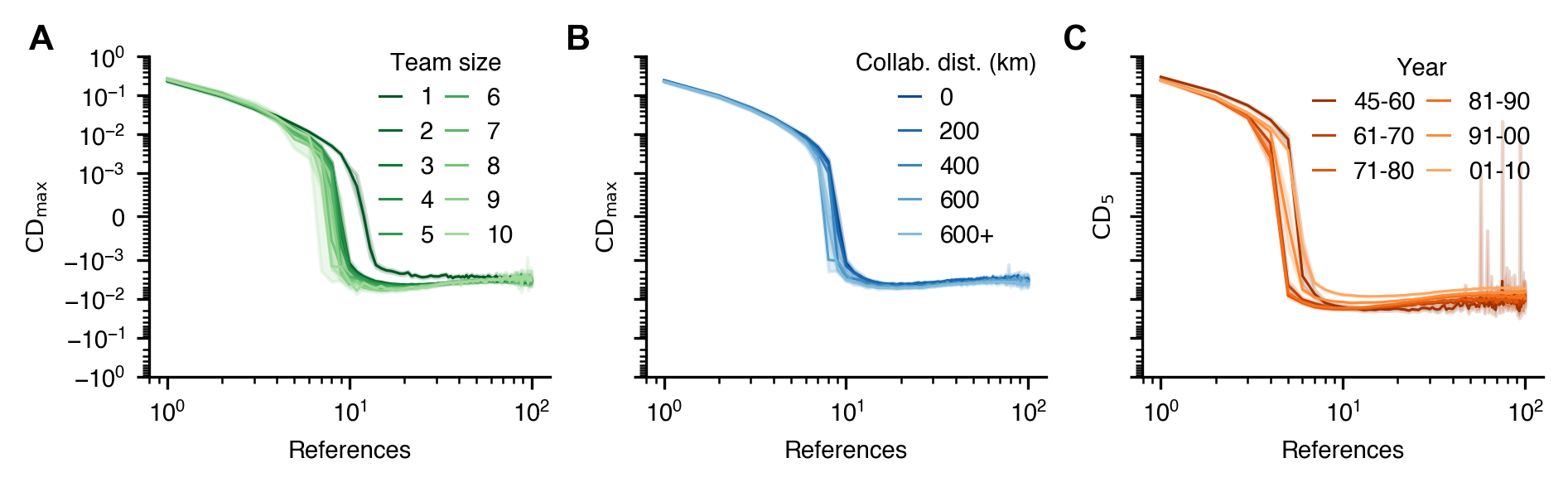}

	\vspace{-0.5 cm}
	\caption{\textbf{The systematic bias of the CD index caused by the reference count is qualitatively similar across team sizes, collaboration distances, and publication periods.} This figure displays that the influence of the reference count on the CD index is qualitatively similar across team sizes, collaboration distances, and publication periods, as studied in \cite{wu2019large, lin2023remote, park2023papers}. Results cover the intersection between journal publications in \textit{SciSciNet} \cite{lin2023sciscinet} ($n=29,375,404$, 1945–2017, with at least one reference and forward citation) and the replication data from \cite{wu2019large, lin2023remote} (resp.\ up to $2010$ as considered in \cite{park2023papers}). This includes $15,655,667$ papers for panel (A), $12,020,227$ papers for panel (B), and $18,480,761$ papers for panel (C). The CD index is shown on a symmetric log-scale, which is linear around zero and logarithmic elsewhere. Shaded bands show $95\%$ confidence intervals. (\textbf{A})~The CD index with a maximum forward citation window (as in \cite{wu2019large}) is plotted against the reference count for different team sizes. The nearly identical curves suggest that the systematic bias of the CD index caused by the reference count (Fig.~\ref{fig1: mechanistic_explanation}\textbf{B}) is qualitatively similar across team sizes. The small right shift for solo authors and a medium reference count is consistent with the remaining effect from the regression analyses (Figs.~\ref{supplementary_fig: disruption_studies_regression_margins}--\ref{supplementary_fig: disruption_studies_more_regression_margins}). (\textbf{B}) The analogous observation for remoteness, with a maximum forward citation window as used in \cite{lin2023remote}. (\textbf{C}) The analogous observation for publication time, with a forward citation window of five years as used in \cite{park2023papers}. The higher CD indices of papers published in $1945$--$1960$ at low reference counts may contribute to the remaining marginal effect before $1970$ shown in Fig.~\ref{supplementary_fig: disruption_studies_regression_margins}.}
	\label{supplementary_fig: causal_one_way}
\end{figure}

\begin{figure}
	\centering
	\includegraphics[width=1\textwidth]{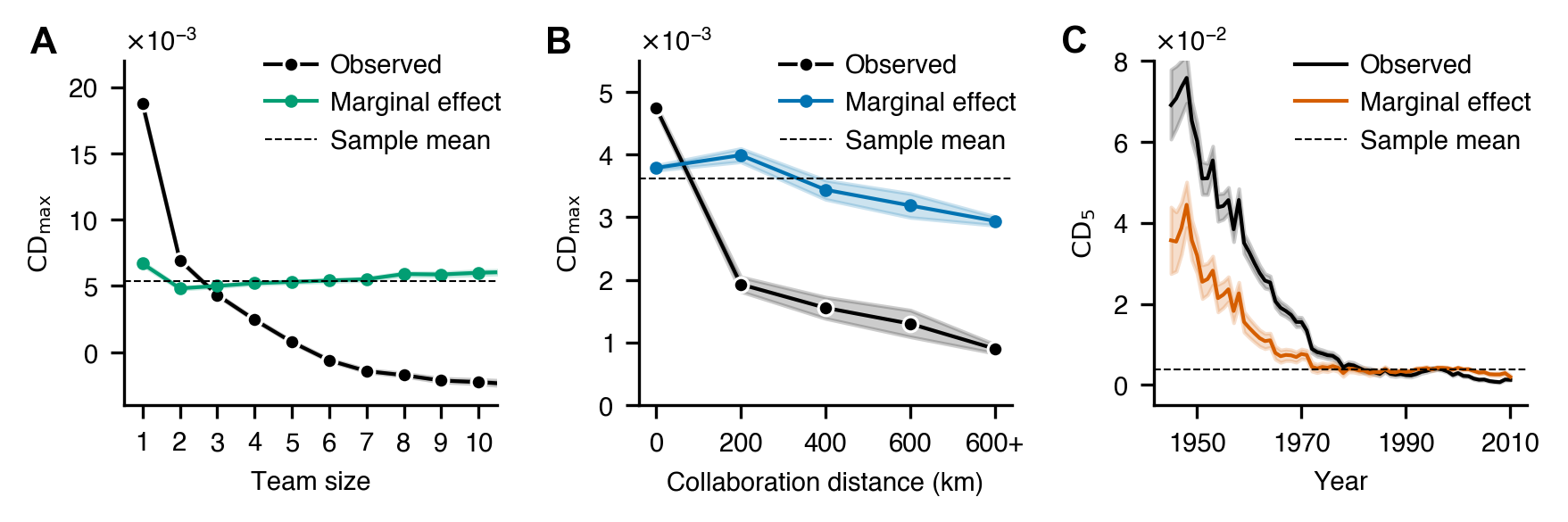}

	\vspace{-0.5 cm}
	\caption{\textbf{Multivariate regressions with reference dummies confirm that multiple disruption studies reflect relative frequency shifts in the reference distributions rather than genuine patterns.} This figure displays that the systematic bias on the CD index caused by the reference count largely explains the reported effects in \cite{wu2019large, lin2023remote} (and the remaining effects in \cite{park2023papers} after the removal of dataset artefacts \cite{holst2026dataset}) through multivariate regression analyses (Tables \ref{tab:regression_wu_data}--\ref{tab:regression_park_data_2}). Results cover the intersection between journal publications in \textit{SciSciNet} \cite{lin2023sciscinet} ($n=29,375,404$, 1945–2017, with at least one reference and forward citation) and the replication data from \cite{wu2019large, lin2023remote} (resp.\ up to $2010$ as considered in \cite{park2023papers}). This includes $15,655,667$ papers for panel (A), $12,020,227$ papers for panel (B), and $18,480,761$ papers for panel (C). The multivariate regression models include dummies for $1$ to $50$ references to account for the non-linear relation between the reference count and the CD index, see Eqs. \ref{regression_wu_data}--\ref{regression_park_data}. The marginal effects complement the reshuffling results in Fig.~\ref{fig3: disruption_studies} by showing the remaining effects after adjustment for reference count and other potential confounders. Shaded bands show $95\%$ confidence intervals. (\textbf{A})~The marginal effect of team size for the CD index with a maximum forward citation window (as in \cite{wu2019large}) is nearly identical to the sample mean, with solo authors and large teams being slightly more disruptive. These results suggest that the reference count accounts for a substantial part of the observed effect, see Fig.~\ref{fig3: disruption_studies}\textbf{A}. (\textbf{B}) The marginal effect of collaboration distance for the CD index with a maximum forward citation window (as in \cite{lin2023remote}) hovers around the sample mean, with collaboration distance of $200$ km being most disruptive. Again, these results suggest that the reference count accounts for a substantial part of the observed effect, see Fig.~\ref{fig3: disruption_studies}\textbf{B}. (\textbf{C}) The marginal effect of time for the CD index with a five-year forward citation window (as in \cite{park2023papers}) is reduced relative to the observed curve before $1970$ and nearly identical to the sample mean from $1970$ onwards. Similarly, these results suggest that the reference count accounts for a substantial part of the observed trend after removing dataset artefacts \cite{holst2026dataset}, see Fig.~\ref{fig3: disruption_studies}\textbf{C}.
    }
	\label{supplementary_fig: disruption_studies_regression_margins}
\end{figure}

\begin{figure}
	\centering
	\includegraphics[width=1\textwidth]{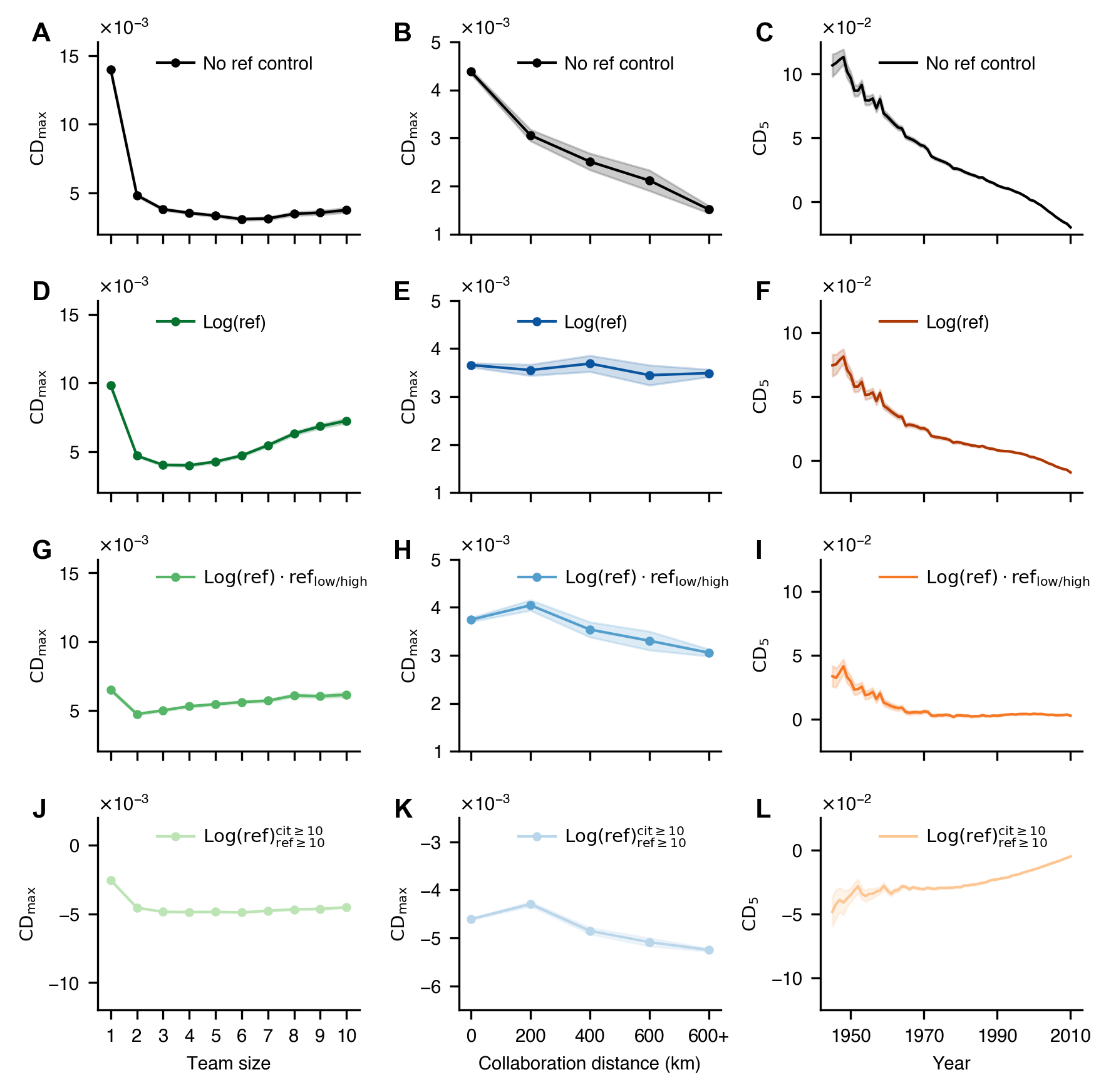}

	\vspace{-0.5 cm}
	\caption{\textbf{Multivariate regressions with various reference controls yield quantitatively and sometimes even qualitatively different trends.} This figure displays the marginal effects of team size, collaboration distance, and time for the regression specifications presented in Tables~\ref{tab:regression_wu_data_more_regressions}--\ref{tab:regression_park_data_more_regressions_2}. Results cover the intersection between journal publications in \textit{SciSciNet} \cite{lin2023sciscinet} ($n=29,375,404$, 1945–2017, with at least one reference and forward citation) and the replication data from \cite{wu2019large, lin2023remote} (resp.\ up to $2010$ as considered in \cite{park2023papers}). This includes $15,655,667$ papers for panels (A, D, G), $12,020,227$ papers for panels (B, E, H), and $18,480,761$ papers for panels (C, F, I). For panels (J, K, L) we further subset to papers with at least ten references and forward citations \cite{leibel2024we}, reducing the sample sizes to $8,458,269$ (J), $6,649,991$ (K), and $5,093,852$ (L) papers, respectively. For all disruption studies, the marginal effects show contradictory trends, where only the effect of solo authors persists across specifications. Shaded bands show $95\%$ confidence intervals.
    }
	\label{supplementary_fig: disruption_studies_more_regression_margins}
\end{figure}

\begin{figure}
	\centering
	\includegraphics[width=1\textwidth]{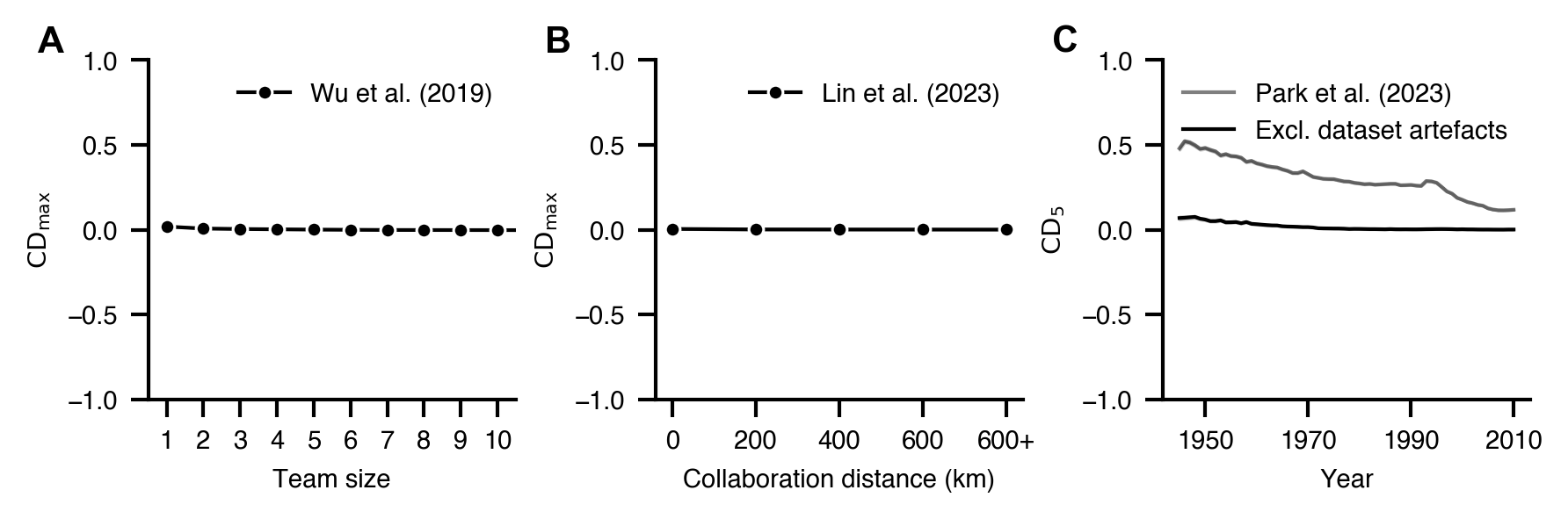}

	\vspace{-0.5 cm}
	\caption{\textbf{The effect sizes of multiple disruption studies are negligible compared to the full range of the CD index.} This figure displays the effects reported in \cite{wu2019large, lin2023remote} (resp. the remaining effects in \cite{park2023papers} after the removal of dataset artefacts \cite{holst2026dataset}) on the full range of the CD index from $-1$ to $1$. Results cover the intersection between journal publications in \textit{SciSciNet} \cite{lin2023sciscinet} ($n=29,375,404$, 1945–2017, with at least one reference and forward citation) and the replication data from \cite{wu2019large, lin2023remote} (resp.\ up to $2010$ as considered in \cite{park2023papers}). This includes $15,655,667$ papers for panel (A), $12,020,227$ papers for panel (B), and $18,480,761$ papers for the black curve in panel (C). The grey curve in panel (C) additionally includes papers with zero references or zero forward citations ($n=29,064,310$). Shaded bands correspond to $95 \%$ confidence intervals. (\textbf{A})~The mean CD index with a maximum forward citation window (as in \cite{wu2019large}) is plotted against team size, revealing a nearly flat curve at this scale. (\textbf{B}) The analogous observation for remoteness, with a maximum forward citation window as used in \cite{lin2023remote}. (\textbf{C}) The analogous observation for publication time, with a forward citation window of five years as used in \cite{park2023papers}. The nearly flat bottom curve shows the remaining effect after removing dataset artefacts \cite{holst2026dataset}, as wrongly including papers with zero references boosted the effect sizes reported in \cite{park2023papers} (top curve).
    }
	\label{supplementary_fig: disruption_studies_range_cd_index}
\end{figure}

\begin{table}[ht]
\centering
\caption{Regression model for the effect of team size on $\mathrm{CD}_{\mathrm{max}}$.}
\vspace{0.5 cm}
\label{tab:regression_wu_data}
\footnotesize
\renewcommand{\arraystretch}{1}
\setlength{\tabcolsep}{3.5pt}
\begin{tabular}{lllc}
Variables & Coefficient & Robust std. err. & 95\% confidence interval \\
\hline
Team size=2       & $-1.86\mathrm{e}{-3}^{***}$ & $7.35\mathrm{e}{-5}$  & $[-2.01\mathrm{e}{-3},\, -1.72\mathrm{e}{-3}]$ \\
Team size=3       & $-1.68\mathrm{e}{-3}^{***}$ & $7.15\mathrm{e}{-5}$  & $[-1.82\mathrm{e}{-3},\, -1.54\mathrm{e}{-3}]$ \\
Team size=4       & $-1.48\mathrm{e}{-3}^{***}$ & $7.18\mathrm{e}{-5}$  & $[-1.62\mathrm{e}{-3},\, -1.34\mathrm{e}{-3}]$ \\
Team size=5       & $-1.37\mathrm{e}{-3}^{***}$ & $7.25\mathrm{e}{-5}$  & $[-1.52\mathrm{e}{-3},\, -1.23\mathrm{e}{-3}]$ \\
Team size=6       & $-1.27\mathrm{e}{-3}^{***}$ & $7.36\mathrm{e}{-5}$  & $[-1.42\mathrm{e}{-3},\, -1.13\mathrm{e}{-3}]$ \\
Team size=7       & $-1.17\mathrm{e}{-3}^{***}$ & $7.60\mathrm{e}{-5}$  & $[-1.32\mathrm{e}{-3},\, -1.03\mathrm{e}{-3}]$ \\
Team size=8       & $-7.81\mathrm{e}{-4}^{***}$ & $8.11\mathrm{e}{-5}$  & $[-9.40\mathrm{e}{-4},\, -6.22\mathrm{e}{-4}]$ \\
Team size=9       & $-8.15\mathrm{e}{-4}^{***}$ & $8.78\mathrm{e}{-5}$  & $[-9.87\mathrm{e}{-4},\, -6.43\mathrm{e}{-4}]$ \\
Team size=10      & $-6.84\mathrm{e}{-4}^{***}$ & $9.81\mathrm{e}{-5}$  & $[-8.76\mathrm{e}{-4},\, -4.92\mathrm{e}{-4}]$ \\
Team size$\ge$11  & $-6.12\mathrm{e}{-4}^{***}$ & $9.07\mathrm{e}{-5}$  & $[-7.89\mathrm{e}{-4},\, -4.34\mathrm{e}{-4}]$ \\
\hline
$\gamma_1$  (papers per field/year)         & $-5.61\mathrm{e}{-9}^{***}$          & $1.03\mathrm{e}{-9}$ & $[-7.64\mathrm{e}{-9},\, -3.58\mathrm{e}{-9}]$ \\
$\gamma_2$  (refs per field/year)           & $-3.75\mathrm{e}{-4}^{***}$   & $9.37\mathrm{e}{-6}$ & $[-3.94\mathrm{e}{-4},\, -3.57\mathrm{e}{-4}]$ \\
$\gamma_3$  (authors per field/year)        & $1.88\mathrm{e}{-3}^{***}$    & $1.33\mathrm{e}{-4}$ & $[1.62\mathrm{e}{-3},\, 2.14\mathrm{e}{-3}]$ \\
$\alpha$ (constant)                          & $5.31\mathrm{e}{-3}^{***}$    & $2.27\mathrm{e}{-4}$ & $[4.87\mathrm{e}{-3},\, 5.76\mathrm{e}{-3}]$ \\
\hline
\end{tabular} \\
\vspace{0cm}
\small
\begin{flushleft}
{\footnotesize Note: Number of observations = $15,655,667$; Fixed effects: references and field; Adjusted $\mathrm{R}^2=0.23$. Estimates are from an OLS regression (Eq. \ref{regression_wu_data}) and significance levels are for a two-sided t-test with a $\mathrm{H}_0$ of the regression coefficient being equal to zero (\textsuperscript{***}$p<0.01$, \textsuperscript{**}$p<0.05$, \textsuperscript{*}$p<0.1$). Standard errors are robust.}
\end{flushleft}
\end{table}

\begin{table}[ht]
\centering
\caption{Regression model for the effect of collaboration distance on $\mathrm{CD}_{\mathrm{max}}$.}
\vspace{0.5 cm}
\label{tab:regression_remote_team_data}
\footnotesize
\renewcommand{\arraystretch}{1}
\setlength{\tabcolsep}{3.5pt}
\begin{tabular}{lllc}
Variables & Coefficient & Robust std. err. & 95\% confidence interval \\
\hline
Collaboration distance=200 km  & $2.02\mathrm{e}{-4}^{***}$  & $5.68\mathrm{e}{-5}$  & $[9.11\mathrm{e}{-5},\, 3.14\mathrm{e}{-4}]$ \\
Collaboration distance=400 km  & $-3.49\mathrm{e}{-4}^{***}$  & $8.04\mathrm{e}{-5}$  & $[-5.07\mathrm{e}{-4},\, -1.92\mathrm{e}{-4}]$ \\
Collaboration distance=600 km  & $-6.01\mathrm{e}{-4}^{***}$ & $9.91\mathrm{e}{-5}$  & $[-7.95\mathrm{e}{-4},\, -4.06\mathrm{e}{-4}]$ \\
Collaboration distance=600+ km & $-8.48\mathrm{e}{-4}^{***}$ & $4.08\mathrm{e}{-5}$  & $[-9.28\mathrm{e}{-4},\, -7.68\mathrm{e}{-4}]$ \\
\hline
$\gamma_1$ (papers per field/year)   & $-9.44\mathrm{e}{-9}^{***}$  & $1.05\mathrm{e}{-9}$  & $[-1.15\mathrm{e}{-8},\, -7.39\mathrm{e}{-9}]$ \\
$\gamma_2$ (refs per field/year)     & $-3.36\mathrm{e}{-4}^{***}$  & $1.00\mathrm{e}{-5}$  & $[-3.56\mathrm{e}{-4},\, -3.16\mathrm{e}{-4}]$ \\
$\gamma_3$ (authors per field/year)  & $2.56\mathrm{e}{-3}^{***}$   & $1.57\mathrm{e}{-4}$  & $[2.25\mathrm{e}{-3},\, 2.87\mathrm{e}{-3}]$ \\
$\alpha$ (constant)                  & $-6.55\mathrm{e}{-4}^{*}$  & $3.38\mathrm{e}{-4}$  & $[-1.32\mathrm{e}{-3},\, 7.14\mathrm{e}{-6}]$ \\
\hline
\end{tabular}
\vspace{0cm}
\begin{flushleft}
\footnotesize Note: Number of observations = $12,020,227$; Fixed effects: references and field; Adjusted $\mathrm{R}^2=0.23$. Estimates are from an OLS regression (Eq. \ref{regression_remote_team_data}) and significance levels are for a two-sided t-test with a $\mathrm{H}_0$ of the regression coefficient being equal to zero (\textsuperscript{***}$p<0.01$, \textsuperscript{**}$p<0.05$, \textsuperscript{*}$p<0.1$). Standard errors are robust.
\end{flushleft}
\end{table}

\begin{table}[ht]
\centering
\caption{Regression model for the effect of time on $\mathrm{CD}_{5}$ (1945--1980).}
\vspace{0.5 cm}
\label{tab:regression_park_data}
\footnotesize
\renewcommand{\arraystretch}{1}
\setlength{\tabcolsep}{3.5pt}
\begin{tabular}{lllc}
Variables & Coefficient & Robust std. err. & 95\% confidence interval \\
\hline
Year=1946  & $-3.15\mathrm{e}{-4}$      & $5.57\mathrm{e}{-3}$   & $[-1.12\mathrm{e}{-2},\,1.06\mathrm{e}{-2}]$ \\
Year=1947  & $3.02\mathrm{e}{-3}$       & $5.28\mathrm{e}{-3}$   & $[-7.33\mathrm{e}{-3},\,1.34\mathrm{e}{-2}]$ \\
Year=1948  & $8.77\mathrm{e}{-3}^{*}$   & $5.03\mathrm{e}{-3}$   & $[-1.09\mathrm{e}{-3},\,1.86\mathrm{e}{-2}]$ \\
Year=1949  & $2.93\mathrm{e}{-5}$       & $4.84\mathrm{e}{-3}$   & $[-9.46\mathrm{e}{-3},\,9.52\mathrm{e}{-3}]$ \\
Year=1950  & $-3.73\mathrm{e}{-3}$      & $4.72\mathrm{e}{-3}$   & $[-1.30\mathrm{e}{-2},\,5.52\mathrm{e}{-3}]$ \\
Year=1951  & $-1.02\mathrm{e}{-2}^{**}$  & $4.66\mathrm{e}{-3}$   & $[-1.93\mathrm{e}{-2},\,-1.09\mathrm{e}{-3}]$ \\
Year=1952  & $-9.56\mathrm{e}{-3}^{**}$      & $4.60\mathrm{e}{-3}$   & $[-1.86\mathrm{e}{-2},\,-5.45\mathrm{e}{-4}]$ \\
Year=1953  & $-7.47\mathrm{e}{-3}^{*}$      & $4.53\mathrm{e}{-3}$   & $[-1.64\mathrm{e}{-2},\,1.41\mathrm{e}{-3}]$ \\
Year=1954  & $-1.43\mathrm{e}{-2}^{***}$ & $4.50\mathrm{e}{-3}$   & $[-2.31\mathrm{e}{-2},\,-5.45\mathrm{e}{-3}]$ \\
Year=1955  & $-1.34\mathrm{e}{-2}^{***}$ & $4.46\mathrm{e}{-3}$   & $[-2.22\mathrm{e}{-2},\,-4.68\mathrm{e}{-3}]$ \\
Year=1956  & $-1.21\mathrm{e}{-2}^{***}$ & $4.44\mathrm{e}{-3}$   & $[-2.08\mathrm{e}{-2},\,-3.38\mathrm{e}{-3}]$ \\
Year=1957  & $-1.74\mathrm{e}{-2}^{***}$& $4.41\mathrm{e}{-3}$   & $[-2.61\mathrm{e}{-2},\,-8.79\mathrm{e}{-3}]$ \\
Year=1958  & $-1.31\mathrm{e}{-2}^{***}$ & $4.38\mathrm{e}{-3}$   & $[-2.16\mathrm{e}{-2},\,-4.48\mathrm{e}{-3}]$ \\
Year=1959  & $-2.01\mathrm{e}{-2}^{***}$& $4.34\mathrm{e}{-3}$   & $[-2.86\mathrm{e}{-2},\,-1.16\mathrm{e}{-2}]$ \\
Year=1960  & $-2.16\mathrm{e}{-2}^{***}$& $4.32\mathrm{e}{-3}$   & $[-3.01\mathrm{e}{-2},\,-1.31\mathrm{e}{-2}]$ \\
Year=1961  & $-2.29\mathrm{e}{-2}^{***}$& $4.30\mathrm{e}{-3}$   & $[-3.13\mathrm{e}{-2},\,-1.45\mathrm{e}{-2}]$ \\
Year=1962  & $-2.41\mathrm{e}{-2}^{***}$& $4.28\mathrm{e}{-3}$   & $[-3.25\mathrm{e}{-2},\,-1.57\mathrm{e}{-2}]$ \\
Year=1963  & $-2.48\mathrm{e}{-2}^{***}$& $4.26\mathrm{e}{-3}$   & $[-3.32\mathrm{e}{-2},\,-1.65\mathrm{e}{-2}]$ \\
Year=1964  & $-2.46\mathrm{e}{-2}^{***}$& $4.25\mathrm{e}{-3}$   & $[-3.30\mathrm{e}{-2},\,-1.63\mathrm{e}{-2}]$ \\
Year=1965  & $-2.77\mathrm{e}{-2}^{***}$& $4.23\mathrm{e}{-3}$   & $[-3.60\mathrm{e}{-2},\,-1.94\mathrm{e}{-2}]$ \\
Year=1966  & $-2.86\mathrm{e}{-2}^{***}$& $4.23\mathrm{e}{-3}$   & $[-3.68\mathrm{e}{-2},\,-2.03\mathrm{e}{-2}]$ \\
Year=1967  & $-2.82\mathrm{e}{-2}^{***}$& $4.22\mathrm{e}{-3}$   & $[-3.65\mathrm{e}{-2},\,-2.00\mathrm{e}{-2}]$ \\
Year=1968  & $-2.83\mathrm{e}{-2}^{***}$& $4.21\mathrm{e}{-3}$   & $[-3.66\mathrm{e}{-2},\,-2.01\mathrm{e}{-2}]$ \\
Year=1969  & $-2.88\mathrm{e}{-2}^{***}$& $4.21\mathrm{e}{-3}$   & $[-3.70\mathrm{e}{-2},\,-2.05\mathrm{e}{-2}]$ \\
Year=1970  & $-2.80\mathrm{e}{-2}^{***}$& $4.20\mathrm{e}{-3}$   & $[-3.62\mathrm{e}{-2},\,-1.98\mathrm{e}{-2}]$ \\
Year=1971  & $-2.83\mathrm{e}{-2}^{***}$& $4.20\mathrm{e}{-3}$   & $[-3.65\mathrm{e}{-2},\,-2.00\mathrm{e}{-2}]$ \\
Year=1972  & $-3.12\mathrm{e}{-2}^{***}$& $4.19\mathrm{e}{-3}$   & $[-3.94\mathrm{e}{-2},\,-2.30\mathrm{e}{-2}]$ \\
Year=1973  & $-3.16\mathrm{e}{-2}^{***}$& $4.19\mathrm{e}{-3}$   & $[-3.98\mathrm{e}{-2},\,-2.34\mathrm{e}{-2}]$ \\
Year=1974  & $-3.12\mathrm{e}{-2}^{***}$& $4.19\mathrm{e}{-3}$   & $[-3.94\mathrm{e}{-2},\,-2.30\mathrm{e}{-2}]$ \\
Year=1975  & $-3.14\mathrm{e}{-2}^{***}$& $4.19\mathrm{e}{-3}$   & $[-3.96\mathrm{e}{-2},\,-2.32\mathrm{e}{-2}]$ \\
Year=1976  & $-3.10\mathrm{e}{-2}^{***}$& $4.19\mathrm{e}{-3}$   & $[-3.92\mathrm{e}{-2},\,-2.28\mathrm{e}{-2}]$ \\
Year=1977  & $-3.14\mathrm{e}{-2}^{***}$& $4.19\mathrm{e}{-3}$   & $[-3.96\mathrm{e}{-2},\,-2.32\mathrm{e}{-2}]$ \\
Year=1978  & $-3.27\mathrm{e}{-2}^{***}$& $4.19\mathrm{e}{-3}$   & $[-4.09\mathrm{e}{-2},\,-2.45\mathrm{e}{-2}]$ \\
Year=1979  & $-3.16\mathrm{e}{-2}^{***}$& $4.19\mathrm{e}{-3}$   & $[-3.98\mathrm{e}{-2},\,-2.34\mathrm{e}{-2}]$ \\
Year=1980  & $-3.17\mathrm{e}{-2}^{***}$& $4.18\mathrm{e}{-3}$   & $[-3.99\mathrm{e}{-2},\,-2.35\mathrm{e}{-2}]$ \\
\hline
\hline
\end{tabular}
\vspace{0cm}
\begin{flushleft}
\footnotesize Note: The table continues on the next page with Supplementary Table \ref{tab:regression_park_data_2}.
\end{flushleft}
\end{table}

\begin{table}[ht]
\centering
\caption{Regression model for the effect of time on $\mathrm{CD}_{5}$ (1981-2010).}
\vspace{0.5 cm}
\label{tab:regression_park_data_2}
\footnotesize
\renewcommand{\arraystretch}{1}
\setlength{\tabcolsep}{3.5pt}
\begin{tabular}{lllc}
Variables & Coefficient & Robust std. err. & 95\% confidence interval \\
\hline
Year=1981  & $-3.21\mathrm{e}{-2}^{***}$& $4.18\mathrm{e}{-3}$   & $[-4.03\mathrm{e}{-2},\,-2.39\mathrm{e}{-2}]$ \\
Year=1982  & $-3.21\mathrm{e}{-2}^{***}$& $4.18\mathrm{e}{-3}$   & $[-4.03\mathrm{e}{-2},\,-2.39\mathrm{e}{-2}]$ \\
Year=1983  & $-3.27\mathrm{e}{-2}^{***}$& $4.18\mathrm{e}{-3}$   & $[-4.09\mathrm{e}{-2},\,-2.45\mathrm{e}{-2}]$ \\
Year=1984  & $-3.24\mathrm{e}{-2}^{***}$& $4.18\mathrm{e}{-3}$   & $[-4.06\mathrm{e}{-2},\,-2.42\mathrm{e}{-2}]$ \\
Year=1985  & $-3.25\mathrm{e}{-2}^{***}$& $4.18\mathrm{e}{-3}$   & $[-4.07\mathrm{e}{-2},\,-2.43\mathrm{e}{-2}]$ \\
Year=1986  & $-3.17\mathrm{e}{-2}^{***}$& $4.18\mathrm{e}{-3}$   & $[-3.99\mathrm{e}{-2},\,-2.35\mathrm{e}{-2}]$ \\
Year=1987  & $-3.24\mathrm{e}{-2}^{***}$& $4.18\mathrm{e}{-3}$   & $[-4.06\mathrm{e}{-2},\,-2.42\mathrm{e}{-2}]$ \\
Year=1988  & $-3.26\mathrm{e}{-2}^{***}$& $4.18\mathrm{e}{-3}$   & $[-4.08\mathrm{e}{-2},\,-2.44\mathrm{e}{-2}]$ \\
Year=1989  & $-3.22\mathrm{e}{-2}^{***}$& $4.18\mathrm{e}{-3}$   & $[-4.04\mathrm{e}{-2},\,-2.40\mathrm{e}{-2}]$ \\
Year=1990  & $-3.24\mathrm{e}{-2}^{***}$& $4.18\mathrm{e}{-3}$   & $[-4.06\mathrm{e}{-2},\,-2.42\mathrm{e}{-2}]$ \\
Year=1991  & $-3.22\mathrm{e}{-2}^{***}$& $4.18\mathrm{e}{-3}$   & $[-4.05\mathrm{e}{-2},\,-2.40\mathrm{e}{-2}]$ \\
Year=1992  & $-3.18\mathrm{e}{-2}^{***}$& $4.19\mathrm{e}{-3}$   & $[-4.00\mathrm{e}{-2},\,-2.36\mathrm{e}{-2}]$ \\
Year=1993  & $-3.17\mathrm{e}{-2}^{***}$& $4.19\mathrm{e}{-3}$   & $[-3.99\mathrm{e}{-2},\,-2.35\mathrm{e}{-2}]$ \\
Year=1994  & $-3.15\mathrm{e}{-2}^{***}$& $4.19\mathrm{e}{-3}$   & $[-3.97\mathrm{e}{-2},\,-2.33\mathrm{e}{-2}]$ \\
Year=1995  & $-3.18\mathrm{e}{-2}^{***}$& $4.19\mathrm{e}{-3}$   & $[-4.01\mathrm{e}{-2},\,-2.36\mathrm{e}{-2}]$ \\
Year=1996  & $-3.15\mathrm{e}{-2}^{***}$& $4.19\mathrm{e}{-3}$   & $[-3.97\mathrm{e}{-2},\,-2.32\mathrm{e}{-2}]$ \\
Year=1997  & $-3.14\mathrm{e}{-2}^{***}$& $4.19\mathrm{e}{-3}$   & $[-3.97\mathrm{e}{-2},\,-2.32\mathrm{e}{-2}]$ \\
Year=1998  & $-3.15\mathrm{e}{-2}^{***}$& $4.19\mathrm{e}{-3}$   & $[-3.98\mathrm{e}{-2},\,-2.33\mathrm{e}{-2}]$ \\
Year=1999  & $-3.19\mathrm{e}{-2}^{***}$& $4.19\mathrm{e}{-3}$   & $[-4.01\mathrm{e}{-2},\,-2.37\mathrm{e}{-2}]$ \\
Year=2000  & $-3.15\mathrm{e}{-2}^{***}$& $4.19\mathrm{e}{-3}$   & $[-3.97\mathrm{e}{-2},\,-2.32\mathrm{e}{-2}]$ \\
Year=2001  & $-3.18\mathrm{e}{-2}^{***}$& $4.20\mathrm{e}{-3}$   & $[-4.00\mathrm{e}{-2},\,-2.36\mathrm{e}{-2}]$ \\
Year=2002  & $-3.18\mathrm{e}{-2}^{***}$& $4.20\mathrm{e}{-3}$   & $[-4.00\mathrm{e}{-2},\,-2.35\mathrm{e}{-2}]$ \\
Year=2003  & $-3.22\mathrm{e}{-2}^{***}$& $4.20\mathrm{e}{-3}$   & $[-4.04\mathrm{e}{-2},\,-2.40\mathrm{e}{-2}]$ \\
Year=2004  & $-3.26\mathrm{e}{-2}^{***}$& $4.20\mathrm{e}{-3}$   & $[-4.08\mathrm{e}{-2},\,-2.44\mathrm{e}{-2}]$ \\
Year=2005  & $-3.25\mathrm{e}{-2}^{***}$& $4.20\mathrm{e}{-3}$   & $[-4.08\mathrm{e}{-2},\,-2.43\mathrm{e}{-2}]$ \\
Year=2006  & $-3.30\mathrm{e}{-2}^{***}$& $4.21\mathrm{e}{-3}$   & $[-4.12\mathrm{e}{-2},\,-2.47\mathrm{e}{-2}]$ \\
Year=2007  & $-3.31\mathrm{e}{-2}^{***}$& $4.21\mathrm{e}{-3}$   & $[-4.13\mathrm{e}{-2},\,-2.48\mathrm{e}{-2}]$ \\
Year=2008  & $-3.31\mathrm{e}{-2}^{***}$& $4.21\mathrm{e}{-3}$   & $[-4.13\mathrm{e}{-2},\,-2.48\mathrm{e}{-2}]$ \\
Year=2009  & $-3.27\mathrm{e}{-2}^{***}$& $4.21\mathrm{e}{-3}$   & $[-4.10\mathrm{e}{-2},\,-2.45\mathrm{e}{-2}]$ \\
Year=2010  & $-3.37\mathrm{e}{-2}^{***}$& $4.22\mathrm{e}{-3}$   & $[-4.19\mathrm{e}{-2},\,-2.54\mathrm{e}{-2}]$ \\
\hline
$\gamma_1$ (papers per field/year) & $1.11\mathrm{e}{-8}^{***}$  & $1.06\mathrm{e}{-9}$    & $[9.07\mathrm{e}{-9},\,1.32\mathrm{e}{-8}]$ \\
$\gamma_2$ (refs per field/year)   & $-6.31\mathrm{e}{-5}^{***}$ & $2.24\mathrm{e}{-5}$    & $[-1.07\mathrm{e}{-4},\,-1.93\mathrm{e}{-5}]$ \\
$\gamma_3$ (authors per field/year)& $3.89\mathrm{e}{-3}^{***}$  & $1.58\mathrm{e}{-4}$    & $[3.58\mathrm{e}{-3},\,4.20\mathrm{e}{-3}]$ \\
$\alpha$ (constant)                 & $8.40\mathrm{e}{-3}^{**}$        & $4.18\mathrm{e}{-3}$    & $[2.03\mathrm{e}{-4},\,1.66\mathrm{e}{-2}]$ \\
\hline
\end{tabular}
\vspace{0cm}
\begin{flushleft}
\footnotesize Note: Number of observations = $18,480,761$; Fixed effects: references and field; Adjusted $\mathrm{R}^2=0.17$. Estimates are from an OLS regression (Eq. \ref{regression_park_data}) and significance levels are for a two-sided t-test with a $\mathrm{H}_0$ of the regression coefficient being equal to zero (\textsuperscript{***}$p<0.01$, \textsuperscript{**}$p<0.05$, \textsuperscript{*}$p<0.1$). Standard errors are robust.
\end{flushleft}
\end{table}

\begin{table}[ht]
\centering
\caption{Regression model for the effect of team size on $\mathrm{CD}_{\mathrm{max}}$ for various controls of the reference count.}
\vspace{0.5 cm}
\label{tab:regression_wu_data_more_regressions}
\footnotesize
\renewcommand{\arraystretch}{1}
\setlength{\tabcolsep}{3.5pt}
\begin{tabular}{lcccc}
Variables & (1) & (2) & (3) & (4) \\
\hline
Team size=2      & $-9.15\mathrm{e}{-3}^{***}$ & $-5.11\mathrm{e}{-3}^{***}$ & $-1.77\mathrm{e}{-3}^{***}$ & $-2.01\mathrm{e}{-3}^{***}$ \\
Team size=3      & $-1.02\mathrm{e}{-2}^{***}$ & $-5.78\mathrm{e}{-3}^{***}$ & $-1.49\mathrm{e}{-3}^{***}$ & $-2.31\mathrm{e}{-3}^{***}$ \\
Team size=4      & $-1.04\mathrm{e}{-2}^{***}$ & $-5.81\mathrm{e}{-3}^{***}$ & $-1.20\mathrm{e}{-3}^{***}$ & $-2.33\mathrm{e}{-3}^{***}$ \\
Team size=5      & $-1.06\mathrm{e}{-2}^{***}$ & $-5.54\mathrm{e}{-3}^{***}$ & $-1.05\mathrm{e}{-3}^{***}$ & $-2.31\mathrm{e}{-3}^{***}$ \\
Team size=6      & $-1.09\mathrm{e}{-2}^{***}$ & $-5.10\mathrm{e}{-3}^{***}$ & $-8.90\mathrm{e}{-4}^{***}$ & $-2.35\mathrm{e}{-3}^{***}$ \\
Team size=7      & $-1.08\mathrm{e}{-2}^{***}$ & $-4.35\mathrm{e}{-3}^{***}$ & $-7.92\mathrm{e}{-4}^{***}$ & $-2.23\mathrm{e}{-3}^{***}$ \\
Team size=8      & $-1.05\mathrm{e}{-2}^{***}$ & $-3.50\mathrm{e}{-3}^{***}$ & $-4.11\mathrm{e}{-4}^{***}$ & $-2.13\mathrm{e}{-3}^{***}$ \\
Team size=9      & $-1.04\mathrm{e}{-2}^{***}$ & $-2.97\mathrm{e}{-3}^{***}$ & $-4.63\mathrm{e}{-4}^{***}$ & $-2.09\mathrm{e}{-3}^{***}$ \\
Team size=10     & $-1.02\mathrm{e}{-2}^{***}$ & $-2.57\mathrm{e}{-3}^{***}$ & $-3.57\mathrm{e}{-4}^{***}$ & $-1.98\mathrm{e}{-3}^{***}$ \\
Team size$\ge$11 & $-9.48\mathrm{e}{-3}^{***}$ & $-1.63\mathrm{e}{-3}^{***}$ & $-3.37\mathrm{e}{-4}^{***}$ & $-2.15\mathrm{e}{-3}^{***}$ \\
\hline
$\gamma_1$ (papers per field/year)   & $7.62\mathrm{e}{-8}^{***}$  & $4.60\mathrm{e}{-8}^{***}$  & $-1.37\mathrm{e}{-8}^{***}$ & $6.43\mathrm{e}{-9}^{***}$ \\
$\gamma_2$ (refs per field/year)     & $-8.61\mathrm{e}{-4}^{***}$ & $1.85\mathrm{e}{-4}^{***}$  & $-3.58\mathrm{e}{-4}^{***}$ & $2.28\mathrm{e}{-5}^{***}$ \\
$\gamma_3$ (authors per field/year)  & $-3.40\mathrm{e}{-3}^{***}$ & $-2.11\mathrm{e}{-3}^{***}$ & $2.68\mathrm{e}{-3}^{***}$  & $-1.47\mathrm{e}{-3}^{***}$ \\
$\alpha$ (constant)                  & $4.88\mathrm{e}{-2}^{***}$  & $8.28\mathrm{e}{-2}^{***}$  & $-1.12\mathrm{e}{-3}^{***}$  & $2.39\mathrm{e}{-3}^{***}$ \\
\hline
Field fixed effects & Yes & Yes & Yes & Yes \\
\hline
No ref. control                         & None                     & —                        & —                         & — \\
$\log(\mathrm{ref})$          & —                        & $-2.43\mathrm{e}{-2}^{***}$ & —                         & $1.05\mathrm{e}{-4}^{***}$ \\
$\mathrm{ref}_{\leq12}$                 & — & — & $1.72\mathrm{e}{-1}^{***}$ & — \\
$\log(\mathrm{ref}) \cdot \mathrm{ref}_{\leq12}$  & —                        & —                        & $-7.86\mathrm{e}{-2}^{***}$ & — \\
$\log(\mathrm{ref})\cdot \mathrm{ref}_{>12}$ & —                        & —                        & $6.41\mathrm{e}{-4}^{***}$  & — \\
At least $10$ references and forward citations & No & No & No & Yes \\
\hline
Sample size     & $15,655,667$ & $15,655,667$ & $15,655,667$ & $8,458,269$ \\
Adjusted $R^2$  & $0.03$ & $0.10$ & $0.19$ & $0.02$ \\
\hline
\end{tabular}
 \\
\vspace{0cm}
\small
\begin{flushleft}
{\footnotesize Note: Estimates are from an OLS regression similar to Eq.~\ref{regression_wu_data} (Table~\ref{tab:regression_wu_data}), where we replace the reference dummies with either no control (model 1), the log-transformed reference count \cite{ruan2021rethinking} (model 2), the log-transformed reference count with an interaction term to distinguish between papers with a low reference count (up to $12$ references) and a high reference count (more than $12$ references), analogous to\cite{ruan2021rethinking} (model 3), or the log-transformed reference count \cite{ruan2021rethinking} where we first subset the data to papers with at least ten references and forward citations as recommended in \cite{leibel2024we} (model 4). Significance levels are for a two-sided t-test with a $\mathrm{H}_0$ of the regression coefficient being equal to zero (\textsuperscript{***}$p<0.01$, \textsuperscript{**}$p<0.05$, \textsuperscript{*}$p<0.1$). Standard errors are robust.}
\end{flushleft}
\end{table}

\begin{table}[ht]
\centering
\caption{Regression model for the effect of collaboration distance on $\mathrm{CD}_{\mathrm{max}}$ for various controls of the reference count.}
\vspace{0.5 cm}
\label{tab:regression_remote_team_data_more_regressions}
\footnotesize
\renewcommand{\arraystretch}{1}
\setlength{\tabcolsep}{3.5pt}
\begin{tabular}{lcccc}
Variables & (1) & (2) & (3) & (4) \\
\hline
Collaboration distance=200 km  & $-1.32\mathrm{e}{-3}^{***}$ & $-1.04\mathrm{e}{-4}^{*}$  & $3.00\mathrm{e}{-4}^{***}$  & $3.14\mathrm{e}{-4}^{***}$ \\
Collaboration distance=400 km  & $-1.87\mathrm{e}{-3}^{***}$ & $3.02\mathrm{e}{-5}$   & $-2.06\mathrm{e}{-4}^{**}$       & $-2.46\mathrm{e}{-4}^{***}$ \\
Collaboration distance=600 km  & $-2.26\mathrm{e}{-3}^{***}$ & $-2.10\mathrm{e}{-4}^{*}$        & $-4.39\mathrm{e}{-4}^{***}$  & $-4.79\mathrm{e}{-4}^{***}$ \\
Collaboration distance=600+ km & $-2.87\mathrm{e}{-3}^{***}$ & $-1.69\mathrm{e}{-4}^{***}$  & $-6.88\mathrm{e}{-4}^{***}$ & $-6.42\mathrm{e}{-4}^{***}$ \\
\hline
$\gamma_1$ (papers per field/year)   & $3.22\mathrm{e}{-8}^{***}$  & $2.01\mathrm{e}{-8}^{***}$  & $-1.37\mathrm{e}{-8}^{***}$ & $-7.17\mathrm{e}{-9}^{***}$ \\
$\gamma_2$ (refs per field/year)     & $-1.00\mathrm{e}{-3}^{***}$ & $3.16\mathrm{e}{-5}^{***}$  & $-2.98\mathrm{e}{-4}^{***}$ & $-1.18\mathrm{e}{-6}$ \\
$\gamma_3$ (authors per field/year)  & $2.18\mathrm{e}{-3}^{***}$  & $1.54\mathrm{e}{-3}^{***}$  & $2.98\mathrm{e}{-3}^{***}$  & $-1.06\mathrm{e}{-3}^{***}$ \\
$\alpha$ (constant)                  & $2.55\mathrm{e}{-2}^{***}$  & $6.42\mathrm{e}{-2}^{***}$  & $-6.95\mathrm{e}{-3}^{***}$ & $-5.91\mathrm{e}{-4}^{***}$ \\
\hline
Field fixed effects & Yes & Yes & Yes & Yes \\
\hline
No ref. control                                & None                     & —                        & —                         & — \\
$\log(\mathrm{ref})$               & —                        & $-2.23\mathrm{e}{-2}^{***}$ & —                         & $4.23\mathrm{e}{-4}^{***}$ \\
$\mathrm{ref}_{\leq12}$                 & — & — & $1.67\mathrm{e}{-1}^{***}$ & — \\
$\log(\mathrm{ref}) \cdot \mathrm{ref}_{\leq12}$ & —                        & —                        & $-7.59\mathrm{e}{-2}^{***}$ & — \\
$\log(\mathrm{ref})\cdot \mathrm{ref}_{>12}$ & —                        & —                        & $7.34\mathrm{e}{-4}^{***}$  & — \\
At least $10$ references and forward citations & No & No & No & Yes \\
\hline
Sample size    & $12,020,227$ & $12,020,227$ & $12,020,227$ & $6,649,991$ \\
Adjusted $R^2$ & $0.02$ & $0.09$ & $0.19$ & $0.01$ \\
\hline
\end{tabular} \\
\vspace{0cm}
\small
\begin{flushleft}
{\footnotesize Note: Estimates are from an OLS regression similar to Eq.~\ref{regression_remote_team_data} (Table~\ref{tab:regression_remote_team_data}), where we replace the reference dummies with either no control (model 1), the log-transformed reference count \cite{ruan2021rethinking} (model 2), the log-transformed reference count with an interaction term to distinguish between papers with a low reference count (up to $12$ references) and a high reference count (more than $12$ references), analogous to\cite{ruan2021rethinking} (model 3), or the log-transformed reference count \cite{ruan2021rethinking} where we first subset the data to papers with at least ten references and forward citations as recommended in \cite{leibel2024we} (model 4). Significance levels are for a two-sided t-test with a $\mathrm{H}_0$ of the regression coefficient being equal to zero (\textsuperscript{***}$p<0.01$, \textsuperscript{**}$p<0.05$, \textsuperscript{*}$p<0.1$). Standard errors are robust.}
\end{flushleft}
\end{table}

\begin{table}[ht]
\centering
\caption{Regression model for the effect of time on $\mathrm{CD}_{5}$ (1945--1990) for various controls of the reference count.}
\vspace{0.2 cm}
\label{tab:regression_park_data_more_regressions_1}
\footnotesize
\renewcommand{\arraystretch}{1}
\setlength{\tabcolsep}{3.5pt}
\begin{tabular}{lcccc}
Variables & (1) & (2) & (3) & (4) \\
\hline
Year=1946  & $1.88\mathrm{e}{-3}$ & $7.59\mathrm{e}{-4}$ & $-1.34\mathrm{e}{-3}$ & $6.06\mathrm{e}{-3}$ \\
Year=1947  & $4.45\mathrm{e}{-3}$ & $4.18\mathrm{e}{-3}$ & $3.03\mathrm{e}{-3}$ & $9.20\mathrm{e}{-3}$ \\
Year=1948  & $6.53\mathrm{e}{-3}$ & $6.77\mathrm{e}{-3}$ & $7.67\mathrm{e}{-3}$ & $7.08\mathrm{e}{-3}$ \\
Year=1949  & $-4.68\mathrm{e}{-3}$ & $-3.34\mathrm{e}{-3}$ & $-4.73\mathrm{e}{-4}$ & $1.03\mathrm{e}{-2}$ \\
Year=1950  & $-9.99\mathrm{e}{-3}^{**}$ & $-7.76\mathrm{e}{-3}$ & $-4.19\mathrm{e}{-3}$ & $1.31\mathrm{e}{-2}^{**}$ \\
Year=1951  & $-1.97\mathrm{e}{-2}^{***}$ & $-1.66\mathrm{e}{-2}^{***}$ & $-1.05\mathrm{e}{-2}^{**}$ & $1.67\mathrm{e}{-2}^{**}$ \\
Year=1952  & $-1.98\mathrm{e}{-2}^{***}$ & $-1.65\mathrm{e}{-2}^{***}$ & $-1.01\mathrm{e}{-2}^{**}$ & $1.99\mathrm{e}{-2}^{***}$ \\
Year=1953  & $-1.53\mathrm{e}{-2}^{***}$ & $-1.29\mathrm{e}{-2}^{***}$ & $-8.21\mathrm{e}{-3}^{*}$ & $1.43\mathrm{e}{-2}^{**}$ \\
Year=1954  & $-2.73\mathrm{e}{-2}^{***}$ & $-2.32\mathrm{e}{-2}^{***}$ & $-1.48\mathrm{e}{-2}^{***}$ & $1.22\mathrm{e}{-2}^{*}$ \\
Year=1955  & $-2.74\mathrm{e}{-2}^{***}$ & $-2.27\mathrm{e}{-2}^{***}$ & $-1.41\mathrm{e}{-2}^{***}$ & $1.39\mathrm{e}{-2}^{**}$ \\
Year=1956  & $-2.59\mathrm{e}{-2}^{***}$ & $-2.12\mathrm{e}{-2}^{***}$ & $-1.23\mathrm{e}{-2}^{***}$ & $1.40\mathrm{e}{-2}^{**}$ \\
Year=1957  & $-3.34\mathrm{e}{-2}^{***}$ & $-2.78\mathrm{e}{-2}^{***}$ & $-1.77\mathrm{e}{-2}^{***}$ & $1.57\mathrm{e}{-2}^{**}$ \\
Year=1958  & $-2.65\mathrm{e}{-2}^{***}$ & $-2.17\mathrm{e}{-2}^{***}$ & $-1.35\mathrm{e}{-2}^{***}$ & $1.65\mathrm{e}{-2}^{***}$ \\
Year=1959  & $-3.75\mathrm{e}{-2}^{***}$ & $-3.15\mathrm{e}{-2}^{***}$ & $-2.05\mathrm{e}{-2}^{***}$ & $2.02\mathrm{e}{-2}^{***}$ \\
Year=1960  & $-4.00\mathrm{e}{-2}^{***}$ & $-3.35\mathrm{e}{-2}^{***}$ & $-2.20\mathrm{e}{-2}^{***}$ & $1.67\mathrm{e}{-2}^{***}$ \\
Year=1961  & $-4.30\mathrm{e}{-2}^{***}$ & $-3.59\mathrm{e}{-2}^{***}$ & $-2.33\mathrm{e}{-2}^{***}$ & $1.40\mathrm{e}{-2}^{**}$ \\
Year=1962  & $-4.60\mathrm{e}{-2}^{***}$ & $-3.81\mathrm{e}{-2}^{***}$ & $-2.43\mathrm{e}{-2}^{***}$ & $1.65\mathrm{e}{-2}^{***}$ \\
Year=1963  & $-4.85\mathrm{e}{-2}^{***}$ & $-4.00\mathrm{e}{-2}^{***}$ & $-2.50\mathrm{e}{-2}^{***}$ & $1.70\mathrm{e}{-2}^{***}$ \\
Year=1964  & $-4.94\mathrm{e}{-2}^{***}$ & $-4.03\mathrm{e}{-2}^{***}$ & $-2.45\mathrm{e}{-2}^{***}$ & $1.98\mathrm{e}{-2}^{***}$ \\
Year=1965  & $-5.57\mathrm{e}{-2}^{***}$ & $-4.69\mathrm{e}{-2}^{***}$ & $-2.79\mathrm{e}{-2}^{***}$ & $1.94\mathrm{e}{-2}^{***}$ \\
Year=1966  & $-5.70\mathrm{e}{-2}^{***}$ & $-4.63\mathrm{e}{-2}^{***}$ & $-2.86\mathrm{e}{-2}^{***}$ & $1.76\mathrm{e}{-2}^{***}$ \\
Year=1967  & $-5.82\mathrm{e}{-2}^{***}$ & $-4.68\mathrm{e}{-2}^{***}$ & $-2.82\mathrm{e}{-2}^{***}$ & $1.91\mathrm{e}{-2}^{***}$ \\
Year=1968  & $-5.99\mathrm{e}{-2}^{***}$ & $-4.77\mathrm{e}{-2}^{***}$ & $-2.81\mathrm{e}{-2}^{***}$ & $1.84\mathrm{e}{-2}^{***}$ \\
Year=1969  & $-6.21\mathrm{e}{-2}^{***}$ & $-4.91\mathrm{e}{-2}^{***}$ & $-2.84\mathrm{e}{-2}^{***}$ & $1.78\mathrm{e}{-2}^{***}$ \\
Year=1970  & $-6.29\mathrm{e}{-2}^{***}$ & $-4.91\mathrm{e}{-2}^{***}$ & $-2.75\mathrm{e}{-2}^{***}$ & $1.76\mathrm{e}{-2}^{***}$ \\
Year=1971  & $-6.57\mathrm{e}{-2}^{***}$ & $-5.08\mathrm{e}{-2}^{***}$ & $-2.77\mathrm{e}{-2}^{***}$ & $1.88\mathrm{e}{-2}^{***}$ \\
Year=1972  & $-7.09\mathrm{e}{-2}^{***}$ & $-5.51\mathrm{e}{-2}^{***}$ & $-3.07\mathrm{e}{-2}^{***}$ & $1.80\mathrm{e}{-2}^{***}$ \\
Year=1973  & $-7.25\mathrm{e}{-2}^{***}$ & $-5.59\mathrm{e}{-2}^{***}$ & $-3.09\mathrm{e}{-2}^{***}$ & $1.78\mathrm{e}{-2}^{***}$ \\
Year=1974  & $-7.37\mathrm{e}{-2}^{***}$ & $-5.62\mathrm{e}{-2}^{***}$ & $-3.04\mathrm{e}{-2}^{***}$ & $1.86\mathrm{e}{-2}^{***}$ \\
Year=1975  & $-7.48\mathrm{e}{-2}^{***}$ & $-5.68\mathrm{e}{-2}^{***}$ & $-3.05\mathrm{e}{-2}^{***}$ & $1.86\mathrm{e}{-2}^{***}$ \\
Year=1976  & $-7.60\mathrm{e}{-2}^{***}$ & $-5.73\mathrm{e}{-2}^{***}$ & $-3.01\mathrm{e}{-2}^{***}$ & $1.86\mathrm{e}{-2}^{***}$ \\
Year=1977  & $-7.77\mathrm{e}{-2}^{***}$ & $-5.83\mathrm{e}{-2}^{***}$ & $-3.05\mathrm{e}{-2}^{***}$ & $1.87\mathrm{e}{-2}^{***}$ \\
Year=1978  & $-8.04\mathrm{e}{-2}^{***}$ & $-6.03\mathrm{e}{-2}^{***}$ & $-3.18\mathrm{e}{-2}^{***}$ & $1.88\mathrm{e}{-2}^{***}$ \\
Year=1979  & $-8.06\mathrm{e}{-2}^{***}$ & $-5.99\mathrm{e}{-2}^{***}$ & $-3.05\mathrm{e}{-2}^{***}$ & $1.93\mathrm{e}{-2}^{***}$ \\
Year=1980  & $-8.15\mathrm{e}{-2}^{***}$ & $-6.03\mathrm{e}{-2}^{***}$ & $-3.06\mathrm{e}{-2}^{***}$ & $1.91\mathrm{e}{-2}^{***}$ \\
Year=1981  & $-8.31\mathrm{e}{-2}^{***}$ & $-6.13\mathrm{e}{-2}^{***}$ & $-3.09\mathrm{e}{-2}^{***}$ & $2.05\mathrm{e}{-2}^{***}$ \\
Year=1982  & $-8.43\mathrm{e}{-2}^{***}$ & $-6.17\mathrm{e}{-2}^{***}$ & $-3.09\mathrm{e}{-2}^{***}$ & $2.05\mathrm{e}{-2}^{***}$ \\
Year=1983  & $-8.53\mathrm{e}{-2}^{***}$ & $-6.25\mathrm{e}{-2}^{***}$ & $-3.15\mathrm{e}{-2}^{***}$ & $2.11\mathrm{e}{-2}^{***}$ \\
Year=1984  & $-8.62\mathrm{e}{-2}^{***}$ & $-6.28\mathrm{e}{-2}^{***}$ & $-3.12\mathrm{e}{-2}^{***}$ & $2.13\mathrm{e}{-2}^{***}$ \\
Year=1985  & $-8.76\mathrm{e}{-2}^{***}$ & $-6.35\mathrm{e}{-2}^{***}$ & $-3.13\mathrm{e}{-2}^{***}$ & $2.19\mathrm{e}{-2}^{***}$ \\
Year=1986  & $-8.75\mathrm{e}{-2}^{***}$ & $-6.29\mathrm{e}{-2}^{***}$ & $-3.04\mathrm{e}{-2}^{***}$ & $2.25\mathrm{e}{-2}^{***}$ \\
Year=1987  & $-8.96\mathrm{e}{-2}^{***}$ & $-6.43\mathrm{e}{-2}^{***}$ & $-3.11\mathrm{e}{-2}^{***}$  & $2.31\mathrm{e}{-2}^{***}$ \\
Year=1988  & $-9.09\mathrm{e}{-2}^{***}$ & $-6.50\mathrm{e}{-2}^{***}$ & $-3.11\mathrm{e}{-2}^{***}$  & $2.43\mathrm{e}{-2}^{***}$ \\
Year=1989  & $-9.19\mathrm{e}{-2}^{***}$ & $-6.53\mathrm{e}{-2}^{***}$ & $-3.07\mathrm{e}{-2}^{***}$  & $2.50\mathrm{e}{-2}^{***}$ \\
Year=1990  & $-9.37\mathrm{e}{-2}^{***}$ & $-6.63\mathrm{e}{-2}^{***}$ & $-3.09\mathrm{e}{-2}^{***}$  & $2.52\mathrm{e}{-2}^{***}$ \\
\hline
\end{tabular}

\vspace{-0.3 cm}
\begin{flushleft}
\footnotesize Note: The table continues on the next page with Supplementary Table \ref{tab:regression_park_data_more_regressions_2}.
\end{flushleft}
\end{table}

\begin{table}[ht]
\centering
\caption{Regression model for the effect of time on $\mathrm{CD}_{5}$ (1991-2010) for various controls of the reference count.}
\vspace{0.2 cm}
\label{tab:regression_park_data_more_regressions_2}
\footnotesize
\renewcommand{\arraystretch}{1}
\setlength{\tabcolsep}{3.5pt}
\begin{tabular}{lcccc}
Variables & (1) & (2) & (3) & (4) \\
\hline
Year=1991  & $-9.47\mathrm{e}{-2}^{***}$ & $-6.67\mathrm{e}{-2}^{***}$ & $-3.06\mathrm{e}{-2}^{***}$ & $2.60\mathrm{e}{-2}^{***}$ \\
Year=1992  & $-9.57\mathrm{e}{-2}^{***}$ & $-6.69\mathrm{e}{-2}^{***}$ & $-3.01\mathrm{e}{-2}^{***}$  & $2.65\mathrm{e}{-2}^{***}$ \\
Year=1993  & $-9.62\mathrm{e}{-2}^{***}$ & $-6.71\mathrm{e}{-2}^{***}$ & $-2.99\mathrm{e}{-2}^{***}$  & $2.68\mathrm{e}{-2}^{***}$ \\
Year=1994  & $-9.73\mathrm{e}{-2}^{***}$ & $-6.75\mathrm{e}{-2}^{***}$ & $-2.96\mathrm{e}{-2}^{***}$  & $2.81\mathrm{e}{-2}^{***}$ \\
Year=1995  & $-9.86\mathrm{e}{-2}^{***}$ & $-6.83\mathrm{e}{-2}^{***}$ & $-3.00\mathrm{e}{-2}^{***}$  & $2.87\mathrm{e}{-2}^{***}$ \\
Year=1996  & $-9.96\mathrm{e}{-2}^{***}$ & $-6.85\mathrm{e}{-2}^{***}$ & $-2.95\mathrm{e}{-2}^{***}$ & $2.94\mathrm{e}{-2}^{***}$ \\
Year=1997  & $-1.01\mathrm{e}{-1}^{***}$ & $-6.92\mathrm{e}{-2}^{***}$ & $-2.95\mathrm{e}{-2}^{***}$ & $3.05\mathrm{e}{-2}^{***}$ \\
Year=1998  & $-1.03\mathrm{e}{-1}^{***}$ & $-7.01\mathrm{e}{-2}^{***}$ & $-2.95\mathrm{e}{-2}^{***}$  & $3.14\mathrm{e}{-2}^{***}$ \\
Year=1999  & $-1.05\mathrm{e}{-1}^{***}$ & $-7.14\mathrm{e}{-2}^{***}$ & $-2.98\mathrm{e}{-2}^{***}$  & $3.21\mathrm{e}{-2}^{***}$ \\
Year=2000  & $-1.06\mathrm{e}{-1}^{***}$ & $-7.17\mathrm{e}{-2}^{***}$ & $-2.93\mathrm{e}{-2}^{***}$  & $3.30\mathrm{e}{-2}^{***}$ \\
Year=2001  & $-1.08\mathrm{e}{-1}^{***}$ & $-7.29\mathrm{e}{-2}^{***}$ & $-2.96\mathrm{e}{-2}^{***}$  & $3.38\mathrm{e}{-2}^{***}$ \\
Year=2002  & $-1.09\mathrm{e}{-1}^{***}$ & $-7.37\mathrm{e}{-2}^{***}$ & $-2.95\mathrm{e}{-2}^{***}$  & $3.49\mathrm{e}{-2}^{***}$ \\
Year=2003  & $-1.12\mathrm{e}{-1}^{***}$ & $-7.51\mathrm{e}{-2}^{***}$ & $-2.99\mathrm{e}{-2}^{***}$  & $3.58\mathrm{e}{-2}^{***}$ \\
Year=2004  & $-1.14\mathrm{e}{-1}^{***}$ & $-7.65\mathrm{e}{-2}^{***}$ & $-3.02\mathrm{e}{-2}^{***}$  & $3.69\mathrm{e}{-2}^{***}$ \\
Year=2005  & $-1.16\mathrm{e}{-1}^{***}$ & $-7.74\mathrm{e}{-2}^{***}$ & $-3.01\mathrm{e}{-2}^{***}$  & $3.79\mathrm{e}{-2}^{***}$ \\
Year=2006  & $-1.18\mathrm{e}{-1}^{***}$ & $-7.89\mathrm{e}{-2}^{***}$ & $-3.05\mathrm{e}{-2}^{***}$  & $3.89\mathrm{e}{-2}^{***}$ \\
Year=2007  & $-1.20\mathrm{e}{-1}^{***}$ & $-7.99\mathrm{e}{-2}^{***}$ & $-3.04\mathrm{e}{-2}^{***}$  & $3.98\mathrm{e}{-2}^{***}$ \\
Year=2008  & $-1.22\mathrm{e}{-1}^{***}$ & $-8.09\mathrm{e}{-2}^{***}$ & $-3.03\mathrm{e}{-2}^{***}$   & $4.09\mathrm{e}{-2}^{***}$ \\
Year=2009  & $-1.24\mathrm{e}{-1}^{***}$ & $-8.15\mathrm{e}{-2}^{***}$ & $-2.99\mathrm{e}{-2}^{***}$   & $4.20\mathrm{e}{-2}^{***}$ \\
Year=2010  & $-1.26\mathrm{e}{-1}^{***}$ & $-8.36\mathrm{e}{-2}^{***}$ & $-3.08\mathrm{e}{-2}^{***}$   & $4.32\mathrm{e}{-2}^{***}$ \\
\hline
$\gamma_1$ (papers per field/year)   & $8.14\mathrm{e}{-8}^{***}$  & $4.71\mathrm{e}{-8}^{***}$  & $8.25\mathrm{e}{-9}^{***}$  & $-4.63\mathrm{e}{-8}^{***}$ \\
$\gamma_2$ (refs per field/year)     & $6.01\mathrm{e}{-4}^{***}$ & $1.47\mathrm{e}{-3}^{***}$  & $-1.19\mathrm{e}{-4}^{***}$ & $-4.22\mathrm{e}{-4}^{***}$ \\
$\gamma_3$ (authors per field/year)  & $8.23\mathrm{e}{-3}^{***}$  & $6.02\mathrm{e}{-3}^{***}$  & $3.95\mathrm{e}{-3}^{***}$  & $-2.52\mathrm{e}{-4}^{***}$ \\
$\alpha$ (constant)                  & $3.49\mathrm{e}{-2}^{***}$  & $8.89\mathrm{e}{-2}^{***}$  & $1.46\mathrm{e}{-4}$       & $-4.21\mathrm{e}{-2}^{***}$ \\
\hline
Field fixed effects & Yes & Yes & Yes & Yes \\
\hline
No ref. control                                & None & — & — & — \\
$\log(\mathrm{ref})$                  & — & $-3.19\mathrm{e}{-2}^{***}$ & — & $5.49\mathrm{e}{-3}^{***}$ \\
$\mathrm{ref}_{\leq7}$                 & — & — & $2.23\mathrm{e}{-1}^{***}$ & — \\
$\log(\mathrm{ref}) \cdot \mathrm{ref}_{\leq7}$  & — & — & $-1.27\mathrm{e}{-1}^{***}$ & — \\
$\log(\mathrm{ref})\cdot \mathrm{ref}_{>7}$ & — & — & $1.93\mathrm{e}{-3}^{***}$  & — \\
At least $10$ references and forward citations & No & No & No & Yes \\

\hline
Sample size    & $18,480,761$ & $18,480,761$ & $18,480,761$ & $5,093,852$ \\
Adjusted $R^2$ & $0.02$ & $0.08$ & $0.16$ & $0.06$ \\
\hline
\end{tabular}

\vspace{-0.3cm}
\begin{flushleft}
\footnotesize Note: Estimates are from an OLS regression similar to Eq.~\ref{regression_park_data} (Tables~\ref{tab:regression_park_data} and~\ref{tab:regression_park_data_2}), where we replace the reference dummies with either no control (model 1), the log-transformed reference count \cite{ruan2021rethinking} (model 2), the log-transformed reference count with an interaction term to distinguish between papers with a low reference count (up to $7$ references) and a high reference count (more than $7$ references), analogous to\cite{ruan2021rethinking} (model 3), or the log-transformed reference count \cite{ruan2021rethinking} where we first subset the data to papers with at least ten references and forward citations as recommended in \cite{leibel2024we} (model 4). Significance levels are for a two-sided t-test with a $\mathrm{H}_0$ of the regression coefficient being equal to zero (\textsuperscript{***}$p<0.01$, \textsuperscript{**}$p<0.05$, \textsuperscript{*}$p<0.1$). Standard errors are robust.
\end{flushleft}
\end{table}
\end{document}